\documentclass[11pt]{article}

\usepackage[margin=1in]{geometry}
\usepackage{amsmath,amssymb,mathtools}
\usepackage{booktabs}
\usepackage{longtable}
\usepackage{pdflscape}
\usepackage{array}
\usepackage{enumitem}
\usepackage{natbib}
\usepackage[hyphens]{url}
\usepackage[hidelinks]{hyperref}
\hypersetup{hypertexnames=false}
\usepackage{xcolor}
\usepackage{graphicx}
\usepackage{float}
\usepackage{microtype}
\graphicspath{{simulation_results/distribution_selection_plots/}
               {simulation_results/method_comparison_plots/}
               {simulation_results/high_cv_bootstrap/plots/}}

\newcommand{\E}{\operatorname{E}}

\newcommand{\SD}{\operatorname{SD}}
\newcommand{\AIC}{\operatorname{AIC}}
\newcommand{\BIC}{\operatorname{BIC}}

\newcommand{\pkg}{\texttt{qomle}}

\title{Reconstructing Means and Standard Deviations from Reported Quantiles:\\
An Order-Statistic Likelihood Framework}
\author{%
\begin{minipage}{0.95\textwidth}\centering
\textbf{Guoqing Diao}$^{1,*}$ and \textbf{Margaret Gamalo}$^{2}$\\[0.75em]
{\small $^{1}$Department of Biostatistics and Bioinformatics, The George
Washington University, Washington, DC, USA\\
$^{2}$Research and Development, Pfizer Inc., Collegeville, PA, USA\\[0.5em]
$^{*}$Corresponding author:
\href{mailto:gdiao@gwu.edu}{gdiao@gwu.edu}}
\end{minipage}}
\date{}

\begin{document}
\maketitle

\begin{abstract}
Meta-analyzes of continuous outcomes commonly require the sample mean and
standard deviation, although primary studies frequently report a median with
an interquartile range, a range or a five-element (five-number) summary. Existing conversion
methods generally assume normality, posit a particular transformation to
normality, or select a distribution by unweighted quantile matching. We propose
a likelihood-based framework using a finite-sample order-statistic likelihood
for integer ranks and a rank-based working likelihood for interpolated
quantiles. The method accommodates three- and five-element summaries,
permits a broad library of candidate distributions, and uses the Akaike
information criterion (AIC) or a working Bayesian information criterion (working
BIC) to select a working distribution when it is not
specified in advance. Population moments obtained from the fitted distribution
are used as model-based substitutes for the unreported sample mean and standard
deviation. A selection-refitting parametric bootstrap quantifies uncertainty in
these fitted population moments under the working model. An R
package \pkg\ and its accompanying interactive Shiny application, publicly available on GitHub and Posit Connect Cloud, respectively, implement the proposed procedure and the main existing conversion
methods through a common interface. Four simulation studies showed that the
proposed method is broadly competitive across real-valued, positive-support,
shifted, and bounded outcomes; that five-element summaries generally provide
the most reliable reconstruction; and that coverage for the mean was generally
satisfactory and coverage for the standard deviation (SD) was satisfactory in most cases for both
additive Wald intervals for the mean, log-scale Wald intervals for the SD, and
bias-corrected percentile bootstrap intervals in
the examined setting---$n=500$ and five-element summaries. 
No existing estimator was uniformly superior across
all distributions, reporting scenarios, and estimands. As an illustration, we conducted a reconstruction benchmark using 14 publicly available medical datasets and one
continuous variable from each. 
\end{abstract}

\section{Introduction}

Meta-analysis of continuous outcomes commonly requires the sample size, sample
mean, and sample standard deviation from each study. However, primary studies 
frequently report the sample median together with the interquartile range,
range, or five-element summary, particularly when the outcome is skewed.
Excluding such studies can reduce precision and can introduce selection bias
when the decision to report medians is related to the outcome distribution or
effect magnitude; a systematic review documents the prevalence and handling
of missing means and standard deviations (SD) in meta-analysis \citep{Weir2018}. Consequently,
considerable attention has been paid to
reconstructing unreported sample means and standard deviations from reported
quantiles. A recent methodological review summarizes the rapid development of
normality-based, distribution-fitting, transformation-based, and diagnostic
methods for this problem \citep{Yang2026Review}.

In practice, medical and epidemiological meta-analyzes frequently encounter 
primary studies that report only the median and a measure of spread---such as 
the interquartile range (IQR) or the minimum and maximum range---instead of the 
arithmetic mean and standard deviation. This reporting choice is especially 
prevalent for skewed clinical outcomes, such as biomarker concentrations, 
hospital length of stay, and annual healthcare costs. Excluding these studies 
from a meta-analysis solely because they do not report traditional moments can
reduce precision and may introduce selection bias. Regulatory guidance provides
related, although not method-specific, motivation for transparent evidence
synthesis: the FDA's draft guidance on meta-analyzes of randomized trials
describes considerations for evaluating safety evidence from combined trials
\citep{FDA2018Meta}, while ICH E9(R1) emphasizes clearly defined estimands,
alignment of estimators with scientific question, and sensitivity analyzes
for important assumptions \citep{ICH2021}. Neither guide specifically
requires the conversion of reported medians to means. Reconstructing unreported
sample means and standard deviations from reported quantiles is nevertheless an
important methodological challenge in the synthesis of clinical evidence.

\citet{Hozo2005} proposed early estimators based on sample median,
minimum, maximum and sample size. In a highly cited article,
\citet{Wan2014} subsequently developed
widely used sample-size adjusted estimators for three commonly encountered reporting
scenarios,
\begin{equation}
S_1=\{a,m,b;n\},\qquad
S_2=\{q_1,m,q_3;n\},\qquad
S_3=\{a,q_1,m,q_3,b;n\},
\label{eq:scenarios}
\end{equation}
where $a$, $q_1$, $m$, $q_3$, and $b$ denote the minimum,
first quartile, median, third quartile, and maximum, respectively.
\citet{Luo2018} and \citet{Shi2020SD} further improved the estimation of the
mean and standard deviation under normality. These methods are computationally
convenient and perform well when the underlying distribution is approximately
normal, but their accuracy can deteriorate under substantial skewness or other
departures from normality. Related contributions include estimators for the
complete five-element summary \citep{Bland2015} and unified best linear unbiased
estimation under prespecified location--scale families
\citep{Balakrishnan2022}.

Several approaches have been proposed to address non-normality.
\citet{Shi2020LN} developed estimators under a log-normal model. This procedure
is useful when log-normality is plausible, but it replaces normality on the
original scale with normality after logarithmic transformation.
\citet{Shi2023} proposed tests for detecting skewness in the reported quantiles.
These tests can identify studies for which normal-based conversion may be
inappropriate, but they do not provide a general estimator when skewness is
detected. Excluding studies that fail such a test may introduce bias and
reduce efficiency. More recently, \citet{Feng2026} proposed a tail-ratio test
for the complete five-element summary that improves type-I-error control and power
relative to previous max-type procedures.

Simulation-based alternatives have also been developed. \citet{Kwon2015}
proposed approximate Bayesian computation based on simulated summaries from a
prespecified parametric family. This approach is flexible but requires prior
ranges, a simulation budget, and an acceptance threshold, and can be
computationally intensive.

\citet{McGrath2020} proposed the quantile estimation (QE) method, which fits
several candidate parametric distributions by minimizing the unweighted
squared distance between observed and theoretical quantiles. The fitted
distribution with the smallest distance is selected, and its mean and standard
deviation are used as the reconstructed values. QE accommodates more
distributions than methods based solely on normality, but its criterion does
not use the joint sampling distribution or covariance structure of the
reported quantiles. It also treats the quantiles as equally informative even
though extrema and intermediate quantiles can have substantially different
sampling variability.

The Box--Cox transformation \citep{BoxCox1964}, as used in the method of
\citet{McGrath2020}, and the Method for Unknown
Non-Normal Distributions (MLN) of \citet{Cai2021} seek a transformation under
which the outcome is approximately normally distributed. These approaches are
more flexible than untransformed normal-theory estimators, but rely on a
Box--Cox-normal representation and generally require positive data. Moreover,
the commonly used MLN implementation applies a two-stage plug-in procedure:
the transformation parameter is selected using preliminary \citet{Luo2018} and 
\citet{Wan2014} estimates, after which the transformed location and scale are re-estimated
conditionally. It is therefore not a joint maximum-likelihood estimator of all
model parameters. A flat criterion for the transformation parameter can also
lead to weak identification and unstable original-scale moments.

Most recently, \citet{Tang2026} proposed weighted quantile and minimum-distance
estimators that use inverse-variance or inverse-covariance weights derived from
the asymptotic distribution of sample quantiles. This development directly
addresses a key limitation of unweighted QE and is closely related in spirit to
our use of the dependence among reported quantiles. The distinction is that,
when the reported quantiles coincide with order statistics, our method
maximizes their finite-sample joint density, including density contributions at
the reported values and probability masses between them. For interpolated
Type~7 quantiles, the current implementation uses the corresponding rank-based
working likelihood. In contrast, the minimum-distance approach uses an
asymptotic quadratic discrepancy between observed and fitted quantiles.

We propose a likelihood-based framework that estimates the unreported mean and
standard deviation from the joint distribution of the reported order
statistics. The proposed method differs from existing approaches in five main
respects. First, it explicitly uses order-statistic theory and the sample size
to construct a likelihood for the reported quantiles. Second, rather than
imposing normality or a single transformation family, it accommodates a library
of candidate distributions supported on the real line, positive real line, or
bounded intervals. Third, it applies to both three-element summaries based on
the range or interquartile range and to the full five-element summary. Fourth,
when the underlying family is unknown, candidate distributions are compared by
the Akaike information criterion (AIC) or a working Bayesian information
criterion (working BIC).
Fifth, the accompanying R package \pkg\, which is publicly available on GitHub (\url{https://github.com/diaogq/qomle}),  implements the proposed estimators and
the major existing methods, facilitating direct comparisons and sensitivity
analyses through a common interface. An interactive Shiny application is also publicly available on Posit Connect Cloud (\url{https://01a28496-daac-b3bb-10af-97f534fdce0f.share.connect.posit.cloud/}).

Bootstrap standard-error estimation for a reconstructed mean is not new.
\citet{McGrath2023SE} developed a parametric-bootstrap procedure for the
imputed mean and implemented it for QE, Box--Cox, and MLN estimators; their
work also showed that the commonly used plug-in standard error
$\widehat\sigma/\sqrt n$ can materially understate uncertainty after a mean is
reconstructed from quantiles. The contribution here is to extend bootstrap
inference to the order-statistic likelihood framework, repeat candidate-family
selection within each bootstrap sample, and explicitly estimate uncertainty
for both fitted population moments, including the reconstructed SD.

The likelihood formulation also gives a coherent basis for uncertainty
quantification for the fitted population moments. We use a parametric bootstrap
that repeats parameter estimation and, when applicable, model selection in
each bootstrap sample. This captures sampling variation in the reported
quantiles and model-selection variability under the fitted working model. The
resulting standard errors and confidence intervals target the population mean
and population SD; they are not conditional prediction intervals for the
particular unobserved sample mean and sample SD given the reported summaries.
Consistent with \citet{McGrath2023SE}, they avoid treating the naive standard
error $\widehat\sigma/\sqrt{n}$ as if the reconstructed mean had been directly
observed.

\section{Methods}

\subsection{Notation and target quantities}

Let $X_1,\ldots,X_n\overset{\mathrm{iid}}{\sim}F_\theta$ be a random
sample from a continuous distribution indexed by parameter vector $\theta$,
with density $f_\theta$. Let
$X_{(1)}\leq\cdots\leq X_{(n)}$ denote the order statistics. We consider the
three reporting scenarios in Equation~\eqref{eq:scenarios}. The objective is to
estimate the unreported arithmetic mean and standard deviation.

Under a fitted distribution $F_{\widehat\theta}$, define
\begin{equation}
\widehat\mu_X=\E_{\widehat\theta}(X),\qquad
\widehat\sigma_X=
\left\{\E_{\widehat\theta}(X^2)-\E_{\widehat\theta}(X)^2\right\}^{1/2}.
\label{eq:moments}
\end{equation}
These fitted population moments are used as model-based estimates of the
unreported sample mean and standard deviation. Closed-form moments are used
when available; otherwise, the expectations are evaluated by deterministic
numerical integration.

\subsection{Sample-quantile convention}

The default sample quantile in R is the Type 7 quantile in the classification
of \citet{HyndmanFan1996}. For probability $p$,
define
\begin{equation}
h(p)=1+(n-1)p,\qquad k(p)=\lfloor h(p)\rfloor,\qquad
\gamma(p)=h(p)-k(p).
\end{equation}
The reported quantile is
\begin{equation}
Q(p)=
\begin{cases}
X_{(1)}, & h(p)\leq 1,\\
X_{(n)}, & h(p)\geq n,\\
(1-\gamma)X_{(k)}+\gamma X_{(k+1)}, & \text{otherwise}.
\end{cases}
\label{eq:type7}
\end{equation}
When $\gamma=0$, the sample quantile is exactly an order statistic and the
likelihood below is the exact finite-sample joint density of the corresponding
order statistics. For a noninteger Type~7 rank, however, the reported value is
a linear interpolation of two adjacent order statistics. The current software
then uses a rank-based working likelihood that assigns the implied observation
counts to intervals separated by the reported quantiles; it does not evaluate
the exact likelihood of the interpolated values. The exact interpolated-
quantile likelihood would require integrating the joint density of the
relevant adjacent order statistics subject to the interpolation constraints in
Equation~\eqref{eq:type7}. We evaluate the practical effect of using the
working likelihood in a dedicated sensitivity study that compares adjacent
sample sizes having integer and noninteger Type~7 ranks; see Section 3.5.

\subsection{Joint likelihood of reported order statistics}

Using the standard joint-density result for order statistics
\citep{DavidNagaraja2003}, suppose the available summary consists of $K$ observed order statistics
$z_1<\cdots<z_K$ with corresponding ranks
$1\leq r_1<\cdots<r_K\leq n$. Their joint density is
\begin{align}
L(\theta;\mathbf z)
={}&C(\mathbf r,n)
[F_\theta(z_1)]^{r_1-1}
\prod_{j=1}^{K}f_\theta(z_j) \notag\\
&\times\prod_{j=1}^{K-1}
\left[F_\theta(z_{j+1})-F_\theta(z_j)\right]^{r_{j+1}-r_j-1}
[1-F_\theta(z_K)]^{n-r_K},
\label{eq:general_lik}
\end{align}
where
\begin{equation}
C(\mathbf r,n)=
\frac{n!}{(r_1-1)!
\left\{\prod_{j=1}^{K-1}(r_{j+1}-r_j-1)!\right\}(n-r_K)!}.
\end{equation}
The constant may be omitted during estimation because it does not depend on
$\theta$. The likelihood uses both densities at the reported order statistics
and probabilities assigned to the intervals between them.

For $S_2=\{q_1,m,q_3;n\}$, let $r_1,r_2,r_3$ denote the quartile and
median ranks. Then
\begin{align}
L_2(\theta)\propto{}&
[F_\theta(q_1)]^{r_1-1}f_\theta(q_1)
[F_\theta(m)-F_\theta(q_1)]^{r_2-r_1-1}f_\theta(m)\notag\\
&\times[F_\theta(q_3)-F_\theta(m)]^{r_3-r_2-1}f_\theta(q_3)
[1-F_\theta(q_3)]^{n-r_3}.
\label{eq:s2lik}
\end{align}

For $S_1=\{a,m,b;n\}$, the extrema have ranks 1 and $n$. If $r_m$ is the
median rank,
\begin{align}
L_1(\theta)\propto{}&
f_\theta(a)
[F_\theta(m)-F_\theta(a)]^{r_m-2}f_\theta(m)\notag\\
&\times[F_\theta(b)-F_\theta(m)]^{n-r_m-1}f_\theta(b).
\label{eq:s1lik}
\end{align}

For $S_3=\{a,q_1,m,q_3,b;n\}$,
\begin{align}
L_3(\theta)\propto{}&
f_\theta(a)
[F_\theta(q_1)-F_\theta(a)]^{r_1-2}f_\theta(q_1)\notag\\
&\times[F_\theta(m)-F_\theta(q_1)]^{r_2-r_1-1}f_\theta(m)\notag\\
&\times[F_\theta(q_3)-F_\theta(m)]^{r_3-r_2-1}f_\theta(q_3)\notag\\
&\times[F_\theta(b)-F_\theta(q_3)]^{n-r_3-1}f_\theta(b).
\label{eq:s3lik}
\end{align}
Although $S_3$ contains additional information about the tails, sample extrema
may have high variability. We therefore evaluate $S_2$ and $S_3$ separately
rather than assuming that including extrema must improve estimation.

\subsection{Maximum-likelihood estimation}

For candidate family $d$, with parameter vector $\theta_d$, we compute
\begin{equation}
\widehat\theta_d=
\arg\max_{\theta_d\in\Theta_d}\ell_d(\theta_d;\mathbf z),
\qquad \text{where} ~~\ell_d(\theta_d;\mathbf z)=\log L_d(\theta_d;\mathbf z).
\label{eq:mle}
\end{equation}
Maximum likelihood estimation is implemented in the accompanying R package \pkg. 
The positive scale and shape parameters are optimized on the logarithmic scale.
For example, a normal model is parameterized by $(\mu,\eta)$ with
$\sigma=\exp(\eta)$, ensuring $\sigma>0$.

The current implementation uses one to three starting values, with three by
default. From an initial unconstrained vector $\psi^{(0)}$, the default starts
are $\psi^{(0)}$ and $\psi^{(0)}\pm\log(1.5)\mathbf 1$; the fit having the
smallest finite negative log-likelihood is retained. Candidates with more
parameters than reported summary values are not fitted. Models with at least
two parameters are optimized by the derivative-free Nelder--Mead algorithm,
whereas the one-parameter exponential model uses BFGS on the log-rate scale.
The default maximum iteration count is 5000 and the relative tolerance is
$10^{-10}$.

A retained candidate is eligible for AIC or BIC selection only when the
optimizer convergence code is zero and its maximized log-likelihood,
reconstructed mean, and reconstructed SD are finite. Parameter-dependent
support singularities are flagged using a default tolerance of
$10^{-7}\max\{z_K-z_1,1\}$. A flagged boundary candidate remains in the
diagnostic output but is ineligible by default; it becomes eligible when
\texttt{allow\_boundary=TRUE} in the main routine. When a finite SD/IQR bound is requested and the
first and third quartiles are reported, a nonnormal candidate must also satisfy
that bound. The normal candidate is exempt, and the default bound is infinity.
The current release does not require a numerical gradient, Hessian, observed
information matrix, or explicit agreement across starts for fit acceptance.
Candidate estimates, information criteria, convergence codes, boundary flags,
and SD/IQR diagnostics are retained in the output. Probability differences in
Equations~\eqref{eq:general_lik}--\eqref{eq:s3lik} are evaluated on the logarithmic
scale to reduce cancelation and underflow. Complete family-specific
parameterizations, starting values, optimization controls, eligibility rules,
moment calculations, and bootstrap algorithms are provided in the
Computational Details section of the Supplement.

\subsection{Candidate distributions}

The framework allows for any continuous family for which the density, distribution
function, and first two moments can be evaluated. The candidate library
considered in this manuscript includes:
\begin{enumerate}[leftmargin=2em]
\item normal, $N(\mu,\sigma^2)$;
\item log-normal, $\log X\sim N(\mu,\sigma^2)$;
\item location-shifted log-normal, $\log(X+c)\sim N(\mu,\sigma^2)$,
      with support $X>-c$;
\item square-root normal, $X=Y^2$, where
      $Y\sim N(\mu,\sigma^2)$ truncated below at zero;
\item location-shifted square-root normal, $\sqrt{X+c}=Y$, where
      $Y\sim N(\mu,\sigma^2)$ truncated below at zero, with $X=Y^2-c$;
\item cubic-root normal, $X=Y^3$ with $Y\sim N(\mu,\sigma^2)$, which permits
      negative observations;
\item location-shifted cubic-root normal, $\sqrt[3]{X+c}\sim
      N(\mu,\sigma^2)$, equivalently $X=Y^3-c$;
\item exponential, gamma, and Weibull distributions, together with their
      location-shifted versions $X+c\sim\operatorname{Exp}(\lambda)$,
      $X+c\sim\operatorname{Gamma}(\alpha,\beta)$, and
      $X+c\sim\operatorname{Weibull}(\kappa,\lambda)$;
\item beta and Kumaraswamy distributions on $(0,1)$; the Kumaraswamy CDF is
      $F(x)=1-(1-x^a)^b$, with $a,b>0$;
\item logit-normal and probit-normal distributions on $(0,1)$, defined by
      $\operatorname{logit}(X)\sim N(\mu,\sigma^2)$ and
      $\Phi^{-1}(X)\sim N(\mu,\sigma^2)$, respectively;
\item log-log-normal and complementary-log-log-normal distributions on
      $(0,1)$, defined by
      $\log\{-\log(X)\}\sim N(\mu,\sigma^2)$ and
      $\log\{-\log(1-X)\}\sim N(\mu,\sigma^2)$, respectively;
\item unit-Weibull and unit-gamma distributions, defined by $X=\exp(-Y)$,
      where $Y$ follows a Weibull or gamma distribution, respectively.
\end{enumerate}
The unit-interval families require all reported order statistics to lie
strictly between zero and one. They are intended for proportions and other
continuous bounded outcomes; observations at exactly zero or one require a
separate boundary-mass model or a scientifically justified preprocessing
rule. The moments of the beta, Kumaraswamy, and unit-gamma families are
evaluated analytically. Moments for transformed-normal and unit-Weibull
families are evaluated using a deterministic adaptive numerical quadrature implemented through R’s \texttt{integrate()} function.

For every shifted positive-support family, $c>-z_1$ is an estimated parameter
and the fitted support is $(-c,\infty)$. Thus, these models can accommodate
zero or negative observations without applying an externally chosen shift.
The shift is counted when calculating AIC or BIC. Because likelihoods for
unknown-support models can be maximized near the smallest reported order
statistic, fits use an interior parameterization of $c+z_1>0$ and report
boundary diagnostics. A location-scale beta family with two shape parameters and two
unknown support parameters is not included in the candidate set considered in
this manuscript because three- or five-element summaries generally provide
insufficient information for stable estimation of all four parameters.
Further distributions can be added through functions for $f_\theta$,
$F_\theta$, and the first two moments.

After fitting family $d$, the mean and standard deviation are obtained from
Equation~\eqref{eq:moments}. If $Z=X+c$ has a positive-support distribution,
then
\begin{equation}
E(X)=E(Z)-c,\qquad \operatorname{SD}(X)=\operatorname{SD}(Z).
\end{equation}
Consequently, under a location-shifted log-normal model,
\begin{equation}
\widehat\mu_d=\exp\left(\widehat\mu+\frac{\widehat\sigma^2}{2}\right)-\widehat c,
\quad
\widehat\sigma_d=
\left[\exp(2\widehat\mu+\widehat\sigma^2)
\{\exp(\widehat\sigma^2)-1\}\right]^{1/2}.
\end{equation}
For a location-shifted Weibull model with shape $\widehat\kappa$, scale
$\widehat\lambda$,
\begin{align}
\widehat\mu_d&=\widehat\lambda
\Gamma\left(1+\frac{1}{\widehat\kappa}\right)-\widehat c,\\
\widehat\sigma_d&=\widehat\lambda
\left[\Gamma\left(1+\frac{2}{\widehat\kappa}\right)-
\Gamma^2\left(1+\frac{1}{\widehat\kappa}\right)\right]^{1/2}.
\end{align}
The same subtraction of $\widehat c$ applies to the exponential and gamma
means, while their standard deviations are unchanged by the shift. For the
square-root normal implementation, let $Y\sim N(\mu,\sigma^2)$ be conditional on
$Y>0$, define $r=\mu/\sigma$ and $\lambda_r=\phi(r)/\Phi(r)$, and set
$X=Y^2-c$. Then
\begin{equation}
E(Y^2)=\mu^2+\sigma^2+\mu\sigma\lambda_r,
\qquad
E(Y^4)=\mu^4+6\mu^2\sigma^2+3\sigma^4
 +\mu\sigma(\mu^2+5\sigma^2)\lambda_r,
\end{equation}
so that $E(X)=E(Y^2)-c$ and
$\operatorname{Var}(X)=E(Y^4)-\{E(Y^2)\}^2$. This truncated-normal definition
is used for both the unshifted ($c=0$) and location-shifted implementations.
For the shifted cubic-root-normal model $X=Y^3-c$,
\begin{align}
E(X)&=\mu^3+3\mu\sigma^2-c,\\
\operatorname{Var}(X)&=9\mu^4\sigma^2+36\mu^2\sigma^4+15\sigma^6.
\end{align}

\subsection{Scale-adaptive tail-moment safeguard}
\label{sec:sd-iqr-bound}

When $Q_1$ and $Q_3$ are reported, the software can impose the candidate
admissibility condition
\begin{equation}
\frac{\widehat\sigma_d}{Q_3-Q_1}\leq C,
\label{eq:sd-iqr-bound}
\end{equation}
for a nonnormal family $d$. This is not a modification of the likelihood or a
penalty added to it: all candidate fits and information criteria are retained,
but a candidate exceeding the prespecified threshold is ineligible for
automatic selection. The default is $C=\infty$, so the package does not
impose a restriction unless the analyst requests one. Primary simulations and
the complete-data reconstruction benchmark were prespecified $C=3$ for the quartile and five-element
scenarios.

The IQR supplies a robust and directly observed measure of the central scale.
Consequently, the ratio in Equation~\eqref{eq:sd-iqr-bound} is dimensionless,
unchanged by shifts or changes of measurement units, and adapts to the scale of
each data set. For a normal distribution, $\sigma/\mathrm{IQR}=1/1.349\approx
0.741$; therefore, $C=3$ allows a fitted SD more than four times the normal
benchmark relative to the same central spread. It is therefore intended as a
permissive guardrail rather than a requirement of near-normality. In the
simulation designs, the population SD/IQR ratios of the nonnormal generating
families subject to the restriction were all below approximately 2.1. The
threshold of 3 retained those deliberately heavy-tailed generating settings
while excluding fits in which weakly identified unobserved tails produced an
SD grossly disproportionate to the reported central 50\% of the sample. The
cutoff is not a universal distribution-free constant and should be
prespecified using scientific knowledge and the plausible tail behavior of the
outcome.

The normal candidate is exempt because its population SD and IQR have a
fixed relationship above: once its location and scale are fitted, it cannot
match the central quantiles while independently generating an arbitrarily
inflated tail variance. Applying the safeguard to the normal model would thus
be largely redundant and could remove the full-support fallback solely because
of sampling variability in the reported IQR. In contrast, shape and support
parameters in skewed families can preserve a close fit to a few central
quantiles while implying very large unseen-tail moments.

The use of numerical bounds is not unique to the proposed procedure.
\citet{Tang2026} fit their wQE and MDE estimators by bounded L-BFGS-B
optimization. Their reference implementation combines data-dependent bounds
for some location parameters with fixed upper limits of 50 for the normal SD
and log-normal scale parameter, 100 for gamma and Weibull parameters, and 40
for beta shape parameters. Our safeguard has a different purpose and form: it
constrains the reconstructed tail dispersion relative to the observed IQR
rather than placing an absolute constant bound on a family-specific parameter.
This scale-adaptive construction is comparable across outcome units and across
candidate parameterizations.

\subsection{Distribution selection}

When the underlying family is prespecified using scientific knowledge, inference
is based on that family. Otherwise, each admissible candidate family is fitted.
For family $d$, let $p_d$ be the number of estimated parameters. Define
\begin{equation}
\AIC_d=-2\ell_d(\widehat\theta_d)+2p_d,
\qquad
\BIC_d=-2\ell_d(\widehat\theta_d)+p_d\log n.
\end{equation}
The AIC- and BIC-selected families minimize their respective criteria. The
usual BIC derivation assumes a regular likelihood based on individual
observations. Here, the observed data consist of only three or five summaries,
and the likelihood is a rank-based working likelihood when the Type~7 ranks are
nonintegers. We therefore refer to the second criterion as a \emph{working
BIC}: the penalty uses the underlying study size $n$ because the concentration
of the order-statistic distribution increases with $n$, but the resulting
score is not claimed to be a standard marginal-likelihood approximation. AIC
emphasizes fit adequacy with a weaker parameter penalty, whereas a working BIC
penalizes additional parameters more strongly as $n$ increases. For brevity,
tables and software output throughout abbreviate working BIC.'as ``BIC.'' We compare AIC
and working BIC in the AIC-versus-working BIC sensitivity section of the Supplement; BIC was prespecified for
the complete-data reconstruction benchmark.
We also report on $\Delta\AIC_d$ and $\Delta\BIC_d$ relative to the best-fitting
family. If several models receive similar support but imply materially
different moments, the range of estimates is presented as a model-sensitivity
analysis, rather than treating the selected family as known.

\subsection{Parametric bootstrap}

Analytical standard errors are difficult because the estimators are nonlinear
functions of dependent order statistics and may involve model selection. We
therefore use a parametric bootstrap within the general bootstrap framework of
\citet{Efron1987}. Building on the parametric-bootstrap standard-error procedure for reconstructed
means of \citet{McGrath2023SE}, we extend the bootstrap to the proposed
order-statistic likelihood, to repeated family selection, and to inference for
the reconstructed SD. For $b=1,\ldots,B$:
\begin{enumerate}[leftmargin=2em]
\item generate a sample of size $n$ from the selected fitted distribution;
\item calculate the same three- or five-element summary using the original
      quantile convention;
\item refit every originally requested candidate family, reassess its
      admissibility in the bootstrap sample, and repeat AIC or BIC selection;
      and
\item record $\widehat\mu^{*(b)}$ and $\widehat\sigma^{*(b)}$.
\end{enumerate}
The bootstrap standard errors are the empirical standard deviations of the
bootstrap estimates. In the reported analyzes, Wald intervals were constructed
from these standard errors on the additive scale for the mean and on the
delta-method log scale for the SD to preserve positivity. The package directly
provides percentile, basic, and bias-corrected intervals from the empirical
bootstrap distributions \citep{Efron1987}. Repeating selection in each bootstrap
sample incorporates model-selection variability; conditioning on the
originally selected family would omit this component. Because each bootstrap
sample is newly generated from the selected fitted distribution, these
standard errors and intervals describe repeated-sampling uncertainty in the
fitted population moments $\mu$ and $\sigma$ under the working model. They do
not describe the conditional distribution of the realized but unreported
$\bar X$ and $S$ given the observed quantile summary. Constructing conditional
prediction intervals for those realized sample statistics would require a
different procedure that simulates complete samples conditional on reproducing
the reported summaries.

\subsection{Software}

The broader software landscape includes the \texttt{metamedian} package,
which implements conversion-based approaches, bootstrap standard-error
estimation for reconstructed means, and procedures that directly meta-analyze
medians \citep{McGrath2024metamedian}.
The proposed methodology is implemented in the R package \pkg\ and its accompanying interactive Shiny application. Its principal
function accepts the sample size and one of three reporting scenarios: the
first quartile, median, and third quartile; the minimum, median, and maximum; or
the full five-element summary. Alternatively, the user may supply the reported
quantile probabilities explicitly. The user can prespecify one distribution or
restrict the analysis to any scientifically plausible subset of the available
families. For each requested family, the package maximizes the exact joint
order-statistic likelihood when the reported Type~7 ranks are integers and
uses the rank-based working likelihood when one or more ranks are nonintegers.
When multiple candidates are supplied, it selects a working distribution using
AIC or BIC. In version 0.5.3, the complete distribution library comprises
normal, log-normal, square-root-normal, cubic-root-normal, exponential, gamma,
and Weibull families; location-shifted versions of log-normal,
square-root-normal, cubic-root-normal, exponential, gamma, and Weibull; and the
following unit-interval families: beta, Kumaraswamy, logit-normal,
probit-normal, log-log-normal, complementary-log-log-normal, unit-Weibull and
unit-gamma. A four-parameter location-scale beta family is also available in
the software for user-directed analyzes. The output includes the reconstructed arithmetic
mean and standard deviation, fitted parameters, maximized log-likelihood,
information criteria, optimizer convergence codes, and support-boundary
diagnostics for every candidate model.
The Supplement provides the complete computational specification of the
released implementation, including the R and C++ likelihood engines and the
parametric-bootstrap calculations.

Availability in \pkg\ should not be confused with inclusion in every analysis.
Studies 1 and 2 in Section 3 and the reconstruction benchmark in Section 4 used only the candidate sets
specified in their respective sections; Study 3 in Section 3 used beta, log-log-normal, and
complementary-log-log-normal. The location-scale beta family was not used in
any reported analysis because its four parameters are weakly identified from
three- or five-element summaries.

For comparison, \pkg\ also provides a common interface to the published
estimators discussed in the Introduction. The implemented methods are
\texttt{Hozo2005}, based on \citet{Hozo2005}; \texttt{Wan2014}, based on
\citet{Wan2014}; \texttt{Luo2018}, based on \citet{Luo2018};
\texttt{Shi2020\_normal}, based on the normal-theory SD estimator of
\citet{Shi2020SD}; \texttt{Shi2020\_lognormal}, based on the log-normal method
of \citet{Shi2020LN}; \texttt{McGrath2020\_QE}, representing the quantile
estimation method of \citet{McGrath2020}; \texttt{McGrath2020\_BC},
representing the Box--Cox method of \citet{McGrath2020}; and
\texttt{Cai2021\_MLN}, representing the MLN procedure of \citet{Cai2021}.
The \texttt{Tang2026\_wQE} and \texttt{Tang2026\_MDE} implementations represent the
weighted quantile and full-covariance minimum-distance procedures of
\citet{Tang2026}.
The package also exports \texttt{pool\_medians()} for direct meta-analysis of
medians or differences of medians using unweighted and weighted
median-of-medians procedures, with normal-approximation or exact sign-test
intervals where applicable \citep{McGrath2019Median,McGrath2020Median}.
The QE implementation permits the user to restrict its candidate distribution
set, and the stochastic inverse transformations used by the Box--Cox and MLN
procedures can be made reproducible by setting a random seed. Each
implementation is documented with its original methodological reference and,
where applicable, the reference R implementation used for numerical
validation. The current package release implements point estimation,
model-selection diagnostics, and the selection-refitting parametric bootstrap
for standard errors and percentile, basic, and bias-corrected confidence
intervals for population moments under the selected working model. The Wald
intervals reported in this paper were constructed from the package's
bootstrap standard errors. The package currently does not implement conditional prediction
intervals for the realized sample mean or sample SD.

\section{Simulation studies}
\renewcommand{\theHtable}{simulation.\arabic{table}}
\renewcommand{\theHfigure}{simulation.\arabic{figure}}

We conducted four primary simulation studies and an additional likelihood-
approximation sensitivity analysis. Studies 1 and 2 compared the proposed
method with published estimators under seven real-valued and positive-support
families at high and moderate variability. Study 3 considered continuous
proportions. Study 4 evaluated selection-refitting parametric-bootstrap
inference. Complete method-by-method comparisons for Studies 1--3 are given in
the Supplement.

Throughout, the two estimands are termed the \emph{mean} and \emph{SD}.
Distribution acronyms are N (normal), LN (log-normal), W (Weibull), G (gamma),
SLN (shifted log-normal), SW (shifted Weibull), SG (shifted gamma), B (beta),
LLN (log-log-normal), and CLLN (complementary-log-log-normal). These acronyms
are used in tables and figures; full distribution names are used in prose.

In Studies 1--3, each family--sample-size combination used 1,000 Monte Carlo
replicates at $n=200,500,1000$. Each generated sample was reduced to
$(Q_1,M,Q_3)$, $(X_{(1)},M,X_{(n)})$, and
$(X_{(1)},Q_1,M,Q_3,X_{(n)})$, using R Type~7 sample quantiles. Candidate
families were fitted by the joint order-statistic likelihood and selected by
BIC. All proposed fits used the compiled C++ likelihood in \pkg. For the
quartile and five-element scenarios, nonnormal candidates were required to
satisfy $\widehat\sigma/\mathrm{IQR}\leq3$; no such restriction was imposed
for the range scenario. Comparators were \citet{Hozo2005}, \citet{Wan2014}, \citet{Luo2018}, the normal and
log-normal methods of \citet{Shi2020SD,Shi2020LN}, QE and Box--Cox of \citet{McGrath2020},  MLN of  \citet{Cai2021}, and the wQE and MDE procedures
of \citet{Tang2026}. Positive-support methods were
inapplicable when a generated sample contained a nonpositive observation.
Tang-wQE and Tang-MDE used the authors' moment-based starting values,
parameter bounds, bounded L-BFGS-B optimization, and post-fit SSE family
selection, as implemented in \pkg\ version 0.5.3. In Studies 1--2, these two
methods used normal, log-normal, gamma, Weibull, and beta candidates; beta was
structurally inapplicable on the simulated outcome scales.
Boundary candidates were excluded uniformly from automatic selection in
Studies 1--4 by setting \texttt{allow\_boundary=FALSE}; this rule depends only
on the fitted candidate and not on the unknown generating distribution. In
Study 3, QE, Tang-wQE, and Tang-MDE were supplied the same beta, LLN, and
CLLN candidate library as the proposed procedure. For LLN and CLLN, their
quantile-matching or minimum-distance criteria used the corresponding
transformed-normal quantile, density, and moment functions; bounded
optimization used transformed-data starting values and location bounds with
the same scale bounds as the original transformed-normal implementation.
Computation used 22 parallel workers on a Mac Studio with an Apple M2 Ultra chip and 64 GB memory.

For Studies 1--3, performance targeted reconstruction of the realized
complete-data statistics. We considered two performance metrics: median absolute standardized error (MdASE) and root mean square error (RMSE). Let $c$ index a
study--generating-family--sample-size--summary-scenario--estimand cell, let
$e_{mcr}$ be the reconstruction error for method $m$ in replicate $r$, and
let $\sigma_c$ be the true population SD. The cell-level robust measure is
\begin{equation}
 \operatorname{MdASE}_{mc}
 =\operatorname*{median}_{r\in\mathcal S_{mc}}
 \left|\frac{e_{mcr}}{\sigma_c}\right|,
 \label{eq:cell-mdase}
\end{equation}
where $\mathcal S_{mc}$ contains the applicable finite estimates. For a fixed
study, generating family, summary scenario, and estimand, the number displayed
in the detailed main and supplementary tables is
\begin{equation}
 \operatorname{MdASE}^{(n)}_m
 =\operatorname*{median}_{n\in\{200,500,1000\}}
   \operatorname{MdASE}_{mc}.
 \label{eq:display-mdase}
\end{equation}
Thus, it is a median over replicates within each sample-size cell followed by
a median over the three sample sizes; it is not averaged over generating
families. Winner designations use values rounded to the displayed
precision: every method tied for the smallest displayed MdASE  receives
a win. Consequently, win totals can exceed the number of distinct settings.

For the cross-family comparison in
Table~\ref{tab:robust-main-comparison}, the aggregate robust measure is
\begin{equation}
 \operatorname{MdASE}^{\mathrm{agg}}_{mjs}
 =\operatorname*{median}_{c\in\mathcal C_{mjs}}
   \operatorname{MdASE}_{mc},
 \label{eq:aggregate-mdase}
\end{equation}
where $j$ indexes the study, $s$ the summary-scenario--estimand combination,
and $\mathcal C_{mjs}$ contains all applicable generating-family--sample-size
cells for that combination. Hence each displayed aggregate is a median over
replicates within cells and then a median over generating families and sample
sizes; it does not pool raw replicate errors across cells. Each comparator and
the proposed method were evaluated on the same applicable cells. 

Let $\bar X_r$ and $S_r$ denote the sample mean and
sample SD calculated from the complete generated sample in replicate $r$, and
let $\widehat\mu_{mr}$ and $\widehat\sigma_{mr}$ be their reconstructions by
method $m$. If $\mathcal S_m$ is the set of replicates in which method $m$
produced an applicable finite estimate and $R_m=|\mathcal S_m|$, then the RMSEs are defined as 
\begin{align}
\operatorname{RMSE}_{\bar X,m}
&=\left\{\frac{1}{R_m}\sum_{r\in\mathcal S_m}
  (\widehat\mu_{mr}-\bar X_r)^2\right\}^{1/2},\\
\operatorname{RMSE}_{S,m}
&=\left\{\frac{1}{R_m}\sum_{r\in\mathcal S_m}
  (\widehat\sigma_{mr}-S_r)^2\right\}^{1/2}.
\label{eq:reconstruction-rmse}
\end{align}
The same definitions and replicate-specific targets were used for every
proposed and existing method. These are
reconstruction RMSEs and differ from population-targeted error measures based
on fixed $\mu$ and $\sigma$. In particular, the relative MSE measure labeled
``RMSE'' by \citet{Tang2026} divides
$R^{-1}\sum_r(\widehat\mu_r-\mu)^2$ by
$R^{-1}\sum_r(\bar X_r-\mu)^2$, with an analogous ratio for the SD using
$\widehat\sigma_r$, $S_r$, and $\sigma$. That dimensionless ratio evaluates
population-moment efficiency relative to the complete-data statistic; it is
not the square root of an MSE and does not measure reconstruction of the
realized $\bar X_r$ or $S_r$.

Conceptually, the proposed method and the procedures of \citet{Tang2026} share
the same plug-in interpretation: both estimate the moments of a fitted
population distribution and use those population-moment estimates as
substitutes for the unavailable sample mean and sample SD. Neither procedure
directly estimates the conditional expectations of the realized statistics
given the reported summaries. Our primary simulation criterion nevertheless
evaluates the practical reconstruction task by comparing these substitutes
with the realized complete-data $\bar X_r$ and $S_r$ in each replicate. The
population-targeted criterion of \citet{Tang2026}, by contrast, evaluates how
well the same type of plug-in estimates recover the fixed distributional
moments $\mu$ and $\sigma$.


Because squared error can be dominated by a very small number of extreme
reconstructions, Table~\ref{tab:robust-main-comparison} reports the robust MdASE
comparison as the primary main-text measure. After aggregating over generating
families and sample sizes, the proposed method attained the smallest displayed MdASE in 14 of
the 18 study--scenario--estimand comparisons. The exceptions were F5 SD and
R3 mean in Study 1 and R3 SD and Q3 SD in Study 2. Thus, the proposed
method generally had smaller typical standardized error, but Box--Cox, MLN, or
Tang-MDE was better in selected configurations.

RMSE retains sensitivity to rare catastrophic estimates and is reported in full in the Supplement.
The secondary
aggregate standardized RMSE (ASRMSE), including its paired ratio, cell
bootstrap interval, and finite-estimate diagnostics, is defined and reported
in the Supplement as well.

\begin{table}[H]
\centering
\caption{Robust reconstruction error in Studies 1--3. Each displayed MdASE is the median over generating-family--sample-size cells of the cell-level MdASE, which is itself the median over 1,000 replicates of the absolute reconstruction error divided by the population SD. The best existing method is selected separately within each study, summary scenario, and estimand.}
\label{tab:robust-main-comparison}
\begin{tabular}{lllrr}
\toprule
Study & Summary & Estimand & Proposed MdASE & Best existing MdASE \\
\midrule
1 & F5 & Mean & \textbf{0.027} & 0.030 (Box--Cox) \\
1 & F5 & SD & 0.101 & \textbf{0.094} (Box--Cox) \\
1 & R3 & Mean & \textbf{0.053} & \textbf{0.053} (MLN) \\
1 & R3 & SD & \textbf{0.116} & 0.120 (Box--Cox) \\
1 & Q3 & Mean & \textbf{0.048} & 0.073 (Box--Cox) \\
1 & Q3 & SD & \textbf{0.164} & 0.228 (Tang-MDE) \\
2 & F5 & Mean & \textbf{0.018} & 0.024 (Box--Cox) \\
2 & F5 & SD & \textbf{0.040} & 0.051 (Box--Cox) \\
2 & R3 & Mean & \textbf{0.041} & 0.042 (MLN) \\
2 & R3 & SD & 0.084 & \textbf{0.082} (MLN) \\
2 & Q3 & Mean & \textbf{0.044} & 0.058 (Box--Cox) \\
2 & Q3 & SD & 0.080 & \textbf{0.066} (Tang-MDE) \\
3 & F5 & Mean & \textbf{0.013} & \textbf{0.013} (QE) \\
3 & F5 & SD & \textbf{0.018} & 0.021 (QE) \\
3 & R3 & Mean & \textbf{0.031} & 0.037 (Tang-MDE) \\
3 & R3 & SD & \textbf{0.042} & 0.063 (QE) \\
3 & Q3 & Mean & \textbf{0.016} & 0.017 (QE) \\
3 & Q3 & SD & \textbf{0.028} & 0.029 (QE) \\
\bottomrule
\end{tabular}
\end{table}

The AIC-versus-working-BIC sensitivity analysis
and its MdASE and RMSE results are provided in the Supplement. Across the 18
study--summary--estimand comparisons, the two criteria had identical MdASE to
the displayed three-decimal precision in 13; working BIC was smaller in three
and AIC in two. Thus, the primary robust conclusion was not driven by a
uniform advantage of either information criterion.

\subsection{Study 1: high variability}

The true and candidate families were normal, log-normal, Weibull, gamma,
shifted log-normal, shifted Weibull, and shifted gamma. Normal data had mean 50
and SD 18; the other families had mean 10 and SD 18. Shifted families used
location shift 5, so the latent positive variable had mean 15 and SD 18.

Across the 42 truth--scenario--estimand cells, the proposed method attained
the smallest displayed MdASE in 27: 14 of 21 mean cells and 13 of 21 SD cells.
Its weaker F5 SD performance was driven by shifted Weibull and shifted gamma,
which were frequently approximated by other eligible families. Luo was the
most frequent best existing method, with eight
cell wins, but no individual existing estimator was uniformly best. Secondary
arithmetic-mean summaries are reported in the Supplement.

{\scriptsize
\begin{longtable}{llrrrr}
\caption{MdASE comparison for Study 1, aggregated by the median over $n=200,500,1000$. For each estimand, the table reports the proposed estimator and the existing method with the smallest MdASE; boldface identifies the smaller MdASE (both are bolded for a tie).}\label{tab:main-study1-mase}\\
\toprule Truth & Summary & \shortstack{Proposed\\ mean} & \shortstack{Best existing\\ mean} & \shortstack{Proposed\\ SD} & \shortstack{Best existing\\ SD} \\ \midrule
G & F5 & \textbf{0.026} & 0.035 (QE) & \textbf{0.068} & 0.097 (Box--Cox) \\
LN & F5 & \textbf{0.024} & \textbf{0.024} (Box--Cox) & 0.151 & \textbf{0.097} (Box--Cox) \\
N & F5 & 0.012 & \textbf{0.011} (Luo) & \textbf{0.022} & \textbf{0.022} (Shi-N) \\
SG & F5 & 0.176 & \textbf{0.175} (Luo) & 1.154 & \textbf{0.079} (Luo) \\
SLN & F5 & \textbf{0.026} & 0.136 (Luo) & 0.101 & \textbf{0.098} (Luo) \\
SW & F5 & \textbf{0.143} & 0.170 (Luo) & 0.889 & \textbf{0.075} (Luo) \\
W & F5 & \textbf{0.027} & 0.032 (Tang-wQE) & \textbf{0.087} & 0.097 (Box--Cox) \\
G & Q3 & 0.033 & \textbf{0.032} (Tang-wQE) & \textbf{0.095} & 0.096 (Tang-MDE) \\
LN & Q3 & 0.040 & \textbf{0.031} (Shi-LN) & 0.218 & \textbf{0.162} (Shi-LN) \\
N & Q3 & 0.019 & \textbf{0.013} (Wan) & 0.035 & \textbf{0.029} (Luo) \\
SG & Q3 & \textbf{0.052} & 0.233 (Luo) & \textbf{0.167} & 0.197 (Tang-MDE) \\
SLN & Q3 & \textbf{0.061} & 0.219 (Luo) & \textbf{0.236} & 0.395 (Tang-MDE) \\
SW & Q3 & \textbf{0.052} & 0.232 (Luo) & \textbf{0.151} & 0.232 (Tang-MDE) \\
W & Q3 & \textbf{0.048} & 0.068 (QE) & \textbf{0.183} & 0.250 (QE) \\
G & R3 & \textbf{0.047} & 0.134 (MLN) & \textbf{0.099} & 0.186 (QE) \\
LN & R3 & 0.042 & \textbf{0.041} (Shi-LN) & 0.165 & \textbf{0.118} (Box--Cox) \\
N & R3 & 0.022 & \textbf{0.021} (Luo) & 0.055 & \textbf{0.053} (MLN) \\
SG & R3 & \textbf{0.090} & 0.226 (Tang-wQE) & \textbf{0.136} & 0.150 (Luo) \\
SLN & R3 & \textbf{0.057} & 0.132 (Tang-wQE) & \textbf{0.168} & 0.553 (Luo) \\
SW & R3 & \textbf{0.072} & 0.210 (Tang-wQE) & \textbf{0.121} & 0.197 (Luo) \\
W & R3 & \textbf{0.051} & 0.059 (MLN) & \textbf{0.103} & 0.121 (MLN) \\
\bottomrule
\end{longtable}
\noindent\textit{Note:} F5 denotes the five-element summary $(X_{(1)},Q_1,M,Q_3,X_{(n)})$; R3 denotes $(X_{(1)},M,X_{(n)})$; and Q3 denotes $(Q_1,M,Q_3)$. N, LN, W, G, SLN, SW, SG, B, LLN, and CLLN denote normal, log-normal, Weibull, Gamma, shifted log-normal, shifted Weibull, shifted Gamma, Beta, log-log-normal, and complementary-log-log-normal, respectively.
}

\begin{figure}[H]
\centering
\includegraphics[width=.98\textwidth]{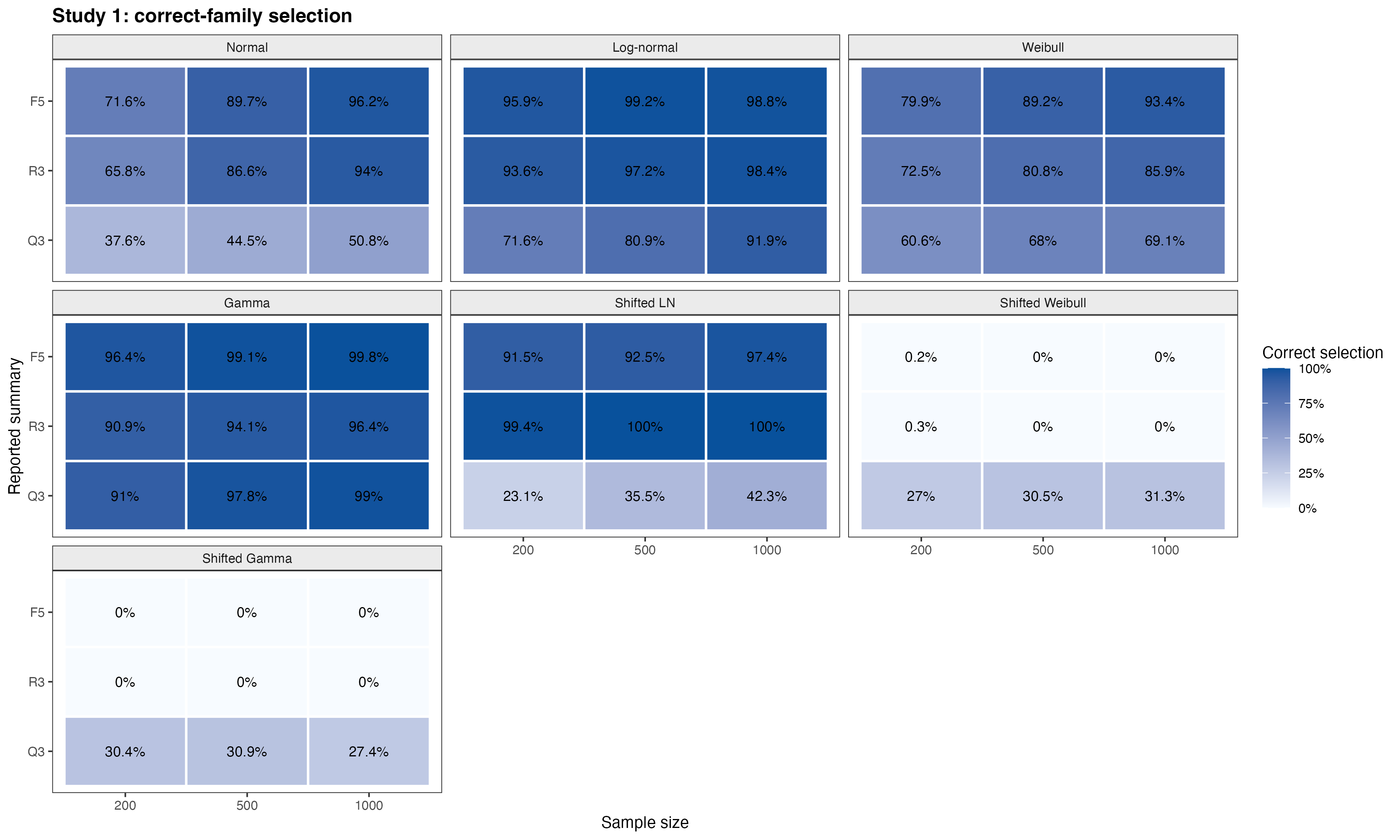}
\caption{Study 1 correct-family selection frequencies, shown separately by
sample size and reported-summary scenario for each true distribution. Q3, R3,
and F5 denote quartiles, minimum--median--maximum, and the five-element
summary, respectively. The same prespecified candidate-eligibility rules were
used throughout.}
\label{fig:study1-selection-heatmaps}
\end{figure}

The heatmaps in Figure \ref{fig:study1-selection-heatmaps} show that selection generally improved with increasing sample
size, but the gain depended strongly on the reported summary. F5 and R3 were
usually more discriminating than Q3 for N, LN, Weibull, and SLN, consistent
with the value of tail information for distinguishing families with similar
central quantiles. The shifted gamma and shifted Weibull panels reveal a
different phenomenon. Under the prespecified eligibility rules, F5 and R3
almost never selected either generating family; F5 correct-selection frequencies
were essentially zero for shifted gamma and shifted Weibull. Q3 retained
modest correct-selection rates of roughly 27--31\%. The resulting substitution
of other eligible families explains the comparatively large F5 SD MdASEs for
these two truths.

\subsection{Study 2: moderate variability}

Study 2 repeated Study 1 with population SD 10; means, shifts, candidate
families, sample sizes, replicate counts, and fitting options were otherwise
unchanged. The proposed method had the
smallest displayed MdASE in 20 of 42 cells: 11 mean cells and nine SD cells.
Tang-MDE and Tang-wQE attained the smallest displayed MdASE in 10 and seven
cells, respectively, principally in configurations where the candidate
families were weakly distinguishable. Secondary arithmetic-mean summaries are
reported in the Supplement.

{\scriptsize
\begin{longtable}{llrrrr}
\caption{MdASE comparison for Study 2, aggregated by the median over $n=200,500,1000$. For each estimand, the table reports the proposed estimator and the existing method with the smallest MdASE; boldface identifies the smaller MdASE (both are bolded for a tie).}\label{tab:main-study2-mase}\\
\toprule Truth & Summary & \shortstack{Proposed\\ mean} & \shortstack{Best existing\\ mean} & \shortstack{Proposed\\ SD} & \shortstack{Best existing\\ SD} \\ \midrule
G & F5 & \textbf{0.017} & \textbf{0.017} (Tang-MDE) & \textbf{0.040} & 0.042 (Tang-MDE) \\
LN & F5 & 0.022 & \textbf{0.021} (Shi-LN) & 0.076 & \textbf{0.063} (Box--Cox) \\
N & F5 & 0.015 & \textbf{0.011} (Luo) & 0.023 & \textbf{0.022} (Shi-N) \\
SG & F5 & \textbf{0.016} & 0.108 (Luo) & \textbf{0.034} & 0.046 (Luo) \\
SLN & F5 & \textbf{0.022} & 0.122 (Luo) & \textbf{0.051} & 0.063 (Luo) \\
SW & F5 & \textbf{0.015} & 0.095 (Luo) & \textbf{0.030} & 0.032 (Shi-N) \\
W & F5 & \textbf{0.018} & 0.020 (Tang-MDE) & 0.043 & \textbf{0.042} (Tang-MDE) \\
G & Q3 & 0.026 & \textbf{0.025} (Tang-wQE) & 0.068 & \textbf{0.066} (Tang-wQE) \\
LN & Q3 & 0.037 & \textbf{0.026} (Shi-LN) & 0.136 & \textbf{0.095} (Shi-LN) \\
N & Q3 & 0.038 & \textbf{0.013} (Wan) & \textbf{0.029} & \textbf{0.029} (Tang-MDE) \\
SG & Q3 & 0.125 & \textbf{0.084} (MLN) & 0.131 & \textbf{0.065} (Tang-MDE) \\
SLN & Q3 & \textbf{0.027} & 0.061 (MLN) & \textbf{0.115} & 0.180 (MLN) \\
SW & Q3 & 0.130 & \textbf{0.099} (MLN) & 0.061 & \textbf{0.034} (Luo) \\
W & Q3 & 0.028 & \textbf{0.027} (Tang-wQE) & \textbf{0.071} & \textbf{0.071} (Tang-MDE) \\
G & R3 & \textbf{0.039} & \textbf{0.039} (Tang-wQE) & 0.077 & \textbf{0.075} (QE) \\
LN & R3 & 0.041 & \textbf{0.040} (Shi-LN) & 0.097 & \textbf{0.089} (Shi-LN) \\
N & R3 & 0.028 & \textbf{0.021} (Luo) & 0.061 & \textbf{0.056} (Luo) \\
SG & R3 & \textbf{0.041} & 0.134 (Tang-wQE) & 0.113 & \textbf{0.081} (Luo) \\
SLN & R3 & \textbf{0.084} & 0.135 (Tang-wQE) & \textbf{0.237} & 0.255 (Luo) \\
SW & R3 & \textbf{0.033} & 0.121 (Tang-wQE) & \textbf{0.061} & 0.067 (QE) \\
W & R3 & \textbf{0.042} & \textbf{0.042} (Tang-MDE) & 0.080 & \textbf{0.076} (Tang-MDE) \\
\bottomrule
\end{longtable}
\noindent\textit{Note:} F5 denotes the five-element summary $(X_{(1)},Q_1,M,Q_3,X_{(n)})$; R3 denotes $(X_{(1)},M,X_{(n)})$; and Q3 denotes $(Q_1,M,Q_3)$. N, LN, W, G, SLN, SW, SG, B, LLN, and CLLN denote normal, log-normal, Weibull, Gamma, shifted log-normal, shifted Weibull, shifted Gamma, Beta, log-log-normal, and complementary-log-log-normal, respectively.
}

\begin{figure}[H]
\centering
\includegraphics[width=.98\textwidth]{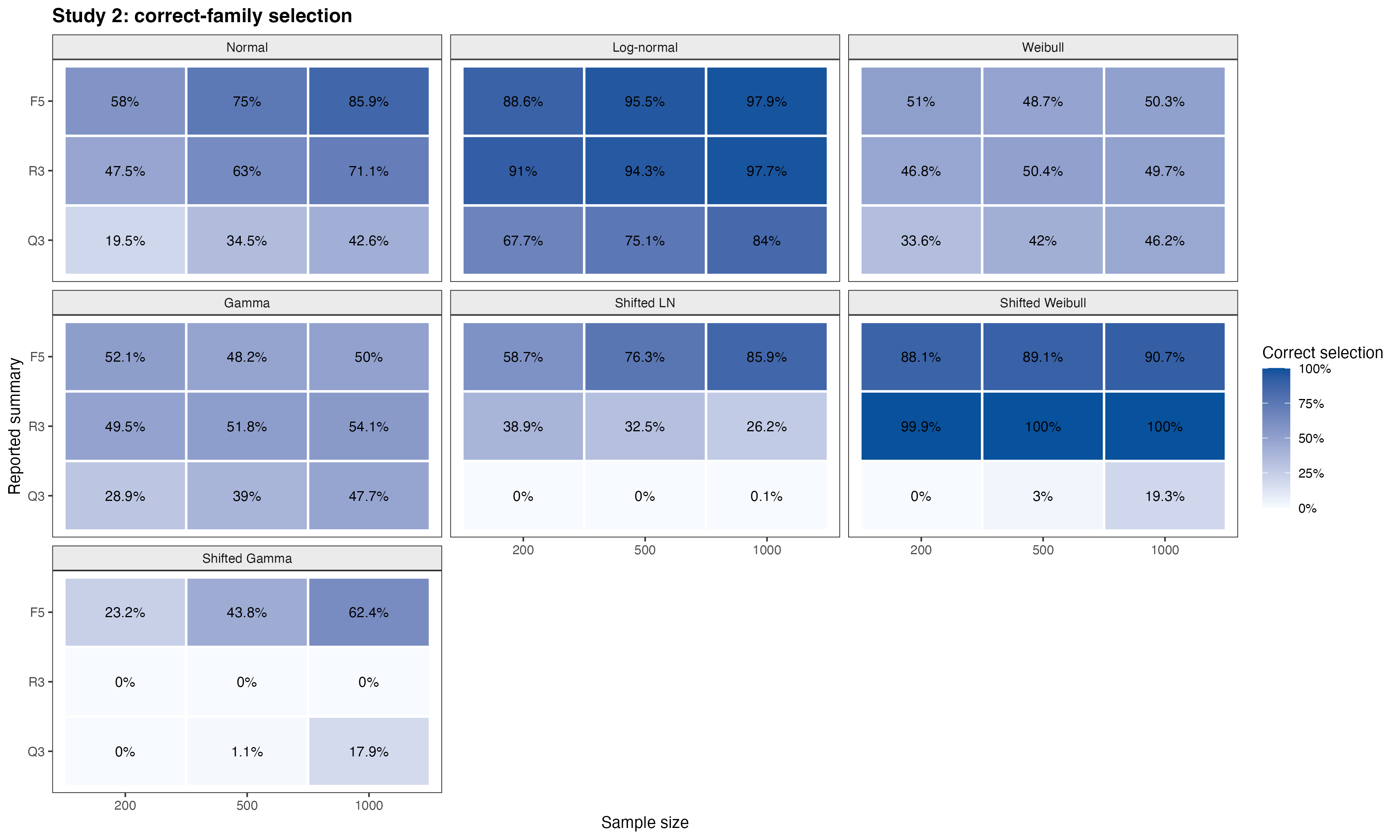}
\caption{Study 2 correct-family selection frequencies, shown separately by
sample size and reported-summary scenario for each true distribution. Q3, R3,
and F5 denote quartiles, minimum--median--maximum, and the five-element
summary, respectively.}
\label{fig:study2-selection-heatmaps}
\end{figure}

Study 2 reinforces the distinction between increasing information and genuine
identifiability, as shown in Figure \ref{fig:study2-selection-heatmaps}. Selection of N, LN, and the shifted families generally
improved with $n$ when F5 was available, whereas Q3 remained weak for several
shifted families. Unshifted gamma and Weibull were selected at roughly 50\%
under F5 and R3 even at $n=1000$. This is expected rather than a failure of the
algorithm: at mean 10 and SD 10, both calibrated models reduce to the same
exponential distribution, so no summary statistic can distinguish their
family labels. The near-perfect R3 selection of shifted Weibull, together with
zero shifted-gamma selection under R3, similarly demonstrates that aggregate
correct-selection percentages can conceal directional confusion between close
competitors.

\subsection{Study 3: continuous proportions}

The true and candidate families were beta, log-log transformed normal, and
complementary-log-log transformed normal, each calibrated to mean 0.70 and SD
0.25. All candidates had two parameters, so AIC and BIC induced the same
ranking. With all
distribution-fitting procedures using the same candidate library, the proposed
method attained the smallest displayed MdASE in 14 of the 18
truth--scenario--estimand cells: six mean cells and eight SD cells. Tang-wQE
and QE attained the smallest displayed MdASE in four and three cells,
respectively. Secondary arithmetic-mean summaries are reported in the
Supplement. Under
complementary-log-log-normal generation, occasional beta selections generated
large squared errors, but their effect was attenuated under the robust MdASE
criterion; the complete RMSE results remain available in the Supplement.

{\scriptsize
\begin{longtable}{llrrrr}
\caption{MdASE comparison for Study 3, aggregated by the median over $n=200,500,1000$. For each estimand, the table reports the proposed estimator and the existing method with the smallest MdASE; boldface identifies the smaller MdASE (both are bolded for a tie).}\label{tab:main-study3-mase}\\
\toprule Truth & Summary & \shortstack{Proposed\\ mean} & \shortstack{Best existing\\ mean} & \shortstack{Proposed\\ SD} & \shortstack{Best existing\\ SD} \\ \midrule
B & F5 & \textbf{0.013} & \textbf{0.013} (Tang-wQE) & \textbf{0.017} & 0.021 (Tang-MDE) \\
CLLN & F5 & 0.013 & \textbf{0.011} (Tang-wQE) & \textbf{0.018} & 0.019 (QE) \\
LLN & F5 & \textbf{0.013} & \textbf{0.013} (QE) & \textbf{0.023} & 0.024 (QE) \\
B & Q3 & \textbf{0.021} & \textbf{0.021} (QE) & \textbf{0.033} & 0.034 (QE) \\
CLLN & Q3 & 0.013 & \textbf{0.011} (Tang-wQE) & 0.021 & \textbf{0.016} (Tang-wQE) \\
LLN & Q3 & \textbf{0.016} & 0.017 (QE) & \textbf{0.028} & 0.029 (QE) \\
B & R3 & \textbf{0.029} & 0.033 (Tang-wQE) & \textbf{0.042} & 0.069 (Tang-wQE) \\
CLLN & R3 & 0.031 & \textbf{0.028} (QE) & \textbf{0.042} & 0.059 (QE) \\
LLN & R3 & \textbf{0.031} & 0.040 (QE) & \textbf{0.046} & 0.063 (QE) \\
\bottomrule
\end{longtable}
\noindent\textit{Note:} F5 denotes the five-element summary $(X_{(1)},Q_1,M,Q_3,X_{(n)})$; R3 denotes $(X_{(1)},M,X_{(n)})$; and Q3 denotes $(Q_1,M,Q_3)$. N, LN, W, G, SLN, SW, SG, B, LLN, and CLLN denote normal, log-normal, Weibull, Gamma, shifted log-normal, shifted Weibull, shifted Gamma, Beta, log-log-normal, and complementary-log-log-normal, respectively.
}

\begin{figure}[H]
\centering
\includegraphics[width=.98\textwidth]{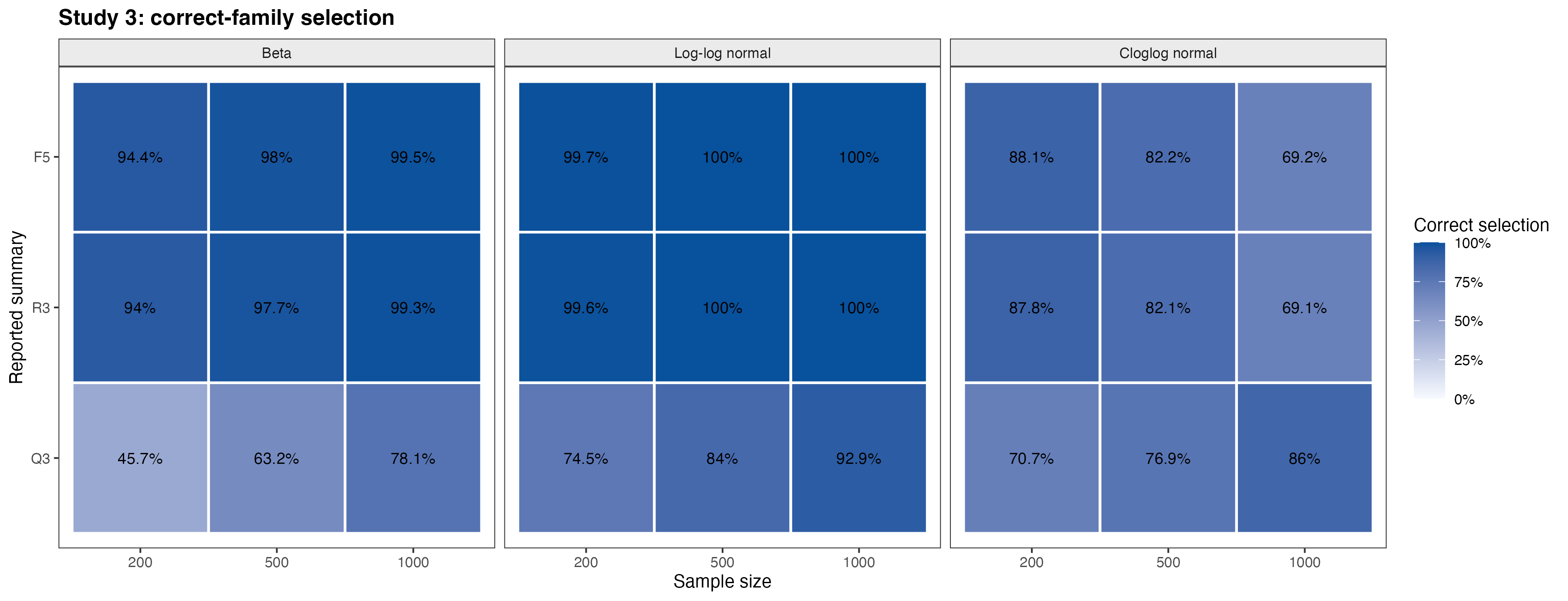}
\caption{Study 3 correct-family selection frequencies for continuous
proportions, shown separately by sample size and reported-summary scenario for
each true distribution. Q3, R3, and F5 denote quartiles,
minimum--median--maximum, and the five-element summary, respectively.}
\label{fig:study3-selection-heatmaps}
\end{figure}

For proportions, as shown in Figure \ref{fig:study3-selection-heatmaps}, correct selection of beta and LLN increased with sample size
in all three reporting scenarios, and LLN was essentially perfectly identified
from F5 or R3. CLLN selection from Q3 also improved from 70.7\% at $n=200$ to
86.0\% at $n=1000$. In contrast, CLLN selection from F5 and R3 declined from
about 88\% to 69\%, with the additional selections going almost entirely to
beta. This systematic reversal would have been hidden by pooling the nine
settings in a boxplot. It indicates that, for these summaries and the working
selection criterion, increasing $n$ can sharpen a persistent beta--CLLN
preference rather than guarantee recovery of the generating label. The moment-
reconstruction results should therefore remain the primary performance
criterion, with family-selection frequencies treated as a diagnostic.

\subsection{Study 4: bootstrap inference}

Study 4 used the seven families and calibration of Study 1, but only $n=500$
and the five-element summary. This restriction was adopted because the nested
selection-refitting bootstrap is computationally expensive. For each of 1,000
outer replicates per family, all seven candidates were fitted and selected by
BIC. Then $B=500$ parametric-bootstrap samples were generated from the selected
fit; all candidates were refitted and BIC selection repeated in every sample.
Thus, the study comprised 7,000 outer datasets and 3.5 million bootstrap
datasets, with seven candidate fits attempted for each dataset. The
same prespecified candidate-eligibility rules used in Studies 1--3 were
retained. Coverage targeted the population mean and SD.

\begin{figure}[H]
\centering
\includegraphics[width=.94\textwidth]{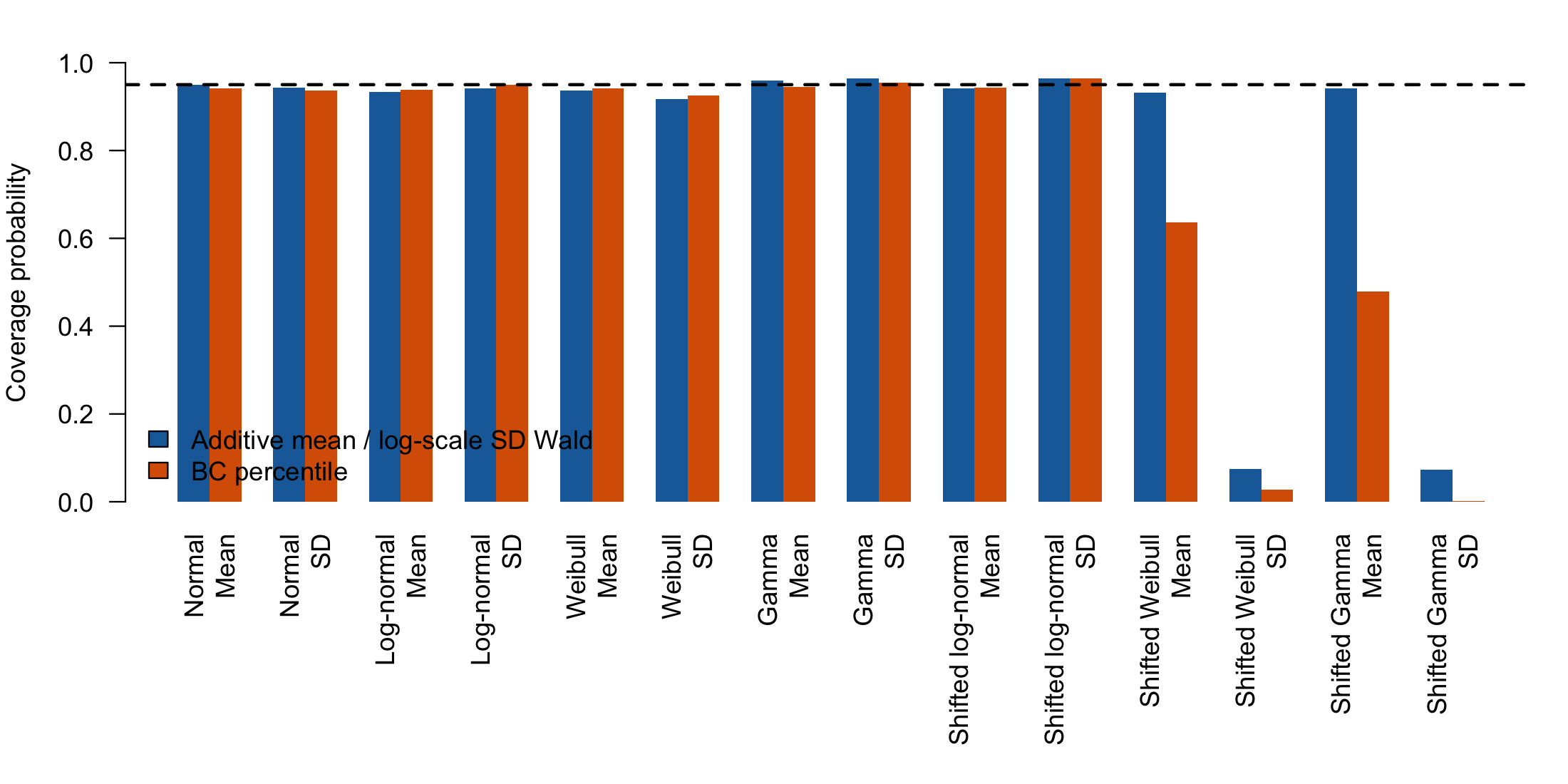}
\caption{Coverage probabilities of 95\% Wald and bias-corrected percentile
intervals in Study 4. The Wald CP is the additive Wald CP for mean rows and the
log-scale Wald CP for SD rows. Coverage is evaluated against the fixed
population mean and fixed population SD. The dashed line denotes nominal 95\%
coverage.}
\label{fig:study4-wald}
\end{figure}

Let $\widehat{\mathrm{SE}}_{\mathrm{boot}}$ be the SD of the bootstrap
estimates. For the mean, Wald intervals were
$\widehat\mu\pm1.96\widehat{\mathrm{SE}}_{\mathrm{boot}}(\widehat\mu)$.
For the SD, positivity was preserved using the delta-method log-scale interval
\[
 \exp\left\{\log(\widehat\sigma)\pm
 1.96\frac{\widehat{\mathrm{SE}}_{\mathrm{boot}}(\widehat\sigma)}
 {\widehat\sigma}\right\}.
\]
Bias-corrected (BC) percentile intervals were also evaluated for both
estimands. All outer fits and all bootstrap refits succeeded. Overall, coverage for the mean was generally
satisfactory, and coverage for the SD was satisfactory in most cases; see Figure \ref{fig:study4-wald}. Average
bootstrap SEs were generally close to empirical SDs for N, LN, W, G, and SLN.
For these five families, additive Wald/BC coverage for the mean
ranged from 0.934 to 0.959/0.938 to 0.944, while log-scale Wald/BC coverage for the SD
coverage ranged from 0.918 to 0.965/0.926 to 0.964. For SW and SG data, BIC selected SLN in 99.4\% and 97.4\% of the
replicates, respectively. This model-selection misspecification produced large
positive SD biases (16.205 and 20.963). The parametric bootstrap generated
samples from the selected, misspecified model and repeated the same restricted
selection; it therefore estimated conditional sampling variability but could
not correct the structural selection bias. Log-SD Wald coverage was only
0.074 and 0.073 for SW and SG, and BC SD coverage was 0.028 and 0.002.
The additive Wald intervals for the mean achieved coverage of 0.932 and 0.942 partly
because their bootstrap SEs were inflated, whereas the more distribution-
sensitive BC mean intervals covered only 0.637 and 0.479. Neither
interval construction corrected the selected-model bias. The overall
assessment of generally satisfactory mean coverage and satisfactory SD
coverage in most cases has important family-specific exceptions; in particular,
the apparently high mean Wald coverage for SW and SG should not be interpreted
as successful calibration.
These findings describe only the investigated configuration: $n=500$, the
five-element summary, and the seven generating and candidate families specified
above. They do not establish bootstrap calibration for other sample sizes,
three-element summaries, different candidate libraries, or other underlying
distributions.

{\small\setlength{\tabcolsep}{3pt}
\begin{longtable}{llrrrrrr}
\caption{Bootstrap inferential performance in Study 4 ($n=500$, five-element summaries, and $B=500$ bootstrap samples). Coverage is evaluated against the fixed population mean and fixed population SD. Wald coverage uses the ordinary additive interval for the population mean and the delta-method log-scale interval for the population SD. BC denotes the bias-corrected percentile interval.}\label{tab:study4-inference}\\
\toprule True distribution & Estimand & True & Bias & \shortstack{Empirical\\ SD} & \shortstack{Average\\ bootstrap SE} & \shortstack{Additive mean /\\ log-scale SD\\ Wald CP} & \shortstack{BC percentile\\ CP} \\ \midrule
N & Mean & 50.000 & -0.021 & 0.884 & 0.868 & 0.949 & 0.941 \\
N & SD & 18.000 & 0.017 & 0.841 & 0.813 & 0.943 & 0.937 \\
LN & Mean & 10.000 & -0.008 & 0.886 & 0.873 & 0.934 & 0.938 \\
LN & SD & 18.000 & 0.073 & 3.053 & 3.047 & 0.942 & 0.950 \\
W & Mean & 10.000 & -0.112 & 1.001 & 1.027 & 0.936 & 0.942 \\
W & SD & 18.000 & -0.502 & 2.803 & 2.807 & 0.918 & 0.926 \\
G & Mean & 10.000 & 0.048 & 1.079 & 1.080 & 0.959 & 0.944 \\
G & SD & 18.000 & 0.170 & 2.440 & 2.504 & 0.964 & 0.955 \\
SLN & Mean & 10.000 & 0.017 & 1.037 & 1.045 & 0.942 & 0.943 \\
SLN & SD & 18.000 & 0.095 & 3.001 & 3.099 & 0.965 & 0.964 \\
SW & Mean & 10.000 & 2.581 & 1.384 & 2.243 & 0.932 & 0.637 \\
SW & SD & 18.000 & 16.205 & 5.895 & 8.285 & 0.074 & 0.028 \\
SG & Mean & 10.000 & 3.122 & 1.641 & 3.182 & 0.942 & 0.479 \\
SG & SD & 18.000 & 20.963 & 7.640 & 11.937 & 0.073 & 0.002 \\
\bottomrule
\end{longtable}
}

\subsection{Adjacent-sample-size sensitivity analysis}

The current implementation uses an exact finite-sample order-statistic
likelihood when all reported Type~7 quantiles have integer ranks and a
rank-based working likelihood otherwise. We conducted an
adjacent-sample-size sensitivity analysis by comparing
$(200,201)$, $(500,501)$, and $(1000,1001)$. In each pair, the first sample
size required interpolation at one or more quartile or median ranks, whereas
all three ranks were integers for the second. Normal, LN, Weibull, and gamma
distributions were calibrated to population mean 10 and SD 3. We considered
Q3 and F5 summaries with 1,000 replicates per setting. To isolate the
likelihood approximation from model-selection error, the fitted family was
fixed at the generating family and no SD/IQR restriction was imposed.

\begin{table}[H]
\centering
\caption{Adjacent-sample-size sensitivity analysis for noninteger versus
integer Type~7 ranks. Each entry summarizes eight comparisons (four generating
families and two summary scenarios).}
\label{tab:working-likelihood-sensitivity}
\begin{tabular}{llcc}
\toprule
Sample-size pair & Estimand &
Mean absolute difference in & Mean RMSE ratio \\
$(n_{\mathrm{nonint}}/n_{\mathrm{int}})$ & & absolute relative bias &
$(\mathrm{noninteger}/\mathrm{integer})$ \\
\midrule
200/201   & Mean & 0.0005 & 1.021 \\
200/201   & SD   & 0.0020 & 1.022 \\
500/501   & Mean & 0.0003 & 1.006 \\
500/501   & SD   & 0.0018 & 1.019 \\
1000/1001 & Mean & 0.0002 & 0.984 \\
1000/1001 & SD   & 0.0008 & 1.009 \\
\bottomrule
\end{tabular}
\begin{minipage}{0.94\textwidth}
\footnotesize\textit{Notes:} The first member of each adjacent sample-size pair
has noninteger Type~7 quartile or median ranks and uses the rank-based working
likelihood; the second has integer ranks and uses the finite-sample
order-statistic likelihood. This comparison is not a direct validation against
an exact interpolated-quantile likelihood.
The fitted family was fixed at the generating family. Generating distributions
were normal, LN, Weibull, and Gamma, each with population mean 10 and SD 3.
The two scenarios were Q3 and F5. Each cell used 1,000 replicates. A positive
bias difference indicates greater absolute relative bias for the working
likelihood. Across all 48 individual comparisons, RMSE ratios ranged from
0.934 to 1.065.
\end{minipage}
\end{table}

The mean absolute difference in absolute relative bias was at most 0.0020
across the sample-size-pair and estimand summaries. Mean noninteger-to-integer
rank RMSE ratios ranged from 0.984 to 1.022, and the 48 individual ratios ranged from
0.934 to 1.065. Thus, under the four correctly specified families and sample
sizes examined, reconstruction accuracy was similar between adjacent sample
sizes having noninteger and integer Type~7 ranks. Because adjacent sample sizes
do not provide identical sampling experiments, this adjacent-sample-size
analysis is a practical sensitivity assessment of the implemented
approximation, not a direct validation against an exact
interpolated-quantile likelihood.

\subsection{Overall summary}
Overall, five-element summaries provided the most reliable reconstruction.
Family selection need not recover the true label to yield accurate moments,
but weakly identified fits can materially affect tail moments
and bootstrap inference. In comparator-specific paired analyses restricted to
cells where both procedures were applicable, the proposed method had the
smaller median aggregate MdASE against every individual comparator.
At the more granular truth--scenario--estimand level, it attained the smallest
displayed MdASE in 27 of 42 cells in Study 1, 20 of 42 in Study 2, and 14 of 18
in Study 3, but did not lead in every configuration. Tied minima are credited
to every tied method.
Accordingly, the proposed
method demonstrated better aggregate point performance across the generating
distributions, summary scenarios, and estimands considered, but it did not
uniformly dominate every comparator in every setting; Tang-wQE, Tang-MDE,
Box--Cox, and other estimators were superior in selected configurations; in particular, a comparator is expected to perform well if the underlying distribution is correctly specified.
As a practical guide, candidate sets and fitting rules should therefore be prespecified from
subject-matter knowledge and accompanied by candidate-level diagnostics.

\section{Complete-data reconstruction benchmark}
\label{sec:real-applications}

\subsection{Data sources and analysis}

We conducted a reconstruction benchmark using 14 publicly available medical
datasets and one
continuous variable from each. The first group comprised preoperative
prostate-specific antigen, intubation time, body mass index, whole-gut transit
time, birth weight, serum bilirubin, and progesterone-receptor concentration.
These data were obtained from the \texttt{medicaldata}, \texttt{survival}, and
\texttt{TH.data} R packages and their associated source studies
\citep{Higgins2021,Fleming1991,Schumacher1994}. The second group was obtained
from the Vanderbilt University Department of Biostatistics data repository
(\url{https://hbiostat.org/data/}) and comprised abdominal circumference,
stabilized glucose, forced expiratory volume, day-1 bilirubin, baseline
ejection fraction, time from diagnosis to randomization in a lung-cancer
trial, and serum prostatic acid phosphatase. Sample sizes ranged from 94 to
5,735. The complete-data sample means and SDs were treated as the reconstruction
targets. Dataset descriptions, source links, and variable-level results are
provided in the Supplement.

Datasets and variables were selected using prespecified practical eligibility
rules intended to reduce selective inclusion. A dataset had to be publicly
downloadable without a restricted-data application, contain individual-level
medical or clinical observations, and provide at least 50 finite observations
for an eligible variable. An eligible variable had to be numeric,
continuous or quasi-continuous, clinically interpretable, and have at least 10
distinct finite values; identifiers, categorical codes, binary variables,
ordinal scores, and censoring indicators were excluded. One variable was
chosen from each dataset before fitting any reconstruction method. When
several variables were eligible, we selected a clinically central variable
while seeking diversity in scale, skewness, and tail behavior. Selection was
not based on the fitted family, reconstruction error, or the relative
performance of any method. Missing and nonfinite observations were removed,
and no winsorization, trimming, or transformation was applied before computing
the summaries. The resulting collection is a purposive benchmark rather than
a systematic or representative sample of medical datasets.

This analysis is not an external application in which only published summaries
were available. We had access to the complete individual-level observations,
which were used to calculate the reference sample mean and SD and to construct
each reduced summary. Every reconstruction method was then given only the
sample size and the corresponding Q3, R3, or F5 summary; the complete data were
not used in fitting. Consequently, the analysis evaluates how accurately the
methods reconstruct known complete-data statistics under realistic empirical
distributions. It does not demonstrate performance in an application where the
complete-data targets are genuinely unavailable.

Each variable was reduced to the three reporting scenarios in
Equation~\eqref{eq:scenarios}. The proposed method considered normal,
log-normal, Weibull, gamma, shifted log-normal, shifted Weibull, and shifted
gamma candidates and selected the model with the smallest BIC. For the
benchmark, BIC was prespecified as the sole selection criterion; the
AIC--BIC sensitivity comparison was confined to the simulation studies. For the
quartile and five-element summaries, nonnormal fits were required to satisfy
$\widehat\sigma/\mathrm{IQR}\leq3$. Boundary fits were retained as diagnostics
but were not eligible for automatic selection
(\texttt{allow\_boundary=FALSE}). The comparison included Hozo, Wan, Luo,
Shi-normal, Shi-log-normal, QE, Box--Cox, MLN, Tang-wQE, and Tang-MDE whenever
the method was applicable. Tang-wQE and Tang-MDE were fitted over the normal,
log-normal, gamma, and Weibull families and used the sum of squared errors for
family selection. Their candidate set excluded beta because none of the
benchmark outcomes were continuous proportions on $(0,1)$. For the proposed
method, working-model standard errors for
the fitted population moments were obtained using 1,000 parametric bootstrap
samples, with candidate fitting and BIC selection repeated in every bootstrap
sample. These standard errors do not represent conditional prediction
uncertainty for the observed datasets' unreported sample statistics.

Because the outcomes have different units and scales, benchmark performance was
summarized using mean absolute standardized reconstruction error (MASRE). This
is an empirical discrepancy from an observed complete-data target, not bias in
the repeated-sampling sense. For dataset $d$, let
$\bar X_d$ and $S_d$ denote the directly observed sample mean and SD, and let
$\widehat{\bar X}_d$ and $\widehat S_d$ be their reconstructions. Across $D$
datasets, we defined
\begin{equation}
 \operatorname{MASRE}_{\mathrm{mean}}
 =\frac{1}{D}\sum_{d=1}^{D}
 \left|\frac{\widehat{\bar X}_d-\bar X_d}{S_d}\right|,
 \qquad
 \operatorname{MASRE}_{\mathrm{SD}}
 =\frac{1}{D}\sum_{d=1}^{D}
 \left|\frac{\widehat S_d-S_d}{S_d}\right|.
 \label{eq:real-masre}
\end{equation}
Thus, the mean error is expressed in observed-SD units, whereas the SD error is
expressed relative to the observed SD. Smaller values indicate more accurate
reconstruction. The primary comparison used a common dataset set within each
summary scenario: all 14 datasets for Q3 and the 13 datasets for R3 and F5 on
which every method applicable to that scenario produced finite mean and SD
estimates. Hozo was omitted from the Q3 and F5 intersections because it is not
defined for those scenarios. Each table entry reports its contributing dataset
count. As a complementary analysis, every comparator was paired with the
proposed method on that comparator's own finite dataset set. Structural
inapplicability and numerical failure were counted separately rather than
being silently discarded; the complete counts and paired comparisons are in
the Supplement.

\subsection{Results}

\begin{table}[H]
\centering
\caption{Mean absolute standardized reconstruction error on the common dataset set for each summary scenario. Each entry is MASRE with the number of contributing datasets in parentheses. Q3 uses 14 datasets; R3 and F5 use the 13 datasets for which every method applicable to that scenario produced finite mean and SD estimates. Smaller values are better; rounded minima are bold.}
\label{tab:real-masre}
\small
\setlength{\tabcolsep}{3.2pt}
\begin{tabular}{lrrrrrr}
\toprule
& \multicolumn{3}{c}{Reconstructed mean} & \multicolumn{3}{c}{Reconstructed SD}\\
\cmidrule(lr){2-4}\cmidrule(lr){5-7}
Method & Q3 & R3 & F5 & Q3 & R3 & F5\\
\midrule
Proposed BIC & \textbf{0.096 (14)} & \textbf{0.109 (13)} & 0.105 (13) & \textbf{0.296 (14)} & 0.412 (13) & 0.372 (13) \\
Hozo & -- (0) & 0.233 (13) & -- (0) & -- (0) & 0.350 (13) & -- (0) \\
Wan & 0.185 (14) & 1.093 (13) & 0.468 (13) & 0.447 (14) & 0.349 (13) & \textbf{0.155 (13)} \\
Luo & 0.182 (14) & 0.141 (13) & 0.107 (13) & 0.447 (14) & 0.349 (13) & \textbf{0.155 (13)} \\
Shi normal & 0.182 (14) & 0.141 (13) & 0.107 (13) & 0.447 (14) & 0.349 (13) & 0.243 (13) \\
Shi log-normal & 0.188 (14) & 0.192 (13) & 0.108 (13) & 1.312 (14) & 0.528 (13) & 0.322 (13) \\
QE & 0.172 (14) & 0.197 (13) & 0.116 (13) & 1.154 (14) & 0.407 (13) & 0.658 (13) \\
Box--Cox & 0.147 (14) & 0.110 (13) & \textbf{0.097 (13)} & 0.493 (14) & 0.289 (13) & 0.317 (13) \\
MLN & 0.178 (14) & 0.136 (13) & 0.112 (13) & 0.883 (14) & 0.337 (13) & 0.348 (13) \\
Tang-wQE & 0.194 (14) & 0.157 (13) & 0.222 (13) & 1.510 (14) & \textbf{0.288 (13)} & 0.358 (13) \\
Tang-MDE & 0.120 (14) & 0.159 (13) & 0.148 (13) & 0.366 (14) & 0.295 (13) & 0.242 (13) \\
\bottomrule
\end{tabular}
\end{table}

On the common dataset sets, as shown in Table \ref{tab:real-masre}, the proposed method had the smallest MASRE for
both estimands when quartiles were available: 0.096 for the mean and 0.296 for
the SD. It also had the smallest mean MASRE for the range summary (0.109),
although Tang-wQE had the smallest SD MASRE (0.288). With five-element summaries, Box--Cox had the
smallest mean MASRE (0.097), while Luo and Wan had the smallest SD MASRE (0.155).
The proposed method remained competitive for the five-element mean
(MASRE 0.105) but was less accurate for the SD (0.372). Tang-MDE remained
competitive, with mean MASREs of 0.120, 0.159, and 0.148 and SD MASREs of
0.366, 0.295, and 0.242 for quartile, range, and five-element summaries,
respectively. Tang-wQE attained the smallest SD MASRE with the range summary
but was less stable for quartile-based SD estimation, largely because of one
progesterone-receptor reconstruction.

The availability audit found no numerical optimization failures. All missing
cells were structural: Hozo is defined only for R3, and Shi log-normal,
Box--Cox, and MLN require positive reported values and therefore excluded one
dataset under R3 and F5. Paired proposed-versus-comparator results led to the
same qualitative conclusions and are reported in the Supplement with their
pair-specific dataset counts.

Performance varied substantially across outcomes. The methods generally
reconstructed central or moderately skewed outcomes well, including abdominal
circumference, forced expiratory volume, body mass index, and ejection
fraction. All procedures had difficulty with variables containing isolated
extreme observations. For example, serum prostatic acid phosphatase had an
observed mean of 12.18 and SD of 62.17, driven partly by a maximum near 1,000;
these tail contributions could not be reliably recovered from a few reported
order statistics. Similar instability arose for whole-gut transit time and
progesterone-receptor concentration. These findings illustrate that even a
well-fitting distribution for the reported quantiles need not identify the
unobserved tail. Candidate-level diagnostics, working-model uncertainty for
the fitted population moments, and clinical knowledge about plausible support
and tail behavior should therefore accompany the selected reconstruction.

\begin{figure}[H]
\centering
\includegraphics[width=\textwidth]{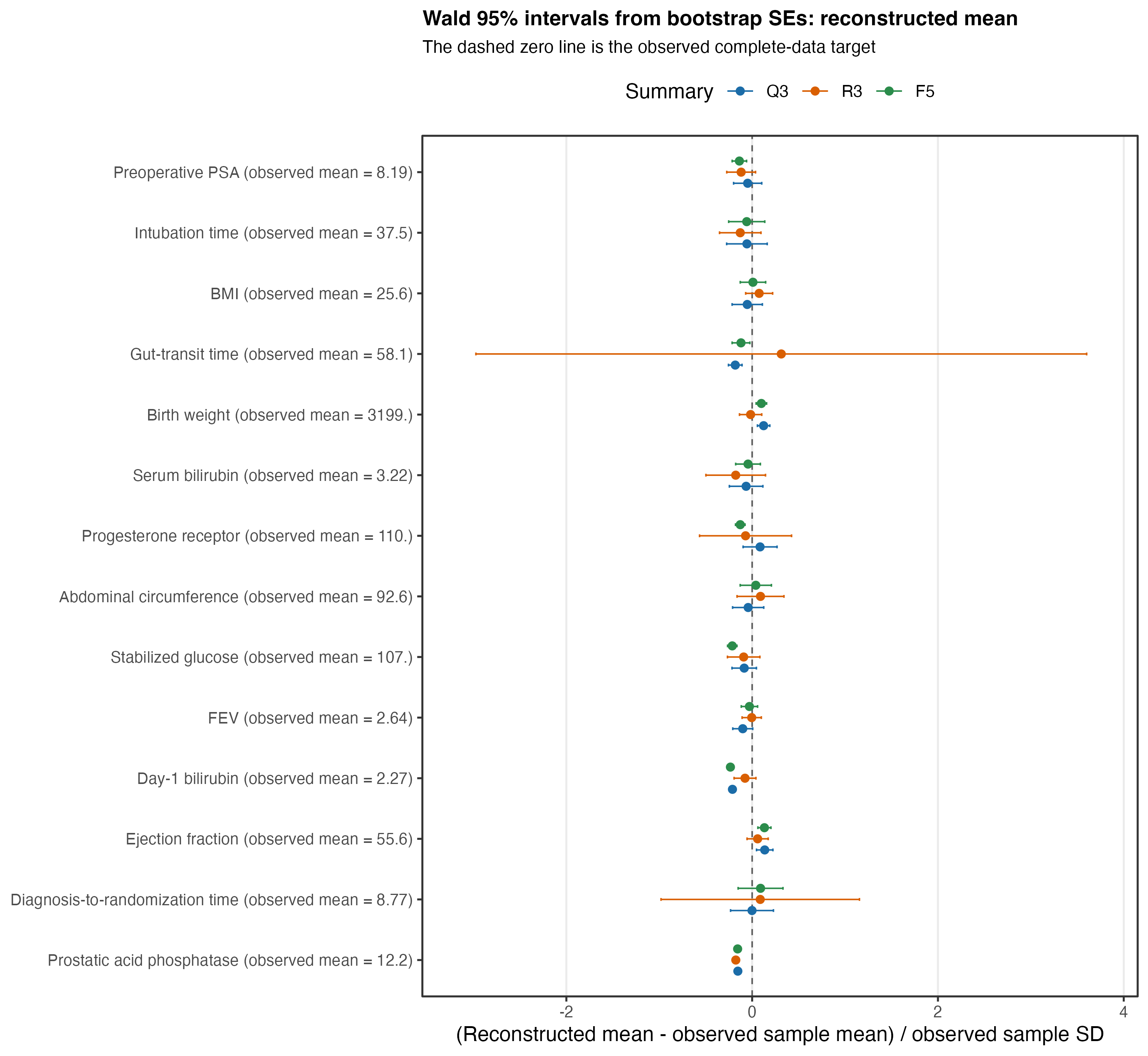}
\caption{Wald 95\% intervals for reconstructed means using 1,000-bootstrap
standard errors. Points and intervals are standardized by the observed sample
SD; the dashed zero line denotes the observed complete-data sample mean, whose
raw value is shown in each row label. Q3 denotes quartiles, R3 denotes minimum,
median, and maximum, and F5 denotes the five-element summary.}
\label{fig:benchmark-wald-mean}
\end{figure}

\begin{figure}[H]
\centering
\includegraphics[width=\textwidth]{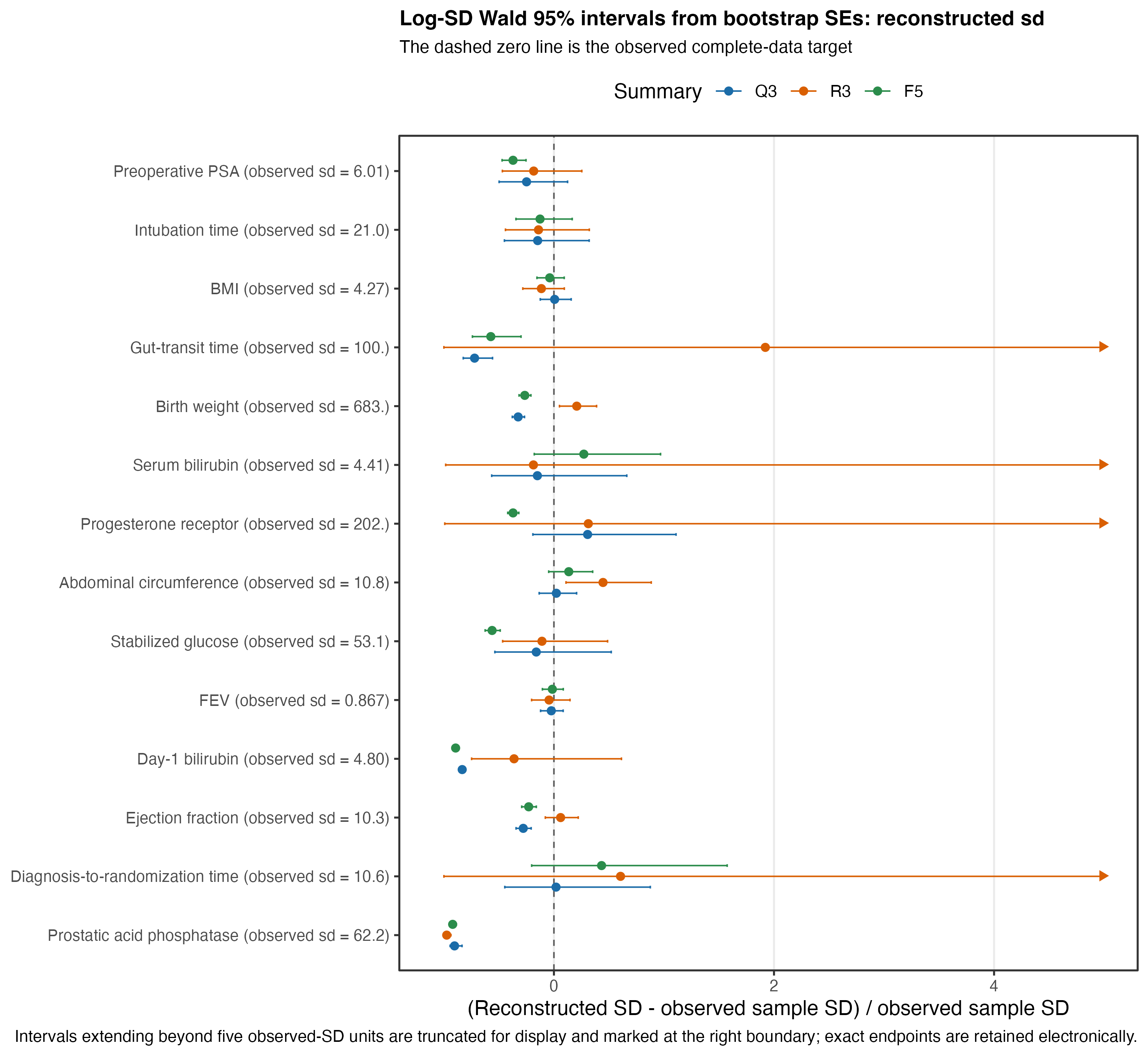}
\caption{Log-SD Wald 95\% intervals for reconstructed SDs using 1,000-bootstrap
standard errors and the delta method. Points and intervals are standardized by the observed sample
SD; the dashed zero line denotes the observed complete-data sample SD, whose
raw value is shown in each row label. Intervals extending beyond five observed-
SD units are truncated for display and marked at the right boundary; their
exact endpoints are retained in the electronic results. Q3 denotes quartiles, R3 denotes minimum, median, and maximum, and F5
denotes the five-element summary.}
\label{fig:benchmark-wald-sd}
\end{figure}

We summarize bootstrap uncertainty  in
Table~\ref{tab:benchmark-bootstrap-se} and Figures~\ref{fig:benchmark-wald-mean}
and~\ref{fig:benchmark-wald-sd}. To make uncertainty comparable across
variables measured on different scales, both the reconstruction discrepancy
and its bootstrap standard error were divided by the observed sample SD. The
median standardized bootstrap SE was 0.072, 0.084, and 0.042 for reconstructed
means under Q3, R3, and F5 summaries, respectively, and 0.079, 0.192, and
0.052 for reconstructed SDs. Mean standardized SEs were generally similar
except for R3-based SD reconstruction, for which a very wide interval for
whole-gut transit time increased the mean to 7.440. This contrast between the
mean and median again demonstrates the sensitivity of uncertainty summaries to
rare tail-instability cases. The additive mean/log-scale SD Wald and BC percentile
target-inclusion proportions were identical for Q3 (0.643 for both estimands)
and F5 (0.429 for both estimands). Under R3, both methods included the observed
mean in 0.929 of datasets; for the observed SD, inclusion was 0.786 for the
log-scale Wald interval for the SD and 0.857 for the BC percentile interval. These are
descriptive reconstruction checks rather than coverage probabilities.

\begin{table}[H]
\centering
\caption{Bootstrap uncertainty in the complete-data reconstruction benchmark. SEs are standardized by the observed sample SD. Wald target inclusion uses the ordinary interval for the mean and the log-scale interval for the SD; BC denotes the bias-corrected percentile interval. These descriptive inclusion fractions are not frequentist coverage estimates.}
\label{tab:benchmark-bootstrap-se}
\small
\setlength{\tabcolsep}{3pt}
\begin{tabular}{llrrrr}
\toprule
Summary & Estimand & \shortstack{Mean\\ standardized SE} & \shortstack{Median\\ standardized SE} & \shortstack{Wald\\ inclusion} & \shortstack{BC\\ inclusion} \\
\midrule
Q3 & Mean & 0.065 & 0.072 & 0.643 & 0.643 \\
Q3 & SD & 0.136 & 0.079 & 0.643 & 0.643 \\
R3 & Mean & 0.240 & 0.084 & 0.929 & 0.929 \\
R3 & SD & 7.440 & 0.192 & 0.786 & 0.857 \\
F5 & Mean & 0.050 & 0.042 & 0.429 & 0.429 \\
F5 & SD & 0.097 & 0.052 & 0.429 & 0.429 \\
\bottomrule
\end{tabular}
\end{table}

The Wald and bias-corrected percentile target-inclusion proportions in
Table~\ref{tab:benchmark-bootstrap-se} are descriptive: they report whether an interval for a fitted population
moment contains the realized complete-data sample statistic. They are not
frequentist coverage probabilities, because the observed sample mean and SD
are random sample statistics rather than the population parameters targeted by
the bootstrap intervals. Formal coverage is evaluated only in the simulation
study under its stated data-generating settings.

\section{Discussion}

We proposed a unified likelihood framework based on order statistics for reconstructing means and standard deviations from the reported quantiles.  Its advantages are the ability to use the sampling structure
of quantiles, accommodate different support types, compare candidate families
on a likelihood scale, assess reconstruction accuracy, and propagate sampling
and model-selection uncertainty for fitted population moments. The fitted
population mean and SD are used as substitutes for the unavailable sample
statistics, as in other distribution-fitting approaches, but the current
bootstrap does not quantify the conditional prediction uncertainty for the
particular realized sample mean and SD. Moreover, the empirical bootstrap
evaluation was restricted to $n=500$, five-element summaries, and the seven
families specified in Study~4. Its coverage findings should not be generalized
to three-element summaries, other sample sizes, other candidate libraries, or
other data-generating distributions without additional simulation evidence.
Nevertheless, some reported quantiles cannot fully identify tail
behavior. Consequently, model-selection diagnostics and sensitivity analyzes
remain essential, particularly when only $S_2$ (or Q3) is available or when candidate
models imply substantially different tail moments.

\paragraph{Exact likelihoods for interpolated quantiles as a possible extension.}
When a reported Type~7 quantile has a noninteger rank, it is a linear
combination of two adjacent order statistics rather than an order statistic
itself. An exact likelihood could in principle treat the unobserved adjacent
order statistics, or equivalently their positive spacings, as latent variables
and integrate their joint order-statistic density over the region satisfying
the observed interpolation constraints. This construction is directly related
to the present framework and would remove the working-likelihood approximation
used by the current implementation. It is, however, substantially more
demanding: multiple reported quantiles lead to a constrained multidimensional
integral whose dimension and dependence structure vary with the sample size
and reported probabilities. Numerical quadrature, Monte Carlo integration, or
a Laplace approximation around the latent-spacing mode could make such a
likelihood computationally feasible. The Laplace approach would require
particular care when the mode is near a support boundary, the curvature is
weak, or the latent-spacing distribution is appreciably non-Gaussian. The
exact interpolated-quantile likelihood and its possible approximations are not
implemented or claimed as part of the present method; deriving them rigorously
and evaluating their numerical accuracy against direct integration constitute
useful future research. The adjacent-sample-size sensitivity analysis in
Section~3.5 found a similar reconstruction accuracy in the settings examined,
but it is not a direct exact-versus-working likelihood validation and does not
establish equivalence to an exact interpolated-quantile likelihood.

\paragraph{Model averaging as a possible extension.}
Hard selection by AIC or BIC does not account for uncertainty when several
candidate families fit the reported order statistics similarly. One possible
extension is Akaike-weighted multimodel averaging. With
$\Delta\AIC_d=\AIC_d-\min_m\AIC_m$, normalized weights could be defined as
\begin{equation}
w_d=\frac{\exp(-\Delta\AIC_d/2)}
          {\sum_{m\in\mathcal D}\exp(-\Delta\AIC_m/2)}.
\end{equation}
The corresponding mixture moments would be
\begin{equation}
\widehat\mu_{\mathrm{MA}}=\sum_d w_d\widehat\mu_d,
\qquad
\widehat\sigma_{\mathrm{MA}}=
\left[\sum_d w_d\left\{\widehat\sigma_d^2+
(\widehat\mu_d-\widehat\mu_{\mathrm{MA}})^2\right\}\right]^{1/2}.
\end{equation}
Bootstrap inference would require an explicit generating mechanism because a
model-averaged estimate does not identify a unique fitted distribution. A
possible multimodel parametric bootstrap would first draw a latent family
$D^*\sim\operatorname{Categorical}(w_1,\ldots,w_{|\mathcal D|})$, generate the
entire bootstrap sample from $F_{D^*}(\widehat\theta_{D^*})$, and then refit all
candidates and recompute the weights and averaged moments. This approach is
not implemented in the current software and requires further evaluation.
Moreover, normalized Akaike weights measure relative information support and
are not posterior probabilities that a candidate family generated the data;
the procedure should therefore be described as multimodel averaging rather
than Bayesian model averaging. Weakly identified families with very different
tail moments could also make the mixture SD unstable, so any such extension
would need to retain the candidate-admissibility constraints and detailed
sensitivity diagnostics used in the primary analysis.

\paragraph{Identifiability and the role of subject-matter knowledge.}
In general, a small set of reported quantiles does not identify the underlying
distribution. For example, a uniform distribution and a normal distribution
can be parameterized to have the same first quartile, median, and third
quartile while implying different tail behavior and standard deviations. More
generally, asymmetric families can share the same reported quantiles while
implying different arithmetic means as well. Consequently, neither likelihood
maximization nor
selection by AIC or BIC can fully resolve distributional ambiguity when only a
few summary statistics are available. The candidate set should therefore not
be chosen solely by an automated search over all available families. Whenever
possible, investigators should use clinical or historical evidence on the
outcome, known support restrictions, the data-generating mechanism, and
the subject-matter expertise of clinicians or other domain experts to
prespecify a scientifically plausible set of distributions. Results should
also be accompanied by a sensitivity analysis when multiple plausible
families fit the reported quantiles similarly, but yield materially different
estimates of the mean or standard deviation.

\section*{Data and Code Availability Statement}
The open source R package \pkg\ and its accompanying interactive Shiny application are publicly available at \url{https://github.com/diaogq/qomle} and \url{https://01a28496-daac-b3bb-10af-97f534fdce0f.share.connect.posit.cloud}, respectively. The standalone R and R Markdown programs used to conduct the
simulation studies, sensitivity analyses, software validation, and reconstruction benchmark are
provided as Supplementary Reproducibility Materials. The archive also contains documentation,
random-number seeds, software-version information, the required compact input and summary-result
files, and instructions for obtaining the publicly available datasets from their original sources. Large
intermediate simulation and bootstrap objects are not included because they can be regenerated
using the supplied programs. 

\section*{Declaration of Generative AI and AI-Assisted Technologies}

During the preparation of this manuscript and the accompanying software, the
authors used ChatGPT and Codex, developed by OpenAI. The tools assisted with
drafting and revising text, improving readability and grammar, generating and
refactoring portions of the R and C++ code, debugging, documentation, unit
testing, simulation workflow development, R package and Shiny App development, and preparation of tables and
figures. The authors conceived the methodological framework, specified the
scientific and statistical requirements, selected the analyzes, and reviewed,
edited, tested, and verified the resulting text, code, simulations, and
numerical outputs. The authors assume full responsibility for the content of the
manuscript and the integrity and precision of the accompanying software and
analyzes.

\clearpage
\pagenumbering{arabic} 
\setcounter{section}{0}
\setcounter{figure}{0}
\setcounter{table}{0}

\section*{Supplement}


\section{Computational details of the proposed likelihood method}
\label{sec:supp-computation}

This supplementary section describes the numerical implementation of the proposed method in
the \texttt{qomle} R package (version 0.5.3).  The description refers to the
current implementation and therefore specifies the parameterizations, starting
values, optimization algorithms, convergence rules, and numerical safeguards
used to obtain the reported estimates.

\subsection{Likelihood evaluated by the software}

Suppose that $K$ ordered summaries $z_1<\cdots<z_K$ are reported at
probabilities $0\leq p_1<\cdots<p_K\leq1$.  Under the R Type~7 convention, let
\begin{equation}
 h_j=1+(n-1)p_j,\qquad r_j=\lfloor h_j\rfloor,
 \qquad e_j=I\{h_j\text{ is an integer}\}.
 \label{app:eq:ranks}
\end{equation}
In the implementation, $h_j$ is treated as an integer when its distance from
the nearest integer is less than $10^{-10}$.  Up to a parameter-free
combinatorial constant, the log-likelihood evaluated for candidate family $d$
is
\begin{align}
 \ell_d(\theta_d)
 ={}& (r_1-e_1)\log F_d(z_1;\theta_d)
      +e_1\log f_d(z_1;\theta_d) \notag\\
 &+\sum_{j=2}^{K}\left[
   \{r_j-r_{j-1}-e_j\}
   \log\{F_d(z_j;\theta_d)-F_d(z_{j-1};\theta_d)\}
   +e_j\log f_d(z_j;\theta_d)\right] \notag\\
 &+(n-r_K)\log\{1-F_d(z_K;\theta_d)\}.
 \label{app:eq:implemented-likelihood}
\end{align}
When every $h_j$ is an integer, Equation~\eqref{app:eq:implemented-likelihood}
is the exact joint likelihood of the corresponding order statistics.  When one
or more $h_j$ are nonintegers, it is the rank-based working likelihood used by
the current software; it is not the exact likelihood of the linearly
interpolated Type~7 quantiles.

All calculations are performed on the logarithmic scale.  In particular, an
interval probability is evaluated as
\begin{equation}
 \log\{F(z_j)-F(z_{j-1})\}
 =\log F(z_j)+\log\left[1-
   \exp\{\log F(z_{j-1})-\log F(z_j)\}\right],
 \label{app:eq:logdiff}
\end{equation}
using a numerically stable \texttt{log1p} calculation.  Upper-tail
probabilities are obtained directly from the survival function rather than by
subtracting a computed cumulative probability from one.  A parameter vector
that produces an undefined density, a nonpositive interval probability, or a
nonfinite log-likelihood is assigned a large objective value and is therefore
excluded from consideration by the optimizer.

\subsection{Unconstrained parameterizations and implicit bounds}
\label{app:parameterization}

The optimizer operates on an unconstrained vector $\psi_d$.  Parameters that
must be positive are represented on the logarithmic scale.  This avoids direct
box-constrained optimization and ensures that every finite optimizer iterate
satisfies the positivity constraints.  For example,
\begin{equation}
 \sigma=\exp(\psi_\sigma),\quad
 \alpha=\exp(\psi_\alpha),\quad
 \beta=\exp(\psi_\beta),\quad
 \kappa=\exp(\psi_\kappa),\quad
 \lambda=\exp(\psi_\lambda),
 \label{app:eq:positive-transform}
\end{equation}
where the symbols denote scale, shape, or rate parameters as appropriate.
The family-specific parameterizations are as follows.

\begin{description}[leftmargin=2.8cm,style=nextline]
\item[Normal]
$\psi=(\mu,\log\sigma)$.

\item[Log-normal]
$\psi=(\mu,\log\sigma)$ for $\log X\sim N(\mu,\sigma^2)$.

\item[Shifted log-normal]
$\psi=(\mu,\log\sigma,\eta)$ and
\begin{equation}
 c=-z_1+\exp(\eta).
 \label{app:eq:positive-shift}
\end{equation}
Thus $z_j+c>0$ for every reported value and the fitted support is
$(-c,\infty)$.

\item[Square-root normal]
$\psi=(\mu,\log\sigma)$, where $Y=\sqrt{X}$ follows a normal distribution
truncated below at zero.  The density includes both the Jacobian
$1/(2\sqrt{x})$ and the truncation normalizing constant.

\item[Shifted square-root normal]
$\psi=(\mu,\log\sigma,\eta)$, with $c$ given by
Equation~\eqref{app:eq:positive-shift}, and $X=Y^2-c$ for a normal variable $Y$
truncated below at zero.

\item[Cubic-root normal]
$\psi=(\mu,\log\sigma)$ and $X=Y^3$, $Y\sim N(\mu,\sigma^2)$.  The signed
cube root is used, so negative observations are permitted.

\item[Shifted cubic-root normal]
$\psi=(\mu,\log\sigma,c)$ and $X=Y^3-c$.  Here $c$ is unconstrained because
the family has support on the entire real line.

\item[Exponential]
$\psi=\log(\rho)$, where $\rho$ is the rate.

\item[Shifted exponential]
$\psi=(\log\rho,\eta)$, with $c$ defined by
Equation~\eqref{app:eq:positive-shift}.

\item[Gamma]
$\psi=(\log\alpha,\log\beta)$, where $\alpha$ and $\beta$ are the shape and
scale, respectively.  The shifted version appends $\eta$ and uses
Equation~\eqref{app:eq:positive-shift}.

\item[Weibull]
$\psi=(\log\kappa,\log\lambda)$, where $\kappa$ and $\lambda$ are the shape
and scale, respectively.  The shifted version appends $\eta$ and uses
Equation~\eqref{app:eq:positive-shift}.

\item[Beta]
$\psi=(\log\alpha,\log\beta)$ for a beta distribution supported on $(0,1)$.

\item[Kumaraswamy]
$\psi=(\log a,\log b)$ for the distribution on $(0,1)$ with CDF
$F(x)=1-(1-x^a)^b$.

\item[Transformed-normal proportion families]
$\psi=(\mu,\log\sigma)$.  The implemented links are
$g(x)=\operatorname{logit}(x)$, $\Phi^{-1}(x)$,
$\log\{-\log(x)\}$, and $\log\{-\log(1-x)\}$ for the logit-normal,
probit-normal, log-log-normal, and complementary-log-log-normal families,
respectively, with $g(X)\sim N(\mu,\sigma^2)$.  The log-log link is decreasing;
the software reverses lower- and upper-tail probabilities accordingly.

\item[Unit-Weibull and unit-gamma]
$X=\exp(-Y)$, where $Y$ is Weibull or gamma, respectively, and
$\psi=(\log\text{shape},\log\text{scale})$.

\item[Location-scale beta]
$\psi=(\log\alpha,\log\beta,\eta_a,\eta_b)$ and
\begin{equation}
 a=z_1-\exp(\eta_a),\qquad b=z_K+\exp(\eta_b).
 \label{app:eq:beta-support}
\end{equation}
Consequently, the fitted support $(a,b)$ strictly contains all reported
values.  Because this family has four parameters, it is not fitted when only
three summary values are available.  It remains available in the software but
is not included in the candidate set used in this manuscript because its four
parameters are weakly determined by sparse summaries.
\end{description}

The beta, Kumaraswamy, transformed-normal, unit-Weibull, and unit-gamma
families require all reported values to lie strictly inside $(0,1)$.  The
continuous likelihood does not accommodate point masses at zero or one.

For an unshifted positive-support family, a dataset containing a nonpositive
reported value gives zero likelihood and that family is not eligible for
selection.  The shifted families instead estimate the support endpoint through
$c$.  Equations~\eqref{app:eq:positive-shift} and
\eqref{app:eq:beta-support} are data-dependent reparameterizations used only to
enforce the support constraints; the estimated shift and support endpoints are
counted as model parameters in AIC and BIC.

\subsection{Starting values}

Let
\begin{equation}
 s_0=\max\left\{\frac{\operatorname{IQR}(z)}{1.349},
                 \frac{z_K-z_1}{4},
                 \epsilon_{\mathrm{mach}}\right\},
 \label{app:eq:initial-spread}
\end{equation}
and let $m_0$ be the median of the reported values.  For the normal family, the
base starting value is $(m_0,\log s_0)$.  For the log-normal, square-root-normal,
and cubic-root-normal families, the same construction is applied after the
corresponding transformation.  The initial transformed standard deviation is
bounded below by
\begin{equation}
 \max\left\{\frac{s_0}{\max(|m_0|,1)},0.1\right\}.
\end{equation}
For a shifted positive-support transformation, the initial support shift is
$c_0=-z_1+s_0/2$.  Unshifted gamma and Weibull fits start with shape one and
scale $\max(m_0,s_0,\epsilon_{\mathrm{mach}})$; their shifted versions start
with shape one, scale $s_0$, and support extension $s_0/2$.  The unshifted
exponential rate starts at the reciprocal of
$\max(m_0,s_0,\epsilon_{\mathrm{mach}})$, whereas the shifted exponential
starts with rate $1/s_0$ and support extension $s_0/2$.  Beta and Kumaraswamy
shapes start at one.  The four transformed-normal proportion families use the
same transformed-data construction described above.  Unit-Weibull and
unit-gamma fits start with shape one and scale equal to the median of
$-\log z$, bounded below by machine precision.  Location-scale beta support
extensions start at $s_0$ on both sides.

To reduce sensitivity to a single initialization, each candidate is optimized
by default from three unconstrained starting vectors,
\begin{equation}
 \psi^{(0)},\qquad
 \psi^{(0)}+\log(1.5)\mathbf{1},\qquad
 \psi^{(0)}-\log(1.5)\mathbf{1}.
 \label{app:eq:multistart}
\end{equation}
The start producing the smallest finite negative log-likelihood is retained;
the optimizer convergence code of that retained solution is subsequently used
when determining whether the candidate is eligible for model selection.
The user may request one, two, or three of these starts through
\texttt{control\$n\_starts}; the default is three.  The software does not fit a
candidate having more parameters than reported summary values.

\subsection{Optimization algorithm and stopping rules}

For models with two or more parameters, the package minimizes
$-\ell_d(\psi_d)$ using the derivative-free Nelder--Mead algorithm implemented
in \texttt{stats::optim}.  Nelder--Mead was chosen because several candidate
families have parameter-dependent support, nonsmooth numerical penalties near
the support boundary, or flat likelihood regions for the shift parameter.
The one-parameter exponential model is optimized using the BFGS algorithm on
the log-rate scale.  Since all constraints are enforced by the transformations
in Section~\ref{app:parameterization}, neither algorithm is supplied with
explicit lower or upper box constraints.

The default maximum number of objective evaluations/iterations is 5000 and the
relative convergence tolerance is $10^{-10}$.  These defaults can be changed
through the \texttt{control} argument.  The current release retains the start
with the smallest finite objective value and uses that solution's optimizer
convergence code for eligibility; it does not require explicit agreement across
starts or a numerical Hessian or gradient check for acceptance.

\subsection{Boundary and singularity diagnostics}

Unknown support parameters can lead to a large or unbounded likelihood when a
support endpoint approaches a reported order statistic.  Let
\begin{equation}
 s_z=\max\{z_K-z_1,1\},\qquad \varepsilon_b=10^{-7}s_z.
 \label{app:eq:boundary-tolerance}
\end{equation}
A shifted positive-support fit is flagged as a boundary fit when
$c+z_1<\varepsilon_b$.  A location-scale beta fit is flagged when either
$z_1-a<\varepsilon_b$ or $b-z_K<\varepsilon_b$.  For a shifted cubic-root-normal
fit, the transformation Jacobian is singular at $z=-c$; therefore, the fit is
flagged when
\begin{equation}
 \min_j |z_j+c|<\varepsilon_b.
\end{equation}
The tolerance multiplier $10^{-7}$ may be changed with
\texttt{control\$boundary\_tol}.  A flagged fit remains in the returned
diagnostic table.  By default it is not eligible for automatic model
selection; setting \texttt{allow\_boundary=TRUE} retains converged boundary
fits as eligible while preserving the boundary indicator.

\subsection{Fit acceptance and model selection}

A candidate fit is eligible for selection only if all of the following hold:
\begin{enumerate}[leftmargin=2em]
\item the optimizer returns convergence code zero;
\item the maximized log-likelihood is finite;
\item the reconstructed mean and standard deviation are finite; and
\item either no boundary condition described above is triggered or
      \texttt{allow\_boundary=TRUE}; and
\item when a finite SD/IQR bound is requested and both quartiles are reported,
      a nonnormal candidate satisfies that bound.
\end{enumerate}
Failed candidates are retained in the output with their convergence code,
boundary indicator, and diagnostic message.  If no requested candidate is
eligible, the procedure stops rather than returning an estimate from a failed
fit.

For summaries containing both $Q_1$ and $Q_3$, the software records
\begin{equation}
 R_d=\widehat\sigma_d/(Q_3-Q_1).
\end{equation}
If the user supplies a finite \texttt{sd\_iqr\_bound}, every nonnormal
candidate with $R_d$ above the bound is excluded from selection; the normal
candidate is exempt.  The default bound is infinity, so no restriction is
imposed.  Candidate-specific estimates, AIC, BIC, $R_d$, the bound, and the
admissibility and overall eligibility indicators are returned even for
excluded candidates.  The IQR rule is not applied to the range scenario
because $Q_1$ and $Q_3$ are unavailable.

For each eligible family $d$, with $p_d$ fitted parameters, the software
computes
\begin{equation}
 \operatorname{AIC}_d=-2\ell_d(\widehat\theta_d)+2p_d,
 \qquad
 \operatorname{BIC}_d=-2\ell_d(\widehat\theta_d)+p_d\log n.
 \label{app:eq:selection-criteria}
\end{equation}
The selected family is the eligible family with the smallest user-specified
criterion.  If only one family is supplied, no cross-family selection is
performed, but its AIC and BIC are still reported.  For example, specifying
\texttt{distributions = c("lognormal", "sqrtnormal")} restricts fitting and
selection to those two families.  When all reported Type~7 ranks are integers,
the BIC is calculated from the finite-sample order-statistic likelihood.  When
one or more ranks are nonintegers, it is calculated from the rank-based working
likelihood and is therefore interpreted as a working BIC.  For brevity, the
Supplement and software output abbreviate working BIC as ``BIC.''

\subsection{Reconstruction of moments}

After selecting a family, the arithmetic mean and standard deviation are
calculated from its fitted population moments.  Closed-form expressions are
used when available.  For a shifted positive-support
variable $X=Z-c$,
\begin{equation}
 \widehat{\E}(X)=\widehat{\E}(Z)-\widehat c,
 \qquad
 \widehat{\SD}(X)=\widehat{\SD}(Z).
\end{equation}
For the square-root-normal family, moments are evaluated using the raw moments
of a normal distribution truncated below at zero.  For the cubic-root-normal
family, the moments of $Y^3-c$ are evaluated analytically.  Beta, Kumaraswamy,
unit-gamma, and location-scale beta moments are also analytic.  The
transformed-normal proportion families are evaluated by deterministic adaptive
numerical quadrature, implemented through R's \texttt{integrate} function,
over standard-normal values from $-8$ to $8$, with relative tolerance
$10^{-9}$ and at most 200 subdivisions.  Unit-Weibull moments are obtained
from its Laplace transform by adaptive numerical quadrature over
$(0,\infty)$ using the same function, tolerance, and subdivision limit.  This
is not a fixed-node Gauss--Hermite rule.  The selected mean, standard
deviation, family,
original-scale parameter estimates, maximized log-likelihood, information
criteria, convergence code, and boundary diagnostic are all retained in the
fitted object, allowing the complete calculation to be audited.

\subsection{R and C++ likelihood engines}

The public fitting and likelihood functions accept
\texttt{engine="cpp"} or \texttt{engine="R"}.  The compiled C++ engine is the
default and evaluates the same rank-based log-likelihood and family-specific
log densities, CDFs, and survival functions as the reference R engine.  The R
engine is retained from version 0.2.1 for reproducibility and numerical
validation.  Optimization, moment reconstruction, boundary checks, SD/IQR
admissibility, and model selection are performed by the same R code for both
engines; only likelihood evaluation differs.  Automated tests compare the two
likelihood engines across all implemented families and compare fitted results
in representative reporting scenarios.

\subsection{Parametric bootstrap implementation}

The bootstrap generator uses the originally selected fitted family and its
estimated parameters.  For each replicate it generates $n$ observations,
computes the reported quantiles with R Type~7 interpolation, and refits either
all originally requested candidates (the default,
\texttt{refit\_selection=TRUE}) or only the originally selected family.  The
original AIC/BIC criterion, likelihood engine, SD/IQR bound, and boundary policy
are retained.  Bootstrap failures are recorded; inference is returned only if
the successful proportion is at least \texttt{min\_success}, whose default is
0.8.

The bootstrap standard error is the empirical standard deviation of the
successful replicates, and the reported bootstrap bias is their empirical mean
minus the original estimate.  Let $q^*_{u}$ denote the empirical $u$ quantile
of the successful bootstrap estimates.  The percentile interval is
$[q^*_{\alpha/2},q^*_{1-\alpha/2}]$, whereas the basic interval is
\begin{equation}
 \left[2\widehat\theta-q^*_{1-\alpha/2},
       2\widehat\theta-q^*_{\alpha/2}\right].
\end{equation}
The latter need not be symmetric about $\widehat\theta$ because the two
empirical bootstrap quantiles need not be equidistant from the original
estimate.  The third implemented interval is the bias-corrected (BC) interval.
Let $B_s$ denote the number of successful replicates.  The BC interval uses
\begin{equation}
 z_0=\Phi^{-1}\left\{B_s^{-1}\sum_{b=1}^{B_s}
 I(\widehat\theta^{*(b)}<\widehat\theta)\right\}
\end{equation}
with the empirical proportion truncated to
$[0.5/B_s,1-0.5/B_s]$, and evaluates bootstrap quantiles at
$\Phi\{2z_0+z_{\alpha/2}\}$ and
$\Phi\{2z_0+z_{1-\alpha/2}\}$.  This is bias correction without the
acceleration term and therefore is not a BCa interval.  Selection frequencies
and failure messages are retained for diagnostics.  Version 0.5.3 stores the
successful and failed replicate results and its \texttt{confint} method can
recalculate any of these three interval types at any valid confidence level
from the stored replicates; changing the interval type or confidence level does
not regenerate bootstrap samples or repeat model fitting.  Additive Wald
intervals for the mean and log-scale Wald intervals for the SD available in
the accompanying Shiny application are
computed from the stored bootstrap standard errors and are application-level
reporting options rather than interval types returned by the package's
\texttt{confint} method.

\section{Simulation settings and evaluation}

For Studies 1--3, reconstruction error was evaluated against the realized
complete-data sample mean and sample SD. The primary supplementary tables
report MdASE and RMSE; additional replicate-level results and performance
metrics are retained in the electronic reproducibility files. For method $m$
and cell $c$, the
cell-level robust measure is
$\operatorname{MdASE}_{mc}=\operatorname{median}_{r\in\mathcal S_{mc}}
|e_{mcr}|/\sigma_c$, where $e_{mcr}$ is the reconstruction error,
$\sigma_c$ is the population SD, and $\mathcal S_{mc}$ contains the applicable
finite estimates among the 1,000 replicates. Each MdASE in the detailed
tables below is then the median of the three cell-level values for
$n=200,500,1000$, holding the study, generating family, summary scenario,
estimand, and method fixed. The corresponding RMSE is calculated within each
generating-family--sample-size cell and then averaged over the three sample
sizes. No displayed number in these detailed tables is aggregated over
generating families. A
dash denotes an inapplicable method. Positive-support methods
were evaluated only in replicates satisfying their support requirements.

Throughout the simulation tables, F5 denotes the five-element summary,
R3 denotes the minimum--median--maximum summary, and Q3 denotes the quartile
summary. Distribution acronyms are N (normal), LN (log-normal), W (Weibull),
G (gamma), SLN (shifted log-normal), SW (shifted Weibull), SG (shifted gamma),
B (beta), LLN (log-log-normal), and CLLN (complementary-log-log-normal).

Each configuration used 1,000 replicates and 22 parallel workers. The proposed
method used the C++ likelihood engine, BIC selection, R Type~7 sample
quantiles, and $\widehat\sigma/\mathrm{IQR}\leq3$ for nonnormal candidates in
the quartile and five-element scenarios. The bound was not applicable to the
range scenario. Candidate estimates, log-likelihoods, BIC values, convergence
codes, support-boundary flags, and SD/IQR ratios were retained.

Boundary candidates were ineligible uniformly in the primary analyses
(\texttt{allow\_boundary=FALSE}). This candidate-based rule was applied to
every generating distribution and reporting scenario.

\section{AIC versus working-BIC sensitivity analysis}

For every saved candidate-level fit in Studies 1--3, we repeated distribution
selection using AIC and working BIC without regenerating data or refitting any
candidate. Both criteria used the same convergence, boundary, and SD/IQR
admissibility rules as the primary analysis. Selection agreement, the primary
MdASE outcome, and reconstruction RMSE are reported below in Table \ref{tab:aic-bic-sensitivity}. Correct-family selection rates are
provided in Table \ref{tab:supp-aic-bic-correct} as an additional diagnostic; they are not the primary
performance criterion because different families can imply similar first two
moments. 

AIC and working BIC produced highly concordant selections, with agreement ranging from 84.7\% to 95.6\% for Studies 1 and 2. Working BIC generally yielded slightly higher correct-family selection rates in Studies 1 and 2, except for the Q3 scenario in Study 2; the criteria were identical in Study 3 because all candidate families had the same number of parameters.

Consistent with this high agreement, differences in MdASE and RMSE were generally small: working BIC had a modest advantage in several Study 1–2 settings, whereas AIC performed slightly better for Q3 in Study 2. Thus, the principal performance conclusions were insensitive to the selection criterion, with neither criterion uniformly superior across all settings.

\begin{table}[H]
\centering
\caption{Sensitivity of the proposed method to AIC versus working BIC selection.}
\label{tab:aic-bic-sensitivity}
\small
\setlength{\tabcolsep}{4pt}
\begin{tabular}{llrcccccccc}
\toprule
& & Selection & \multicolumn{2}{c}{Mean MdASE} & \multicolumn{2}{c}{SD MdASE} & \multicolumn{2}{c}{Mean RMSE} & \multicolumn{2}{c}{SD RMSE}\\
\cmidrule(lr){4-5}\cmidrule(lr){6-7}\cmidrule(lr){8-9}\cmidrule(lr){10-11}
Study & Summary & agreement (\%) & AIC & BIC & AIC & BIC & AIC & BIC & AIC & BIC\\
\midrule
1 & F5 & 95.6 & \textbf{0.027} & \textbf{0.027} & \textbf{0.101} & \textbf{0.101} & 1.342 & \textbf{1.334} & 7.429 & \textbf{7.416}\\
1 & R3 & 93.6 & 0.057 & \textbf{0.053} & \textbf{0.116} & \textbf{0.116} & 1.866 & \textbf{1.746} & 7.017 & \textbf{6.180}\\
1 & Q3 & 92.7 & \textbf{0.048} & \textbf{0.048} & 0.166 & \textbf{0.164} & \textbf{1.434} & 1.435 & 5.540 & \textbf{5.443}\\
2 & F5 & 93.9 & \textbf{0.018} & \textbf{0.018} & \textbf{0.040} & \textbf{0.040} & 0.296 & \textbf{0.292} & 0.728 & \textbf{0.712}\\
2 & R3 & 94.6 & \textbf{0.041} & \textbf{0.041} & 0.086 & \textbf{0.084} & 0.766 & \textbf{0.735} & 1.891 & \textbf{1.744}\\
2 & Q3 & 84.7 & \textbf{0.038} & 0.044 & \textbf{0.079} & 0.080 & \textbf{0.887} & 0.965 & \textbf{2.565} & 2.591\\
3 & F5 & 100.0 & \textbf{0.013} & \textbf{0.013} & \textbf{0.018} & \textbf{0.018} & \textbf{0.031} & \textbf{0.031} & \textbf{0.011} & \textbf{0.011}\\
3 & R3 & 100.0 & \textbf{0.031} & \textbf{0.031} & \textbf{0.042} & \textbf{0.042} & \textbf{0.036} & \textbf{0.036} & \textbf{0.018} & \textbf{0.018}\\
3 & Q3 & 100.0 & \textbf{0.016} & \textbf{0.016} & \textbf{0.028} & \textbf{0.028} & \textbf{0.008} & \textbf{0.008} & \textbf{0.014} & \textbf{0.014}\\
\bottomrule
\end{tabular}
\begin{minipage}{0.98\textwidth}
\footnotesize\textit{Notes:} Within each generating-family--sample-size--summary cell, MdASE is the median across 1,000 replicates of the absolute reconstruction error divided by the population SD. The displayed MdASE is the median of those cell-level values over generating families and $n=200,500,1000$. RMSE targets the realized complete-data sample statistic within each cell and is then averaged over generating families and sample sizes. Selection agreement is the percentage of replicate-level selections that coincide. Boldface identifies the smaller displayed value within each AIC--BIC pair; both are bold for a rounded tie. Boundary candidates were excluded under both criteria.
\end{minipage}
\end{table}

\begin{table}[H]
\centering
\caption{Correct-family selection percentages under AIC and working BIC.}
\label{tab:supp-aic-bic-correct}
\begin{tabular}{llrr}
\toprule
Study & Summary & AIC & BIC\\
\midrule
1 & F5 & 62.1 & 66.2\\
1 & R3 & 58.4 & 64.6\\
1 & Q3 & 50.5 & 54.3\\
2 & F5 & 63.1 & 67.6\\
2 & R3 & 51.4 & 55.4\\
2 & Q3 & 31.0 & 28.7\\
3 & F5 & 92.3 & 92.3\\
3 & R3 & 92.2 & 92.2\\
3 & Q3 & 74.7 & 74.7\\
\bottomrule
\end{tabular}
\begin{minipage}{0.86\textwidth}
\footnotesize\textit{Notes:} Percentages are pooled over
$n=200,500,1000$ and all generating families within each study. AIC and BIC
are identical in Study 3 because every candidate has two parameters. Summary
acronyms F5, R3, and Q3 denote the five-element,
minimum--median--maximum, and quartile summaries, respectively.
\end{minipage}
\end{table}

\section{Aggregate RMSE sensitivity}

The main manuscript emphasizes MdASE because occasional extreme reconstructions
can dominate squared-error summaries. For completeness, the paired aggregate
standardized RMSE comparison is reported below in Table \ref{tab:aggregate-performance}. Each existing method and the
proposed method are compared on the same applicable cells.

Let $c$ index a study--generating-family--sample-size--summary-scenario--
estimand cell, $e_{mcr}$ the reconstruction error for method $m$ in replicate
$r$, $\sigma_c$ the population SD, $R_{mc}$ the number of applicable finite
replicates, and $\mathcal C_m$ the $K_m$ applicable cells for comparator $m$.
The secondary aggregate standardized RMSE is
\begin{equation}
 \operatorname{ASRMSE}_m=
 \left\{\frac{1}{K_m}\sum_{c\in\mathcal C_m}
 \frac{1}{R_{mc}}\sum_{r=1}^{R_{mc}}
 \left(\frac{e_{mcr}}{\sigma_c}\right)^2\right\}^{1/2}.
 \label{eq:supp-aggregate-srmse}
\end{equation}
Thus, the squared standardized errors are averaged over replicates within each
cell and then equally over applicable cells; raw RMSEs on different scales are
not averaged. The proposed method was evaluated on the same $\mathcal C_m$ as
each comparator. We report
$\operatorname{ASRMSE}_m/\operatorname{ASRMSE}_{\mathrm{proposed}}$; values
above one favor the proposed method. The 95\% interval was obtained from
10,000 paired nonparametric bootstrap resamples of the cells and therefore
describes heterogeneity across the prespecified settings, not uncertainty for
a new clinical population. Finite-estimate rates were retained separately.
To keep the secondary table readable, ASRMSE quantities greater than $10^6$
are displayed as $>10^6$. Their uncapped values, together with all other table
entries at full numerical precision, are provided in the electronic file
\texttt{simulation\_results/aggregate\_performance/paired\_aggregate\_summary.csv}.

\begin{landscape}
\begin{table}[H]
\centering
\caption{Scale-free aggregate comparison across Studies 1--3. Each comparator is evaluated against the proposed method on the same applicable cells. ASRMSE is the equally weighted root mean of cell-specific standardized MSEs; the ratio is comparator divided by proposed, with a paired cell-bootstrap 95\% interval. Aggregate MdASE is the median across cells of the cell-level MdASE. Displayed ASRMSE quantities greater than $10^6$ are capped as $>10^6$; uncapped values are provided in the electronic results file.}
\label{tab:aggregate-performance}
\begin{tabular}{lrrrr}
\toprule
Method & Cells & ASRMSE & ASRMSE ratio & Aggregate MdASE \\
 & & Proposed/comparator & (95\% CI) & Proposed/comparator \\
\midrule
Shi-normal & 306 & 0.249/0.287 & 1.150 (0.941, 1.425) & 0.047/0.154 \\
Luo & 306 & 0.249/0.287 & 1.152 (0.946, 1.420) & 0.047/0.148 \\
Hozo & 102 & 0.241/0.434 & 1.804 (1.352, 2.531) & 0.057/0.283 \\
Wan & 306 & 0.249/0.684 & 2.748 (2.160, 3.550) & 0.047/0.212 \\
MLN & 226 & 0.201/0.878 & 4.362 (1.565, 7.360) & 0.042/0.107 \\
Box--Cox & 198 & 0.198/0.980 & 4.952 (1.314, 8.661) & 0.037/0.096 \\
QE & 306 & 0.249/4.551 & 18.273 (2.213, 34.307) & 0.047/0.083 \\
Tang-MDE & 306 & 0.249/253.111 & $1.0\times10^{3}$ (1.604, $1.9\times10^{3}$) & 0.047/0.099 \\
Tang-wQE & 306 & 0.249/$>10^6$ & $>10^6$ ($>10^6$, $>10^6$) & 0.047/0.077 \\
Shi-LN & 198 & 0.198/$>10^6$ & $>10^6$ ($>10^6$, $>10^6$) & 0.037/0.325 \\
\bottomrule
\end{tabular}
\end{table}

\end{landscape}

\section{Arithmetic-mean summaries of MdASE}

The formally defined median-based aggregate in the main manuscript is the
primary cross-family summary. For completeness, this section reports the
secondary arithmetic mean across generating families of the truth-specific
MdASE values (each already aggregated over sample sizes by its median). These averages give
equal weight to each generating family and can be influenced more strongly by
a family with unusually poor reconstruction than the prespecified median-based
aggregate.

In Study~1, the proposed mean/SD arithmetic-mean MdASEs were 0.062/0.353 for
F5, 0.044/0.155 for Q3, and 0.055/0.121 for R3. The relatively large F5 SD
average was driven by SW and SG, which were frequently approximated by other
eligible families. In Study~2, the corresponding mean/SD values were
0.018/0.042 for F5, 0.059/0.087 for Q3, and 0.044/0.104 for R3. In Study~3,
the arithmetic means across the three generating families were 0.013/0.019 for
F5, 0.017/0.028 for Q3, and 0.030/0.043 for R3. These arithmetic summaries are
descriptive sensitivity results and do not replace the formally defined robust
aggregate used for the primary conclusions.

\section{Frequency of attaining the smallest error}

For each study, Tables \ref{tab:supp-mase-win-counts} and \ref{tab:supp-rmse-win-counts} count the truth--summary--estimand
settings in which a method attained the smallest displayed MdASE and RMSE, respectively. The
same displayed-precision rule used for boldfacing the detailed tables is used
here. Consequently, all methods tied for a displayed row minimum receive a
win, and column totals can exceed the number of distinct settings.

\begin{table}[H]
\centering
\caption{Number of truth--summary--estimand settings in which each method attained the smallest displayed MdASE. Every method tied for a row minimum receives a win, so column totals may exceed the number of settings (42 in Studies 1 and 2 and 18 in Study 3).}\label{tab:supp-mase-win-counts}
\begin{tabular}{lrrrr}
\toprule
Method & Study 1 & Study 2 & Study 3 & Total \\
\midrule
Proposed & 27 & 20 & 14 & 61 \\
Hozo & 0 & 0 & 0 & 0 \\
Wan & 5 & 5 & 0 & 10 \\
Luo & 8 & 7 & 0 & 15 \\
Shi-N & 6 & 8 & 0 & 14 \\
Shi-LN & 3 & 5 & 0 & 8 \\
QE & 0 & 2 & 3 & 5 \\
Box--Cox & 3 & 2 & 0 & 5 \\
MLN & 2 & 3 & 0 & 5 \\
Tang-wQE & 1 & 7 & 4 & 12 \\
Tang-MDE & 0 & 10 & 0 & 10 \\
\bottomrule
\end{tabular}
\end{table}

\begin{table}[H]
\centering
\caption{Number of truth--summary--estimand settings in which each method attained the smallest displayed RMSE. Every method tied for a row minimum receives a win, so column totals may exceed the number of settings (42 in Studies 1 and 2 and 18 in Study 3).}\label{tab:supp-rmse-win-counts}
\begin{tabular}{lrrrr}
\toprule
Method & Study 1 & Study 2 & Study 3 & Total \\
\midrule
Proposed & 23 & 15 & 12 & 50 \\
Hozo & 0 & 0 & 0 & 0 \\
Wan & 4 & 4 & 1 & 9 \\
Luo & 8 & 7 & 1 & 16 \\
Shi-N & 6 & 9 & 1 & 16 \\
Shi-LN & 3 & 4 & 0 & 7 \\
QE & 0 & 1 & 9 & 10 \\
Box--Cox & 4 & 3 & 0 & 7 \\
MLN & 1 & 0 & 0 & 1 \\
Tang-wQE & 0 & 5 & 5 & 10 \\
Tang-MDE & 3 & 5 & 3 & 11 \\
\bottomrule
\end{tabular}
\end{table}

\section{Study 1: seven families with SD 18}

Normal data had mean 50 and SD 18. Log-normal, Weibull, gamma, and their
location-shifted versions had mean 10 and SD 18. The shifted families used
shift 5. The true and candidate sets contained these same seven families. The
comparators were Hozo, Wan, Luo, Shi-normal, Shi-log-normal, QE, Box--Cox,
MLN, Tang-wQE, and Tang-MDE. Boundary candidates were excluded uniformly.
Complete MdASE and RMSE results follow.

Tang-wQE and Tang-MDE were fitted over the normal, log-normal, gamma, Weibull,
and beta candidates using the unweighted residual SSE to select the final
candidate after weighted fitting. Beta was structurally inapplicable on the
simulated outcome scales. Their moment-based starts, parameter bounds,
and bounded L-BFGS-B optimization reproduced the authors' standalone R code.
When a generated sample contained a negative value, only the normal candidate
was admissible. Both Tang methods
were numerically convergent in all evaluated cells, but rare, very large
reconstructed SDs produced heavy-tailed errors in several high-variability
settings; RMSE should therefore be interpreted together with the reported
median absolute errors.

Table~\ref{tab:supp-study1-quantiles} 
reports selected population quantiles of the generating distributions. The
1st and 99th percentiles describe the tails without depending on sample size,
while the first quartile, median, and third quartile are the population
counterparts of the central summaries supplied to the methods. Tables \ref{tab:supp-study1-all-methods-mase-mean}--\ref{tab:supp-study1-all-methods-sd} present the complete method-by-method MdASE and RMSE results for Mean and SD reconstructions. 

\begin{table}[H]
\centering
\caption{Population quantiles of the generating distributions in Study 1.}
\label{tab:supp-study1-quantiles}
\small
\setlength{\tabcolsep}{5pt}
\begin{tabular}{lrrrrrrr}
\toprule
True distribution & $q_{0.01}$ & $q_{0.05}$ & $q_{0.25}$ & $q_{0.50}$ & $q_{0.75}$ & $q_{0.95}$ & $q_{0.99}$ \\
\midrule
N & 8.126 & 20.393 & 37.859 & 50.000 & 62.141 & 79.607 & 91.874 \\
LN & 0.296 & 0.673 & 2.159 & 4.856 & 10.924 & 35.067 & 79.546 \\
W & 0.003 & 0.042 & 0.781 & 3.479 & 11.289 & 41.782 & 86.720 \\
G & 0.000 & 0.001 & 0.256 & 2.551 & 11.569 & 45.328 & 86.602 \\
SLN & -3.933 & -2.969 & 0.079 & 4.603 & 13.157 & 40.401 & 81.417 \\
SW & -4.944 & -4.606 & -1.914 & 3.818 & 15.174 & 45.620 & 79.580 \\
SG & -4.975 & -4.747 & -2.252 & 3.689 & 15.593 & 46.203 & 78.402 \\
\bottomrule
\end{tabular}
\par\smallskip\footnotesize\textit{Note:} N, LN, W, G, SLN, SW, and SG denote normal, log-normal, Weibull, Gamma, shifted log-normal, shifted Weibull, and shifted Gamma,  respectively.
\end{table}

\begin{landscape}
{\small
\setlength{\tabcolsep}{2.7pt}
\renewcommand{\arraystretch}{1.0}
\begin{longtable}{llrrrrrrrrrrr}
\caption{Study 1 complete method-by-method MdASE results. Mean reconstruction.}\label{tab:supp-study1-all-methods-mase-mean}\\
\toprule \shortstack{True\\ distribution} & \shortstack{Summary\\ scenario} & Proposed & Hozo & Wan & Luo & Shi-N & Shi-LN & QE & Box--Cox & MLN & Tang-wQE & Tang-MDE \\ \midrule
G & F5 & \textbf{0.026} & -- & 0.620 & 0.206 & 0.206 & 9.448 & 0.035 & 0.053 & 0.058 & 0.202 & 0.209 \\
G & Q3 & 0.033 & -- & 0.288 & 0.282 & 0.282 & 4.577 & 0.049 & 0.163 & 0.160 & \textbf{0.032} & 0.033 \\
G & R3 & \textbf{0.047} & 0.412 & 1.463 & 0.271 & 0.271 & 136.114 & 0.175 & 0.142 & 0.134 & 0.157 & 0.288 \\
LN & F5 & \textbf{0.024} & -- & 0.970 & 0.118 & 0.118 & 0.025 & 0.041 & \textbf{0.024} & 0.025 & 0.027 & 0.026 \\
LN & Q3 & 0.040 & -- & 0.220 & 0.217 & 0.217 & \textbf{0.031} & 0.042 & 0.045 & 0.036 & 0.043 & 0.048 \\
LN & R3 & 0.042 & 0.282 & 2.144 & 0.115 & 0.115 & \textbf{0.041} & 0.059 & 0.043 & \textbf{0.041} & 0.045 & 0.047 \\
N & F5 & 0.012 & -- & 0.039 & \textbf{0.011} & \textbf{0.011} & 0.134 & 0.061 & 0.016 & 0.027 & 0.012 & 0.012 \\
N & Q3 & 0.019 & -- & \textbf{0.013} & \textbf{0.013} & \textbf{0.013} & 0.126 & 0.014 & 0.041 & 0.127 & 0.014 & 0.014 \\
N & R3 & 0.022 & 0.023 & 0.081 & \textbf{0.021} & \textbf{0.021} & 0.433 & 0.106 & 0.028 & 0.039 & 0.022 & 0.022 \\
SG & F5 & 0.176 & -- & 0.473 & \textbf{0.175} & \textbf{0.175} & -- & 0.307 & -- & -- & 0.198 & 0.176 \\
SG & Q3 & \textbf{0.052} & -- & 0.238 & 0.233 & 0.233 & -- & 0.238 & -- & 0.279 & 0.245 & 0.233 \\
SG & R3 & \textbf{0.090} & 0.347 & 1.124 & 0.240 & 0.240 & -- & 1.617 & -- & -- & 0.226 & 0.253 \\
SLN & F5 & \textbf{0.026} & -- & 0.772 & 0.136 & 0.136 & -- & 0.176 & -- & -- & 0.161 & 0.140 \\
SLN & Q3 & \textbf{0.061} & -- & 0.223 & 0.219 & 0.219 & -- & 0.223 & -- & 0.246 & 0.227 & 0.219 \\
SLN & R3 & \textbf{0.057} & 0.298 & 1.727 & 0.147 & 0.147 & -- & 2.401 & -- & -- & 0.132 & 0.164 \\
SW & F5 & \textbf{0.143} & -- & 0.510 & 0.170 & 0.170 & -- & 0.287 & -- & -- & 0.193 & 0.172 \\
SW & Q3 & \textbf{0.052} & -- & 0.238 & 0.232 & 0.232 & -- & 0.238 & -- & 0.257 & 0.243 & 0.233 \\
SW & R3 & \textbf{0.072} & 0.340 & 1.213 & 0.224 & 0.224 & -- & 1.731 & -- & -- & 0.210 & 0.239 \\
W & F5 & \textbf{0.027} & -- & 0.776 & 0.173 & 0.173 & 0.820 & 0.039 & 0.034 & 0.037 & 0.032 & 0.064 \\
W & Q3 & \textbf{0.048} & -- & 0.267 & 0.262 & 0.262 & 0.617 & 0.068 & 0.106 & 0.108 & 0.082 & 0.078 \\
W & R3 & \textbf{0.051} & 0.360 & 1.776 & 0.200 & 0.200 & 2.242 & 0.082 & 0.064 & 0.059 & 0.107 & 0.219 \\
\bottomrule
\end{longtable}
}
{\small
\setlength{\tabcolsep}{2.7pt}
\renewcommand{\arraystretch}{1.0}
\begin{longtable}{llrrrrrrrrrrr}
\caption{Study 1 complete method-by-method MdASE results. SD reconstruction.}\label{tab:supp-study1-all-methods-mase-sd}\\
\toprule \shortstack{True\\ distribution} & \shortstack{Summary\\ scenario} & Proposed & Hozo & Wan & Luo & Shi-N & Shi-LN & QE & Box--Cox & MLN & Tang-wQE & Tang-MDE \\ \midrule
G & F5 & \textbf{0.068} & -- & 0.124 & 0.124 & 0.303 & 880.822 & 0.099 & 0.097 & 0.351 & 0.463 & 0.521 \\
G & Q3 & \textbf{0.095} & -- & 0.522 & 0.522 & 0.522 & 185.140 & 0.149 & 0.458 & 0.448 & 0.096 & 0.096 \\
G & R3 & \textbf{0.099} & 0.309 & 0.299 & 0.299 & 0.299 & 126766.813 & 0.186 & 0.247 & 0.229 & 0.272 & 1.449 \\
LN & F5 & 0.151 & -- & 0.123 & 0.123 & 0.206 & 0.141 & 0.251 & \textbf{0.097} & 0.124 & 0.133 & 0.137 \\
LN & Q3 & 0.218 & -- & 0.550 & 0.550 & 0.550 & \textbf{0.162} & 0.232 & 0.210 & 0.181 & 0.239 & 0.251 \\
LN & R3 & 0.165 & 0.769 & 0.755 & 0.755 & 0.755 & 0.130 & 0.257 & \textbf{0.118} & 0.129 & 0.145 & 0.141 \\
N & F5 & \textbf{0.022} & -- & 0.028 & 0.028 & \textbf{0.022} & 0.316 & 0.057 & 0.035 & 0.024 & 0.026 & 0.023 \\
N & Q3 & 0.035 & -- & \textbf{0.029} & \textbf{0.029} & \textbf{0.029} & 0.111 & 0.031 & 0.048 & 0.095 & 0.031 & 0.031 \\
N & R3 & 0.055 & 0.079 & 0.056 & 0.056 & 0.056 & 1.201 & 0.061 & 0.068 & \textbf{0.053} & 0.059 & 0.059 \\
SG & F5 & 1.154 & -- & \textbf{0.079} & \textbf{0.079} & 0.151 & -- & 0.178 & -- & -- & 0.279 & 0.201 \\
SG & Q3 & \textbf{0.167} & -- & 0.256 & 0.256 & 0.256 & -- & 0.260 & -- & 0.710 & 0.228 & 0.197 \\
SG & R3 & \textbf{0.136} & 0.157 & 0.150 & 0.150 & 0.150 & -- & 0.203 & -- & -- & 0.953 & 0.967 \\
SLN & F5 & 0.101 & -- & \textbf{0.098} & \textbf{0.098} & 0.167 & -- & 0.569 & -- & -- & 0.807 & 0.622 \\
SLN & Q3 & \textbf{0.236} & -- & 0.431 & 0.431 & 0.431 & -- & 0.432 & -- & 0.711 & 0.413 & 0.395 \\
SLN & R3 & \textbf{0.168} & 0.564 & 0.553 & 0.553 & 0.553 & -- & 0.625 & -- & -- & 1.529 & 1.537 \\
SW & F5 & 0.889 & -- & \textbf{0.075} & \textbf{0.075} & 0.158 & -- & 0.229 & -- & -- & 0.329 & 0.243 \\
SW & Q3 & \textbf{0.151} & -- & 0.287 & 0.287 & 0.287 & -- & 0.289 & -- & 0.775 & 0.259 & 0.232 \\
SW & R3 & \textbf{0.121} & 0.206 & 0.197 & 0.197 & 0.197 & -- & 0.255 & -- & -- & 1.041 & 1.056 \\
W & F5 & \textbf{0.087} & -- & 0.101 & 0.101 & 0.267 & 9.964 & 0.159 & 0.097 & 0.174 & 0.099 & 0.197 \\
W & Q3 & \textbf{0.183} & -- & 0.548 & 0.548 & 0.548 & 6.029 & 0.250 & 0.411 & 0.436 & 0.285 & 0.287 \\
W & R3 & \textbf{0.103} & 0.507 & 0.496 & 0.496 & 0.496 & 38.942 & 0.133 & 0.135 & 0.121 & 1.409 & 1.612 \\
\bottomrule
\end{longtable}
}

\end{landscape}

\begin{landscape}
{\small
\setlength{\tabcolsep}{2.7pt}
\renewcommand{\arraystretch}{1.0}
\begin{longtable}{llrrrrrrrrrrr}
\caption{Study 1 RMSE by setting and method, averaged over $n=200,500,1000$; boldface identifies each row minimum. Mean reconstruction.}\label{tab:supp-study1-all-methods-mean}\\
\toprule \shortstack{True\\ distribution} & \shortstack{Summary\\ scenario} & Proposed & Hozo & Wan & Luo & Shi-N & Shi-LN & QE & Box--Cox & MLN & Tang-wQE & Tang-MDE \\ \midrule
G & F5 & \textbf{0.713} & -- & 12.72 & 3.624 & 3.624 & 1.3e+05 & 1.164 & 1.205 & 1.623 & 3.141 & 3.619 \\
G & Q3 & \textbf{1.023} & -- & 5.238 & 5.124 & 5.124 & 108.5 & 8.991 & 6.864 & 7.024 & 21.53 & 1.43 \\
G & R3 & \textbf{1.638} & 7.461 & 29.37 & 4.673 & 4.673 & 5.2e+21 & 2.96 & 2.628 & 2.498 & 1.4e+14 & 4.882 \\
LN & F5 & 0.706 & -- & 25.02 & 2.17 & 2.17 & \textbf{0.698} & 2.05 & 0.722 & 0.731 & 5.962 & 2.948 \\
LN & Q3 & 1.283 & -- & 4.069 & 4.013 & 4.013 & \textbf{0.931} & 1.315 & 1.327 & 1.079 & 1.355 & 1.401 \\
LN & R3 & 2.315 & 5.181 & 53.11 & 2.59 & 2.59 & 1.274 & 2.852 & \textbf{1.242} & 1.301 & 292.4 & 315.3 \\
N & F5 & 0.341 & -- & 1.139 & \textbf{0.329} & \textbf{0.329} & 2.688 & 1.707 & 0.475 & 0.67 & 0.361 & 0.36 \\
N & Q3 & 0.898 & -- & 0.353 & \textbf{0.351} & \textbf{0.351} & 2.307 & 0.572 & 1.031 & 2.305 & 0.568 & 0.573 \\
N & R3 & 0.673 & 0.661 & 2.338 & \textbf{0.63} & \textbf{0.63} & 16.57 & 2.94 & 0.808 & 0.987 & 0.653 & 0.653 \\
SG & F5 & 3.359 & -- & 9.326 & \textbf{3.108} & \textbf{3.108} & -- & 5.621 & -- & -- & 3.533 & 3.144 \\
SG & Q3 & \textbf{2.052} & -- & 4.349 & 4.248 & 4.248 & -- & 4.349 & -- & 5.023 & 4.461 & 4.254 \\
SG & R3 & \textbf{1.806} & 6.325 & 21.86 & 4.178 & 4.178 & -- & 31.17 & -- & -- & 3.889 & 4.423 \\
SLN & F5 & \textbf{0.698} & -- & 18.11 & 2.399 & 2.399 & -- & 3.271 & -- & -- & 2.848 & 2.457 \\
SLN & Q3 & \textbf{1.585} & -- & 4.1 & 4.032 & 4.032 & -- & 4.1 & -- & 4.409 & 4.175 & 4.036 \\
SLN & R3 & \textbf{2.412} & 5.432 & 39.33 & 2.684 & 2.684 & -- & 54.09 & -- & -- & 2.564 & 2.935 \\
SW & F5 & \textbf{2.788} & -- & 10.34 & 3.013 & 3.013 & -- & 5.242 & -- & -- & 3.442 & 3.053 \\
SW & Q3 & \textbf{1.941} & -- & 4.327 & 4.232 & 4.232 & -- & 4.327 & -- & 4.634 & 4.432 & 4.238 \\
SW & R3 & \textbf{1.607} & 6.18 & 23.92 & 3.919 & 3.919 & -- & 33.86 & -- & -- & 3.632 & 4.173 \\
W & F5 & \textbf{0.733} & -- & 16.47 & 3.069 & 3.069 & 18.43 & 1.156 & 0.946 & 1.09 & 1.25 & 2.406 \\
W & Q3 & \textbf{1.266} & -- & 4.838 & 4.751 & 4.751 & 12.60 & 4.707 & 3.926 & 4.414 & 5.038 & 1.617 \\
W & R3 & 1.771 & 6.527 & 36.66 & 3.537 & 3.537 & 7152.6 & 1.794 & 1.508 & \textbf{1.478} & 6424.7 & 8.365 \\
\bottomrule
\end{longtable}
}
{\small
\setlength{\tabcolsep}{2.7pt}
\renewcommand{\arraystretch}{1.0}
\begin{longtable}{llrrrrrrrrrrr}
\caption{Study 1 RMSE by setting and method, averaged over $n=200,500,1000$; boldface identifies each row minimum. SD reconstruction.}\label{tab:supp-study1-all-methods-sd}\\
\toprule \shortstack{True\\ distribution} & \shortstack{Summary\\ scenario} & Proposed & Hozo & Wan & Luo & Shi-N & Shi-LN & QE & Box--Cox & MLN & Tang-wQE & Tang-MDE \\ \midrule
G & F5 & \textbf{2.112} & -- & 2.705 & 2.705 & 5.46 & 6.6e+12 & 4.402 & 2.834 & 8.035 & 10.77 & 12.74 \\
G & Q3 & 3.403 & -- & 9.714 & 9.714 & 9.714 & 1.3e+04 & 536.8 & 109.3 & 99.66 & 1.3e+04 & \textbf{3.269} \\
G & R3 & \textbf{3.501} & 8.313 & 8.179 & 8.179 & 8.179 & 4.0e+47 & 5.754 & 4.545 & 4.267 & 6.6e+29 & 25.56 \\
LN & F5 & 4.786 & -- & 6.532 & 6.532 & 4.027 & 4.496 & 19.81 & \textbf{3.87} & 4.706 & 6.557 & 4.256 \\
LN & Q3 & 6.754 & -- & 11.78 & 11.78 & 11.78 & \textbf{5.623} & 7.153 & 7.142 & 6.434 & 7.029 & 7.142 \\
LN & R3 & 16.61 & 23.17 & 22.82 & 22.82 & 22.82 & 4.764 & 15.46 & \textbf{4.473} & 5.433 & 2.8e+04 & 2.7e+04 \\
N & F5 & \textbf{0.633} & -- & 0.775 & 0.775 & 0.636 & 7.773 & 1.76 & 0.898 & 0.774 & 0.723 & 0.683 \\
N & Q3 & 1.052 & -- & \textbf{0.827} & \textbf{0.827} & \textbf{0.827} & 2.279 & 0.9 & 1.582 & 2.104 & 0.896 & 0.905 \\
N & R3 & 1.68 & 1.917 & \textbf{1.492} & \textbf{1.492} & \textbf{1.492} & 68.48 & 1.879 & 1.621 & 1.526 & 1.637 & 1.639 \\
SG & F5 & 21.82 & -- & \textbf{1.905} & \textbf{1.905} & 2.885 & -- & 5.208 & -- & -- & 7.289 & 5.894 \\
SG & Q3 & 8.565 & -- & 4.92 & 4.92 & 4.92 & -- & 4.968 & -- & 12.77 & 4.448 & \textbf{3.957} \\
SG & R3 & \textbf{3.297} & 5.088 & 4.825 & 4.825 & 4.825 & -- & 5.715 & -- & -- & 18.62 & 18.88 \\
SLN & F5 & \textbf{2.994} & -- & 4.43 & 4.43 & 3.259 & -- & 13.40 & -- & -- & 17.60 & 16.04 \\
SLN & Q3 & \textbf{5.859} & -- & 8.569 & 8.569 & 8.569 & -- & 8.604 & -- & 13.20 & 8.279 & 7.964 \\
SLN & R3 & \textbf{8.942} & 15.69 & 15.44 & 15.44 & 15.44 & -- & 14.31 & -- & -- & 25.53 & 25.71 \\
SW & F5 & 17.14 & -- & \textbf{1.958} & \textbf{1.958} & 2.994 & -- & 6.374 & -- & -- & 8.776 & 7.194 \\
SW & Q3 & 7.744 & -- & 5.482 & 5.482 & 5.482 & -- & 5.528 & -- & 13.95 & 5.052 & \textbf{4.599} \\
SW & R3 & \textbf{3.42} & 6.174 & 5.987 & 5.987 & 5.987 & -- & 6.98 & -- & -- & 20.36 & 20.61 \\
W & F5 & \textbf{2.425} & -- & 3.241 & 3.241 & 4.956 & 329.1 & 7.296 & 3.562 & 5.199 & 6.276 & 18.53 \\
W & Q3 & \textbf{4.721} & -- & 10.29 & 10.29 & 10.29 & 137.3 & 58.09 & 31.75 & 38.04 & 59.46 & 5.96 \\
W & R3 & 5.813 & 12.87 & 12.69 & 12.69 & 12.69 & 1.0e+09 & 7.315 & \textbf{3.534} & 3.918 & 7.5e+08 & 777.4 \\
\bottomrule
\end{longtable}
}

\end{landscape}

\section{Study 2: seven families with SD 10}

Study 2 retained all Study 1 settings but reduced the population SD from 18 to
10. Normal mean remained 50 and all other means remained 10. The shifted
latent variables had mean 15 and SD 10. For the unshifted Weibull and gamma distributions, mean 10 and SD 10 imply
Weibull shape 1 and gamma shape 1, respectively. Both therefore reduce to the
same exponential distribution and have identical population quantiles in
Table~\ref{tab:supp-study2-quantiles}. Complete MdASE and RMSE results are presented in Tables \ref{tab:supp-study2-all-methods-mase-mean}--\ref{tab:supp-study2-all-methods-sd}.

\begin{table}[H]
\centering
\caption{Population quantiles of the generating distributions in Study 2.}
\label{tab:supp-study2-quantiles}
\small
\setlength{\tabcolsep}{5pt}
\begin{tabular}{lrrrrrrr}
\toprule
True distribution & $q_{0.01}$ & $q_{0.05}$ & $q_{0.25}$ & $q_{0.50}$ & $q_{0.75}$ & $q_{0.95}$ & $q_{0.99}$ \\
\midrule
N & 26.737 & 33.551 & 43.255 & 50.000 & 56.745 & 66.449 & 73.263 \\
LN & 1.019 & 1.798 & 4.033 & 7.071 & 12.398 & 27.811 & 49.049 \\
W & 0.101 & 0.513 & 2.877 & 6.931 & 13.863 & 29.957 & 46.052 \\
G & 0.101 & 0.513 & 2.877 & 6.931 & 13.863 & 29.957 & 46.052 \\
SLN & -1.955 & -0.397 & 3.291 & 7.481 & 13.788 & 28.840 & 46.157 \\
SW & -4.176 & -2.610 & 2.377 & 8.107 & 15.618 & 29.115 & 40.185 \\
SG & -3.609 & -1.933 & 2.648 & 7.846 & 15.031 & 29.294 & 42.313 \\
\bottomrule
\end{tabular}
\par\smallskip\footnotesize\textit{Note:} N, LN, W, G, SLN, SW, and SG denote normal, log-normal, Weibull, Gamma, shifted log-normal, shifted Weibull, and shifted Gamma,  respectively.
\end{table}

\begin{landscape}
{\small
\setlength{\tabcolsep}{2.7pt}
\renewcommand{\arraystretch}{1.0}
\begin{longtable}{llrrrrrrrrrrr}
\caption{Study 2 complete method-by-method MdASE results. Mean reconstruction.}\label{tab:supp-study2-all-methods-mase-mean}\\
\toprule \shortstack{True\\ distribution} & \shortstack{Summary\\ scenario} & Proposed & Hozo & Wan & Luo & Shi-N & Shi-LN & QE & Box--Cox & MLN & Tang-wQE & Tang-MDE \\ \midrule
G & F5 & \textbf{0.017} & -- & 0.406 & 0.154 & 0.154 & 0.324 & 0.023 & 0.025 & 0.026 & 0.018 & \textbf{0.017} \\
G & Q3 & 0.026 & -- & 0.210 & 0.205 & 0.205 & 0.280 & 0.028 & 0.076 & 0.097 & \textbf{0.025} & \textbf{0.025} \\
G & R3 & \textbf{0.039} & 0.306 & 0.983 & 0.211 & 0.211 & 0.691 & 0.040 & 0.050 & 0.042 & \textbf{0.039} & \textbf{0.039} \\
LN & F5 & 0.022 & -- & 0.688 & 0.136 & 0.136 & \textbf{0.021} & 0.034 & 0.024 & \textbf{0.021} & 0.026 & 0.024 \\
LN & Q3 & 0.037 & -- & 0.214 & 0.210 & 0.210 & \textbf{0.026} & 0.036 & 0.039 & 0.028 & 0.037 & 0.037 \\
LN & R3 & 0.041 & 0.290 & 1.561 & 0.154 & 0.154 & \textbf{0.040} & 0.057 & 0.043 & 0.041 & 0.042 & 0.042 \\
N & F5 & 0.015 & -- & 0.039 & \textbf{0.011} & \textbf{0.011} & 0.054 & 0.049 & 0.016 & 0.033 & 0.017 & 0.017 \\
N & Q3 & 0.038 & -- & \textbf{0.013} & \textbf{0.013} & \textbf{0.013} & 0.069 & 0.038 & 0.042 & 0.066 & 0.038 & 0.038 \\
N & R3 & 0.028 & 0.023 & 0.081 & \textbf{0.021} & \textbf{0.021} & 0.093 & 0.090 & 0.024 & 0.041 & 0.026 & 0.026 \\
SG & F5 & \textbf{0.016} & -- & 0.297 & 0.108 & 0.108 & -- & 0.475 & -- & -- & 0.123 & 0.110 \\
SG & Q3 & 0.125 & -- & 0.148 & 0.145 & 0.145 & -- & 0.148 & -- & \textbf{0.084} & 0.152 & 0.145 \\
SG & R3 & \textbf{0.041} & 0.214 & 0.706 & 0.143 & 0.143 & -- & 1.009 & -- & -- & 0.134 & 0.152 \\
SLN & F5 & \textbf{0.022} & -- & 0.480 & 0.122 & 0.122 & -- & 0.375 & -- & -- & 0.141 & 0.124 \\
SLN & Q3 & \textbf{0.027} & -- & 0.180 & 0.176 & 0.176 & -- & 0.180 & -- & 0.061 & 0.184 & 0.176 \\
SLN & R3 & \textbf{0.084} & 0.249 & 1.109 & 0.148 & 0.148 & -- & 1.562 & -- & -- & 0.135 & 0.160 \\
SW & F5 & \textbf{0.015} & -- & 0.246 & 0.095 & 0.095 & -- & 0.464 & -- & -- & 0.108 & 0.096 \\
SW & Q3 & 0.130 & -- & 0.129 & 0.126 & 0.126 & -- & 0.129 & -- & \textbf{0.099} & 0.132 & 0.126 \\
SW & R3 & \textbf{0.033} & 0.187 & 0.589 & 0.129 & 0.129 & -- & 0.846 & -- & -- & 0.121 & 0.136 \\
W & F5 & \textbf{0.018} & -- & 0.419 & 0.154 & 0.154 & 0.319 & 0.026 & 0.026 & 0.027 & 0.021 & 0.020 \\
W & Q3 & 0.028 & -- & 0.211 & 0.206 & 0.206 & 0.270 & 0.030 & 0.072 & 0.097 & \textbf{0.027} & 0.028 \\
W & R3 & \textbf{0.042} & 0.305 & 1.003 & 0.208 & 0.208 & 0.714 & 0.044 & 0.049 & 0.043 & 0.043 & \textbf{0.042} \\
\bottomrule
\end{longtable}
}
{\small
\setlength{\tabcolsep}{2.7pt}
\renewcommand{\arraystretch}{1.0}
\begin{longtable}{llrrrrrrrrrrr}
\caption{Study 2 complete method-by-method MdASE results. SD reconstruction.}\label{tab:supp-study2-all-methods-mase-sd}\\
\toprule \shortstack{True\\ distribution} & \shortstack{Summary\\ scenario} & Proposed & Hozo & Wan & Luo & Shi-N & Shi-LN & QE & Box--Cox & MLN & Tang-wQE & Tang-MDE \\ \midrule
G & F5 & \textbf{0.040} & -- & 0.065 & 0.065 & 0.109 & 1.415 & 0.071 & 0.048 & 0.093 & 0.043 & 0.042 \\
G & Q3 & 0.068 & -- & 0.179 & 0.179 & 0.179 & 1.135 & 0.074 & 0.216 & 0.304 & \textbf{0.066} & \textbf{0.066} \\
G & R3 & 0.077 & 0.107 & 0.102 & 0.102 & 0.102 & 3.004 & \textbf{0.075} & 0.102 & 0.080 & 0.077 & 0.078 \\
LN & F5 & 0.076 & -- & 0.091 & 0.091 & 0.144 & 0.074 & 0.129 & \textbf{0.063} & 0.071 & 0.077 & 0.083 \\
LN & Q3 & 0.136 & -- & 0.355 & 0.355 & 0.355 & \textbf{0.095} & 0.138 & 0.131 & 0.100 & 0.134 & 0.135 \\
LN & R3 & 0.097 & 0.453 & 0.443 & 0.443 & 0.443 & \textbf{0.089} & 0.143 & 0.094 & 0.095 & 0.101 & 0.100 \\
N & F5 & 0.023 & -- & 0.028 & 0.028 & \textbf{0.022} & 0.063 & 0.057 & 0.029 & 0.026 & 0.026 & 0.023 \\
N & Q3 & \textbf{0.029} & -- & \textbf{0.029} & \textbf{0.029} & \textbf{0.029} & 0.038 & \textbf{0.029} & 0.032 & 0.037 & \textbf{0.029} & \textbf{0.029} \\
N & R3 & 0.061 & 0.079 & \textbf{0.056} & \textbf{0.056} & \textbf{0.056} & 0.176 & 0.060 & \textbf{0.056} & 0.058 & 0.061 & 0.062 \\
SG & F5 & \textbf{0.034} & -- & 0.046 & 0.046 & 0.052 & -- & 0.086 & -- & -- & 0.083 & 0.062 \\
SG & Q3 & 0.131 & -- & 0.079 & 0.079 & 0.079 & -- & 0.082 & -- & 0.299 & 0.074 & \textbf{0.065} \\
SG & R3 & 0.113 & 0.106 & \textbf{0.081} & \textbf{0.081} & \textbf{0.081} & -- & 0.094 & -- & -- & 0.365 & 0.371 \\
SLN & F5 & \textbf{0.051} & -- & 0.063 & 0.063 & 0.091 & -- & 0.291 & -- & -- & 0.254 & 0.190 \\
SLN & Q3 & \textbf{0.115} & -- & 0.216 & 0.216 & 0.216 & -- & 0.217 & -- & 0.180 & 0.204 & 0.193 \\
SLN & R3 & \textbf{0.237} & 0.264 & 0.255 & 0.255 & 0.255 & -- & 0.317 & -- & -- & 0.877 & 0.888 \\
SW & F5 & \textbf{0.030} & -- & 0.046 & 0.046 & 0.032 & -- & 0.065 & -- & -- & 0.061 & 0.054 \\
SW & Q3 & 0.061 & -- & \textbf{0.034} & \textbf{0.034} & \textbf{0.034} & -- & 0.036 & -- & 0.317 & 0.035 & 0.036 \\
SW & R3 & \textbf{0.061} & 0.083 & 0.086 & 0.086 & 0.086 & -- & 0.067 & -- & -- & 0.207 & 0.212 \\
W & F5 & 0.043 & -- & 0.067 & 0.067 & 0.105 & 1.418 & 0.079 & 0.053 & 0.086 & 0.045 & \textbf{0.042} \\
W & Q3 & \textbf{0.071} & -- & 0.183 & 0.183 & 0.183 & 1.082 & 0.076 & 0.196 & 0.292 & \textbf{0.071} & \textbf{0.071} \\
W & R3 & 0.080 & 0.120 & 0.116 & 0.116 & 0.116 & 3.092 & 0.082 & 0.099 & 0.085 & \textbf{0.076} & \textbf{0.076} \\
\bottomrule
\end{longtable}
}

\end{landscape}

\begin{landscape}
{\small
\setlength{\tabcolsep}{2.7pt}
\renewcommand{\arraystretch}{1.0}
\begin{longtable}{llrrrrrrrrrrr}
\caption{Study 2 RMSE by setting and method, averaged over $n=200,500,1000$; boldface identifies each row minimum. Mean reconstruction.}\label{tab:supp-study2-all-methods-mean}\\
\toprule \shortstack{True\\ distribution} & \shortstack{Summary\\ scenario} & Proposed & Hozo & Wan & Luo & Shi-N & Shi-LN & QE & Box--Cox & MLN & Tang-wQE & Tang-MDE \\ \midrule
G & F5 & \textbf{0.305} & -- & 4.523 & 1.509 & 1.509 & 3.486 & 0.41 & 0.378 & 0.414 & 0.335 & 0.353 \\
G & Q3 & 1.186 & -- & 2.116 & 2.066 & 2.066 & 2.94 & 1.165 & 1.139 & 1.55 & 1.116 & \textbf{1.083} \\
G & R3 & 0.685 & 3.085 & 10.61 & 2.038 & 2.038 & 12.06 & 0.773 & 0.675 & 0.642 & \textbf{0.623} & 0.654 \\
LN & F5 & 0.342 & -- & 8.516 & 1.335 & 1.335 & \textbf{0.33} & 0.736 & 0.38 & 0.357 & 0.561 & 1.558 \\
LN & Q3 & 0.668 & -- & 2.18 & 2.141 & 2.141 & \textbf{0.422} & 0.663 & 0.66 & 0.469 & 0.669 & 0.67 \\
LN & R3 & 0.849 & 2.939 & 18.68 & 1.547 & 1.547 & \textbf{0.656} & 1.213 & 0.662 & 0.674 & 1.441 & 1.603 \\
N & F5 & 0.243 & -- & 0.633 & \textbf{0.183} & \textbf{0.183} & 0.566 & 0.825 & 0.268 & 0.426 & 0.286 & 0.279 \\
N & Q3 & 0.472 & -- & 0.196 & \textbf{0.195} & \textbf{0.195} & 0.727 & 0.464 & 0.587 & 0.696 & 0.46 & 0.467 \\
N & R3 & 0.458 & 0.367 & 1.299 & \textbf{0.35} & \textbf{0.35} & 1.094 & 1.437 & 0.413 & 0.564 & 0.439 & 0.44 \\
SG & F5 & \textbf{0.289} & -- & 3.378 & 1.068 & 1.068 & -- & 4.623 & -- & -- & 1.213 & 1.081 \\
SG & Q3 & \textbf{1.195} & -- & 1.505 & 1.472 & 1.472 & -- & 1.505 & -- & 1.314 & 1.542 & 1.474 \\
SG & R3 & \textbf{0.767} & 2.172 & 7.871 & 1.423 & 1.423 & -- & 11.18 & -- & -- & 1.326 & 1.506 \\
SLN & F5 & \textbf{0.319} & -- & 5.688 & 1.198 & 1.198 & -- & 3.761 & -- & -- & 1.388 & 1.22 \\
SLN & Q3 & \textbf{0.795} & -- & 1.831 & 1.796 & 1.796 & -- & 1.831 & -- & 1.089 & 1.871 & 1.798 \\
SLN & R3 & \textbf{1.101} & 2.535 & 12.76 & 1.459 & 1.459 & -- & 17.80 & -- & -- & 1.341 & 1.575 \\
SW & F5 & \textbf{0.248} & -- & 2.641 & 0.951 & 0.951 & -- & 4.539 & -- & -- & 1.075 & 0.962 \\
SW & Q3 & \textbf{1.26} & -- & 1.311 & 1.282 & 1.282 & -- & 1.311 & -- & 1.295 & 1.344 & 1.284 \\
SW & R3 & \textbf{0.576} & 1.909 & 6.255 & 1.297 & 1.297 & -- & 8.941 & -- & -- & 1.216 & 1.365 \\
W & F5 & \textbf{0.296} & -- & 4.574 & 1.509 & 1.509 & 3.517 & 0.423 & 0.388 & 0.419 & 0.336 & 0.352 \\
W & Q3 & 1.18 & -- & 2.115 & 2.067 & 2.067 & 2.892 & 1.141 & 1.146 & 1.545 & 1.127 & \textbf{1.079} \\
W & R3 & 0.707 & 3.068 & 10.71 & 2.022 & 2.022 & 15.01 & 0.801 & 0.669 & 0.641 & \textbf{0.633} & 0.655 \\
\bottomrule
\end{longtable}
}
{\small
\setlength{\tabcolsep}{2.7pt}
\renewcommand{\arraystretch}{1.0}
\begin{longtable}{llrrrrrrrrrrr}
\caption{Study 2 RMSE by setting and method, averaged over $n=200,500,1000$; boldface identifies each row minimum. SD reconstruction.}\label{tab:supp-study2-all-methods-sd}\\
\toprule \shortstack{True\\ distribution} & \shortstack{Summary\\ scenario} & Proposed & Hozo & Wan & Luo & Shi-N & Shi-LN & QE & Box--Cox & MLN & Tang-wQE & Tang-MDE \\ \midrule
G & F5 & 0.82 & -- & 0.878 & 0.878 & 1.173 & 16.06 & 1.251 & 0.849 & 1.309 & 0.733 & \textbf{0.732} \\
G & Q3 & 4.678 & -- & \textbf{1.952} & \textbf{1.952} & \textbf{1.952} & 11.95 & 4.627 & 3.765 & 6.109 & 4.33 & 4.136 \\
G & R3 & 1.384 & 2.257 & 2.103 & 2.103 & 2.103 & 143.8 & 1.542 & 1.289 & 1.237 & \textbf{1.18} & 2.175 \\
LN & F5 & 1.229 & -- & 2.06 & 2.06 & 1.593 & 1.212 & 3.442 & \textbf{1.048} & 1.251 & 1.164 & 1.48 \\
LN & Q3 & 2.214 & -- & 3.927 & 3.927 & 3.927 & \textbf{1.598} & 2.207 & 2.191 & 1.72 & 2.199 & 2.206 \\
LN & R3 & 2.456 & 7.088 & 6.979 & 6.979 & 6.979 & 1.559 & 3.475 & \textbf{1.412} & 1.633 & 1.915 & 1.866 \\
N & F5 & 0.363 & -- & 0.431 & 0.431 & \textbf{0.353} & 0.926 & 0.973 & 0.434 & 0.431 & 0.424 & 0.396 \\
N & Q3 & 0.489 & -- & \textbf{0.46} & \textbf{0.46} & \textbf{0.46} & 0.586 & 0.47 & 0.495 & 0.571 & 0.468 & 0.47 \\
N & R3 & 1.066 & 1.065 & 0.829 & 0.829 & 0.829 & 3.032 & 1.04 & \textbf{0.816} & 0.911 & 0.943 & 0.943 \\
SG & F5 & \textbf{0.595} & -- & 0.691 & 0.691 & 0.659 & -- & 1.711 & -- & -- & 1.698 & 1.33 \\
SG & Q3 & 1.967 & -- & 1.014 & 1.014 & 1.014 & -- & 1.04 & -- & 4.278 & 0.968 & \textbf{0.909} \\
SG & R3 & 1.878 & 1.701 & \textbf{1.52} & \textbf{1.52} & \textbf{1.52} & -- & 1.846 & -- & -- & 5.103 & 5.184 \\
SLN & F5 & \textbf{0.773} & -- & 1.289 & 1.289 & 1.036 & -- & 4.35 & -- & -- & 4.907 & 4.019 \\
SLN & Q3 & 2.295 & -- & 2.347 & 2.347 & 2.347 & -- & 2.374 & -- & 3.564 & 2.26 & \textbf{2.151} \\
SLN & R3 & \textbf{2.896} & 4.194 & 4.095 & 4.095 & 4.095 & -- & 4.709 & -- & -- & 11.17 & 11.29 \\
SW & F5 & 0.481 & -- & 0.592 & 0.592 & \textbf{0.466} & -- & 1.019 & -- & -- & 1.035 & 0.878 \\
SW & Q3 & 1.809 & -- & 0.548 & 0.548 & 0.548 & -- & 0.559 & -- & 4.27 & \textbf{0.547} & 0.554 \\
SW & R3 & 1.139 & 1.245 & 1.114 & 1.114 & 1.114 & -- & \textbf{1.087} & -- & -- & 3.023 & 3.08 \\
W & F5 & \textbf{0.724} & -- & 0.894 & 0.894 & 1.175 & 16.28 & 1.294 & 0.856 & 1.283 & 0.752 & 0.726 \\
W & Q3 & 4.683 & -- & \textbf{1.958} & \textbf{1.958} & \textbf{1.958} & 11.73 & 4.515 & 3.778 & 6.097 & 4.339 & 4.106 \\
W & R3 & 1.387 & 2.35 & 2.182 & 2.182 & 2.182 & 414.8 & 1.596 & 1.283 & 1.242 & \textbf{1.162} & 2.099 \\
\bottomrule
\end{longtable}
}

\end{landscape}

\section{Study 3: continuous proportions}

The Beta, log-log-normal, and complementary-log-log-normal distributions were
calibrated to mean 0.70 and SD 0.25 and served as both true and candidate
families. For $Z\sim N(\mu,\sigma^2)$, the transformed-normal families were
$X=\exp\{-\exp(Z)\}$ and $X=1-\exp\{-\exp(Z)\}$. Because all candidates had
two parameters, AIC and BIC ranked them identically. Table \ref{tab:supp-study3-quantiles}
presents the population quantiles of the true distributions.

To separate estimation performance from candidate-library coverage, the
proposed method, QE, Tang-wQE, and Tang-MDE were all fitted using exactly the
same beta, LLN, and CLLN candidates. The LLN and CLLN extensions of QE and the
Tang criteria used their transformed-normal quantile, density, and moment
functions, with bounded optimization on the transformed-data parameter scale.
Thus, differences among these procedures in Study 3 do not arise from omission
of the generating family from the comparator candidate library. Complete MdASE and RMSE
results are presented in Tables \ref{tab:supp-study3-all-methods-mase-mean}--\ref{tab:supp-study3-all-methods-sd}.

\begin{table}[H]
\centering
\caption{Population quantiles of the generating distributions in Study 3.}
\label{tab:supp-study3-quantiles}
\footnotesize
\setlength{\tabcolsep}{3pt}
\begin{tabular}{lrrrrrrr}
\toprule
True distribution & $q_{0.01}$ & $q_{0.05}$ & $q_{0.25}$ & $q_{0.50}$ & $q_{0.75}$ & $q_{0.95}$ & $q_{0.99}$ \\
\midrule
B & 0.080455 & 0.209747 & 0.528602 & 0.761455 & 0.915951 & 0.991597 & 0.999137 \\
LLN & 0.013581 & 0.154730 & 0.566289 & 0.779614 & 0.896737 & 0.967332 & 0.985687 \\
CLLN & 0.131230 & 0.239961 & 0.508538 & 0.747433 & 0.930445 & 0.998993 & 0.999999 \\
\bottomrule
\end{tabular}
\par\smallskip\footnotesize\textit{Note:} B, LLN, and CLLN denote Beta, log-log-normal, and complementary-log-log-normal, respectively.
\end{table}

\begin{landscape}
{\small
\setlength{\tabcolsep}{2.7pt}
\renewcommand{\arraystretch}{1.0}
\begin{longtable}{llrrrrrrrrrrr}
\caption{Study 3 complete method-by-method MdASE results. Mean reconstruction.}\label{tab:supp-study3-all-methods-mase-mean}\\
\toprule \shortstack{True\\ distribution} & \shortstack{Summary\\ scenario} & Proposed & Hozo & Wan & Luo & Shi-N & Shi-LN & QE & Box--Cox & MLN & Tang-wQE & Tang-MDE \\ \midrule
B & F5 & \textbf{0.013} & -- & 0.080 & 0.119 & 0.119 & 0.284 & 0.014 & 0.132 & 0.065 & \textbf{0.013} & 0.014 \\
B & Q3 & \textbf{0.021} & -- & 0.141 & 0.135 & 0.135 & 0.306 & \textbf{0.021} & 0.104 & 0.114 & 0.038 & 0.077 \\
B & R3 & \textbf{0.029} & 0.245 & 0.249 & 0.209 & 0.209 & 0.648 & 0.042 & 0.200 & 0.196 & 0.033 & 0.034 \\
CLLN & F5 & 0.013 & -- & 0.079 & 0.095 & 0.095 & 0.254 & 0.013 & 0.104 & 0.032 & \textbf{0.011} & 0.020 \\
CLLN & Q3 & 0.013 & -- & 0.115 & 0.111 & 0.111 & 0.317 & 0.014 & 0.068 & 0.068 & \textbf{0.011} & 0.168 \\
CLLN & R3 & 0.031 & 0.188 & 0.235 & 0.159 & 0.159 & 0.369 & \textbf{0.028} & 0.145 & 0.141 & 0.029 & 0.029 \\
LLN & F5 & \textbf{0.013} & -- & 0.061 & 0.164 & 0.164 & 0.521 & \textbf{0.013} & 0.170 & 0.122 & 0.018 & 0.019 \\
LLN & Q3 & \textbf{0.016} & -- & 0.189 & 0.182 & 0.182 & 0.302 & 0.017 & 0.145 & 0.198 & 0.017 & 0.050 \\
LLN & R3 & \textbf{0.031} & 0.316 & 0.248 & 0.275 & 0.275 & 7.257 & 0.040 & 0.272 & 0.269 & 0.164 & 0.172 \\
\bottomrule
\end{longtable}
}
{\small
\setlength{\tabcolsep}{2.7pt}
\renewcommand{\arraystretch}{1.0}
\begin{longtable}{llrrrrrrrrrrr}
\caption{Study 3 complete method-by-method MdASE results. SD reconstruction.}\label{tab:supp-study3-all-methods-mase-sd}\\
\toprule \shortstack{True\\ distribution} & \shortstack{Summary\\ scenario} & Proposed & Hozo & Wan & Luo & Shi-N & Shi-LN & QE & Box--Cox & MLN & Tang-wQE & Tang-MDE \\ \midrule
B & F5 & \textbf{0.017} & -- & 0.105 & 0.105 & 0.033 & 0.486 & 0.021 & 0.322 & 0.221 & 0.024 & 0.021 \\
B & Q3 & \textbf{0.033} & -- & 0.148 & 0.148 & 0.148 & 0.314 & 0.034 & 0.241 & 0.277 & 0.067 & 0.130 \\
B & R3 & \textbf{0.042} & 0.352 & 0.357 & 0.357 & 0.357 & 1.284 & 0.091 & 0.575 & 0.571 & 0.069 & 0.071 \\
CLLN & F5 & \textbf{0.018} & -- & 0.068 & 0.068 & 0.087 & 0.426 & 0.019 & 0.269 & 0.178 & 0.024 & 0.021 \\
CLLN & Q3 & 0.021 & -- & 0.247 & 0.247 & 0.247 & 0.456 & 0.021 & 0.115 & 0.146 & \textbf{0.016} & 0.257 \\
CLLN & R3 & \textbf{0.042} & 0.381 & 0.386 & 0.386 & 0.386 & 0.454 & 0.059 & 0.558 & 0.554 & 0.141 & 0.141 \\
LLN & F5 & \textbf{0.023} & -- & 0.179 & 0.179 & 0.101 & 1.406 & 0.024 & 0.390 & 0.299 & 0.032 & 0.031 \\
LLN & Q3 & \textbf{0.028} & -- & 0.038 & 0.038 & 0.038 & 0.089 & 0.029 & 0.324 & 0.448 & 0.030 & 0.103 \\
LLN & R3 & \textbf{0.046} & 0.337 & 0.342 & 0.342 & 0.342 & 35.265 & 0.063 & 0.606 & 0.602 & 0.319 & 0.325 \\
\bottomrule
\end{longtable}
}

\end{landscape}

\begin{landscape}
{\small
\setlength{\tabcolsep}{2.7pt}
\renewcommand{\arraystretch}{1.0}
\begin{longtable}{llrrrrrrrrrrr}
\caption{Study 3 RMSE by setting and method, averaged over $n=200,500,1000$; boldface identifies each row minimum. Mean reconstruction.}\label{tab:supp-study3-all-methods-mean}\\
\toprule \shortstack{True\\ distribution} & \shortstack{Summary\\ scenario} & Proposed & Hozo & Wan & Luo & Shi-N & Shi-LN & QE & Box--Cox & MLN & Tang-wQE & Tang-MDE \\ \midrule
B & F5 & \textbf{0.005} & -- & 0.02 & 0.03 & 0.03 & 0.07 & 0.007 & 0.033 & 0.017 & \textbf{0.005} & \textbf{0.005} \\
B & Q3 & \textbf{0.009} & -- & 0.036 & 0.034 & 0.034 & 0.077 & \textbf{0.009} & 0.027 & 0.032 & 0.013 & 0.021 \\
B & R3 & \textbf{0.011} & 0.062 & 0.062 & 0.052 & 0.052 & 0.189 & 0.019 & 0.051 & 0.05 & 0.012 & 0.012 \\
CLLN & F5 & 0.084 & -- & 0.02 & 0.024 & 0.024 & 0.062 & \textbf{0.005} & 0.027 & 0.01 & \textbf{0.005} & 0.008 \\
CLLN & Q3 & 0.007 & -- & 0.029 & 0.028 & 0.028 & 0.079 & 0.007 & 0.02 & 0.021 & \textbf{0.006} & 0.042 \\
CLLN & R3 & 0.084 & 0.049 & 0.059 & 0.04 & 0.04 & 0.093 & 0.012 & 0.038 & 0.037 & \textbf{0.011} & \textbf{0.011} \\
LLN & F5 & \textbf{0.005} & -- & 0.016 & 0.04 & 0.04 & 26.35 & \textbf{0.005} & 0.043 & 0.031 & 0.008 & 0.008 \\
LLN & Q3 & \textbf{0.009} & -- & 0.048 & 0.046 & 0.046 & 0.076 & \textbf{0.009} & 0.037 & 0.051 & 0.01 & 0.014 \\
LLN & R3 & \textbf{0.013} & 0.08 & 0.062 & 0.068 & 0.068 & 6.7e+50 & 0.016 & 0.068 & 0.067 & 0.038 & 0.042 \\
\bottomrule
\end{longtable}
}
{\small
\setlength{\tabcolsep}{2.7pt}
\renewcommand{\arraystretch}{1.0}
\begin{longtable}{llrrrrrrrrrrr}
\caption{Study 3 RMSE by setting and method, averaged over $n=200,500,1000$; boldface identifies each row minimum. SD reconstruction.}\label{tab:supp-study3-all-methods-sd}\\
\toprule \shortstack{True\\ distribution} & \shortstack{Summary\\ scenario} & Proposed & Hozo & Wan & Luo & Shi-N & Shi-LN & QE & Box--Cox & MLN & Tang-wQE & Tang-MDE \\ \midrule
B & F5 & \textbf{0.007} & -- & 0.026 & 0.026 & 0.012 & 0.133 & 0.01 & 0.081 & 0.056 & 0.01 & 0.009 \\
B & Q3 & \textbf{0.015} & -- & 0.039 & 0.039 & 0.039 & 0.082 & \textbf{0.015} & 0.06 & 0.074 & 0.021 & 0.034 \\
B & R3 & \textbf{0.016} & 0.089 & 0.088 & 0.088 & 0.088 & 0.446 & 0.038 & 0.143 & 0.142 & 0.021 & 0.022 \\
CLLN & F5 & 0.017 & -- & 0.017 & 0.017 & 0.022 & 0.109 & \textbf{0.008} & 0.068 & 0.046 & 0.009 & \textbf{0.008} \\
CLLN & Q3 & 0.011 & -- & 0.064 & 0.064 & 0.064 & 0.118 & \textbf{0.01} & 0.037 & 0.045 & \textbf{0.01} & 0.063 \\
CLLN & R3 & \textbf{0.02} & 0.096 & 0.095 & 0.095 & 0.095 & 0.136 & 0.023 & 0.138 & 0.138 & 0.037 & 0.037 \\
LLN & F5 & \textbf{0.009} & -- & 0.045 & 0.045 & 0.027 & 1.5e+05 & \textbf{0.009} & 0.097 & 0.076 & 0.015 & 0.014 \\
LLN & Q3 & 0.016 & -- & \textbf{0.015} & \textbf{0.015} & \textbf{0.015} & 0.031 & \textbf{0.015} & 0.081 & 0.114 & 0.016 & 0.028 \\
LLN & R3 & \textbf{0.018} & 0.085 & 0.084 & 0.084 & 0.084 & 2.7e+106 & 0.026 & 0.151 & 0.15 & 0.072 & 0.08 \\
\bottomrule
\end{longtable}
}

\end{landscape}

\section{Study 4: selection-refitting bootstrap}

Study 4 used the seven high-variability families from Study 1, $n=500$, the
five-element summary, 1,000 outer replicates per family, and $B=500$ bootstrap
samples. In every outer and bootstrap sample all seven candidates were refitted
under the same prespecified eligibility rules and selected by BIC. The SD/IQR
bound remained 3. Coverage was
evaluated against the fixed population mean or SD.

For an estimand $\theta$ (the population mean or SD), let $\widehat\theta$ be
the estimate from the original reported summary and let
$\widehat\theta^{*(1)},\ldots,\widehat\theta^{*(B_s)}$ denote the finite
estimates from the $B_s$ successful selection-refitting bootstrap samples. The
reported bias-corrected interval is the \emph{BC interval without
acceleration}. Following Efron \cite{Efron1987Supp}, the bias-correction constant is
\begin{equation}
 \widehat z_0=\Phi^{-1}(\widehat p_0),\qquad
 \widehat p_0=\frac{1}{B_s}\sum_{b=1}^{B_s}
 I\!\left\{\widehat\theta^{*(b)}<\widehat\theta\right\}.
 \label{eq:supp-bc-z0}
\end{equation}
For nominal coverage $1-\alpha$, define
\begin{equation}
 \alpha_L=\Phi\!\left\{2\widehat z_0+\Phi^{-1}(\alpha/2)\right\},
 \qquad
 \alpha_U=\Phi\!\left\{2\widehat z_0+\Phi^{-1}(1-\alpha/2)\right\}.
 \label{eq:supp-bc-levels}
\end{equation}
The interval is
$[Q^*_{\alpha_L},Q^*_{\alpha_U}]$, where $Q^*_p$ is the R Type~7 empirical
quantile of the successful bootstrap estimates. Ties are handled by the strict
inequality in Equation~\eqref{eq:supp-bc-z0}: a bootstrap estimate exactly
equal to $\widehat\theta$ is not counted as being below it (and is not assigned
half weight). To avoid infinite normal quantiles when all bootstrap estimates
fall on the same side of $\widehat\theta$, the implemented proportion is
truncated to
$[0.5/B_s,\,1-0.5/B_s]$ before applying $\Phi^{-1}$. No acceleration constant
is estimated; consequently, this is a BC interval and not a bias-corrected and
accelerated (BCa) interval.

{\small\setlength{\tabcolsep}{3pt}
\begin{longtable}{llrrrrrr}
\caption{Bootstrap inferential performance in Study 4 ($n=500$, five-element summaries, and $B=500$ bootstrap samples). Coverage is evaluated against the fixed population mean and fixed population SD. Wald coverage uses the ordinary additive interval for the population mean and the delta-method log-scale interval for the population SD. BC denotes the bias-corrected percentile interval.}\label{tab:study4-inference}\\
\toprule True distribution & Estimand & True & Bias & \shortstack{Empirical\\ SD} & \shortstack{Average\\ bootstrap SE} & \shortstack{Additive mean /\\ log-scale SD\\ Wald CP} & \shortstack{BC percentile\\ CP} \\ \midrule
N & Mean & 50.000 & -0.021 & 0.884 & 0.868 & 0.949 & 0.941 \\
N & SD & 18.000 & 0.017 & 0.841 & 0.813 & 0.943 & 0.937 \\
LN & Mean & 10.000 & -0.008 & 0.886 & 0.873 & 0.934 & 0.938 \\
LN & SD & 18.000 & 0.073 & 3.053 & 3.047 & 0.942 & 0.950 \\
W & Mean & 10.000 & -0.112 & 1.001 & 1.027 & 0.936 & 0.942 \\
W & SD & 18.000 & -0.502 & 2.803 & 2.807 & 0.918 & 0.926 \\
G & Mean & 10.000 & 0.048 & 1.079 & 1.080 & 0.959 & 0.944 \\
G & SD & 18.000 & 0.170 & 2.440 & 2.504 & 0.964 & 0.955 \\
SLN & Mean & 10.000 & 0.017 & 1.037 & 1.045 & 0.942 & 0.943 \\
SLN & SD & 18.000 & 0.095 & 3.001 & 3.099 & 0.965 & 0.964 \\
SW & Mean & 10.000 & 2.581 & 1.384 & 2.243 & 0.932 & 0.637 \\
SW & SD & 18.000 & 16.205 & 5.895 & 8.285 & 0.074 & 0.028 \\
SG & Mean & 10.000 & 3.122 & 1.641 & 3.182 & 0.942 & 0.479 \\
SG & SD & 18.000 & 20.963 & 7.640 & 11.937 & 0.073 & 0.002 \\
\bottomrule
\end{longtable}
}

The table reports additive Wald CP and BC-without-acceleration CP for the
mean, and log-scale Wald CP and BC-without-acceleration CP for the SD. The BC
interval is defined in Equations~\eqref{eq:supp-bc-z0}--\eqref{eq:supp-bc-levels}.
Overall,
coverage for the mean was generally satisfactory, and coverage for the SD was
satisfactory in most cases. Coverage was approximately nominal for N, LN, W,
G, and SLN, apart from modest undercoverage for Weibull SD. BIC selected
shifted log-normal in 99.4\% and
97.4\% of shifted-Weibull and shifted-gamma replicates, respectively.
Bootstrap resampling from these selected, misspecified models reproduced
conditional variability but not the structural selection bias. Consequently,
log-scale Wald coverage for the SD fell to 0.074 and 0.073 and BC SD coverage to 0.028 and
0.002 for SW and SG. Their mean BC coverage was also low (0.637 and 0.479).
The much higher additive Wald coverage for the mean (0.932 and 0.942) resulted partly
from inflated bootstrap SEs and should not be interpreted as evidence that the
bias was corrected.

\section{Adjacent-sample-size sensitivity analysis}

We compared adjacent noninteger- and integer-rank sample sizes
$(200,201)$, $(500,501)$, and $(1000,1001)$ using normal, LN, Weibull, and
gamma data with mean 10 and SD 3. Quartile and five-element summaries were
examined with 1,000 replicates per setting. The fitted family was fixed at the
generating family, removing model-selection error as a source of differences.
No SD/IQR restriction was applied.
The complete replicate-level results, cell-level performance summaries, and
paired comparisons are saved with the reproducible analysis in
\path{working_likelihood_sensitivity.Rmd} and
\path{simulation_results/working_likelihood_sensitivity/}.

\begin{table}[H]
\centering
\caption{Adjacent-sample-size sensitivity analysis for noninteger versus
integer Type~7 ranks. Each entry summarizes eight comparisons (four generating
families and two summary scenarios).}
\label{tab:working-likelihood-sensitivity}
\begin{tabular}{llcc}
\toprule
Sample-size pair & Estimand &
Mean absolute difference in & Mean RMSE ratio \\
$(n_{\mathrm{nonint}}/n_{\mathrm{int}})$ & & absolute relative bias &
$(\mathrm{noninteger}/\mathrm{integer})$ \\
\midrule
200/201   & Mean & 0.0005 & 1.021 \\
200/201   & SD   & 0.0020 & 1.022 \\
500/501   & Mean & 0.0003 & 1.006 \\
500/501   & SD   & 0.0018 & 1.019 \\
1000/1001 & Mean & 0.0002 & 0.984 \\
1000/1001 & SD   & 0.0008 & 1.009 \\
\bottomrule
\end{tabular}
\begin{minipage}{0.94\textwidth}
\footnotesize\textit{Notes:} The first member of each adjacent sample-size pair
has noninteger Type~7 quartile or median ranks and uses the rank-based working
likelihood; the second has integer ranks and uses the finite-sample
order-statistic likelihood. This comparison is not a direct validation against
an exact interpolated-quantile likelihood.
The fitted family was fixed at the generating family. Generating distributions
were normal, LN, Weibull, and Gamma, each with population mean 10 and SD 3.
The two scenarios were Q3 and F5. Each cell used 1,000 replicates. A positive
bias difference indicates greater absolute relative bias for the working
likelihood. Across all 48 individual comparisons, RMSE ratios ranged from
0.934 to 1.065.
\end{minipage}
\end{table}

The small differences shown in Table \ref{tab:working-likelihood-sensitivity} indicate similar reconstruction
accuracy at the adjacent sample sizes under correct family specification.
This is an adjacent-sample-size sensitivity analysis, not a direct
exact-versus-working likelihood validation: members of each pair have adjacent
rather than identical sample sizes, and an exact likelihood for interpolated
quantiles was not evaluated.

\section{Detailed complete-data reconstruction benchmark results}
\label{sec:supp-real-applications}

\subsection{Datasets and implementation}

The complete-data reconstruction benchmark combined 14 publicly available
medical datasets. The
first seven were the blood-storage prostate-cancer cohort (preoperative PSA),
the video versus standard laryngoscope trial (total intubation time), the
licorice-gargle trial (preoperative BMI), the SmartPill cohort (whole-gut
transit time), the Obstetrics and Periodontal Therapy trial (birth weight), the
Mayo primary biliary cirrhosis study (serum bilirubin), and the German Breast
Cancer Study Group 2 study (progesterone-receptor concentration). Their source
pages are \url{https://higgi13425.github.io/medicaldata/},
\url{https://hbiostat.org/data/}, and
\url{https://cran.r-project.org/package=TH.data}.

The seven additional datasets were obtained from the Vanderbilt University
Department of Biostatistics repository, which permits reuse with attribution:
the Body Fat data (abdominal circumference), central Virginia diabetes
screening study (stabilized glucose), Rosner FEV study (forced expiratory
volume), right-heart catheterization cohort (day-1 bilirubin), UCLA stress
echocardiography data (baseline ejection fraction), VA lung-cancer trial
(months from diagnosis to randomization), and Byar--Greene prostate-cancer
trial (serum prostatic acid phosphatase). Documentation is available at
\url{https://hbiostat.org/data/}. Data obtained from the repository are used
courtesy of the Vanderbilt University Department of Biostatistics.

Table~\ref{tab:dataset-provenance} provides an auditable record of the
package object or local source file, software version or retrieval date,
dataset-specific URL, original study citation, analyzed variable, and
preprocessing rule for every benchmark dataset.

\begin{landscape}
\begingroup
\fontsize{7.7}{8.6}\selectfont
\setlength{\tabcolsep}{2.5pt}
\renewcommand{\arraystretch}{1.03}
\begin{longtable}{p{2.35cm}p{2.75cm}p{1.75cm}p{2.25cm}p{3.75cm}p{3.05cm}p{0.65cm}}
\caption{Provenance and preprocessing of the datasets used in the complete-data reconstruction benchmark.}\label{tab:dataset-provenance}\\
\toprule
Dataset & Package object or file & Version or retrieval date & Dataset-specific source & Original study or data-source citation & Analyzed variable & Rule \\
\midrule
\endfirsthead
\multicolumn{7}{l}{\tablename\ \thetable\ (continued)}\\
\toprule
Dataset & Package object or file & Version or retrieval date & Dataset-specific source & Original study or data-source citation & Analyzed variable & Rule \\
\midrule
\endhead
\midrule
\multicolumn{7}{r}{Continued on next page}\\
\endfoot
\bottomrule
\endlastfoot
Blood storage & \texttt{medicaldata}\newline\texttt{blood\_storage} & \texttt{medicaldata} 0.2.0 & \href{https://higgi13425.github.io/medicaldata/reference/blood_storage.html}{Dataset page} & Cata et al. (2011) \cite{Cata2011} & \texttt{PreopPSA}: preoperative PSA (ng/mL) & P1 \\
Laryngoscope & \texttt{medicaldata}\newline\texttt{laryngoscope} & \texttt{medicaldata} 0.2.0 & \href{https://higgi13425.github.io/medicaldata/reference/laryngoscope.html}{Dataset page} & Abdallah et al. (2011) \cite{Abdallah2011} & \texttt{total\_intubation}\newline\texttt{\_time} (seconds) & P1 \\
Licorice gargle & \texttt{medicaldata}\newline\texttt{licorice\_gargle} & \texttt{medicaldata} 0.2.0 & \href{https://higgi13425.github.io/medicaldata/reference/licorice_gargle.html}{Dataset page} & Ruetzler et al. (2013) \cite{Ruetzler2013} & \texttt{preOp\_calcBMI} (kg/m$^2$) & P1 \\
SmartPill & \texttt{medicaldata}\newline\texttt{smartpill} & \texttt{medicaldata} 0.2.0 & \href{https://higgi13425.github.io/medicaldata/reference/smartpill.html}{Dataset page} & Rauch et al. (2012) \cite{Rauch2012} & \texttt{WG.Time}: whole-gut transit time (hours) & P1 \\
OPT & \texttt{medicaldata}\newline\texttt{opt} & \texttt{medicaldata} 0.2.0 & \href{https://higgi13425.github.io/medicaldata/reference/opt.html}{Dataset page} & Michalowicz et al. (2006) \cite{Michalowicz2006} & \texttt{Birthweight} (grams) & P1 \\
Primary biliary cirrhosis & \texttt{survival}\newline\texttt{pbc} & \texttt{survival} 3.8-6 & \href{https://hbiostat.org/data/repo/pbc}{Dataset page} & Fleming and Harrington (1991) \cite{Fleming1991Supp} & \texttt{bili}: serum bilirubin (mg/dL) & P1 \\
GBSG2 & \texttt{TH.data}\newline\texttt{GBSG2} & \texttt{TH.data} 1.1-5 & \href{https://rdrr.io/cran/TH.data/man/GBSG2.html}{Dataset page} & Schumacher et al. (1994) \cite{Schumacher1994Supp} & \texttt{progrec}: progesterone receptor (fmol) & P1 \\
Body Fat & \texttt{bodyfat.csv} & Retrieved 2026-12-07 & \href{https://hbiostat.org/data/repo/cbodyfat}{Dataset page} & Johnson (1996) \cite{Johnson1996} & \texttt{Abdomen}: abdominal circumference (cm) & P1 \\
Diabetes & \texttt{diabetes.csv} & Retrieved 2026-12-07 & \href{https://hbiostat.org/data/repo/diabetes}{Dataset page} & Willems et al. (1997) \cite{Willems1997} & \texttt{stab.glu}: stabilized glucose (mg/dL) & P1 \\
FEV & \texttt{FEV.csv} & Retrieved 2026-12-07 & \href{https://hbiostat.org/data/repo/fev}{Dataset page} & Rosner FEV data; the repository documentation does not identify an original article & \texttt{fev}: forced expiratory volume (L) & P1 \\
RHC & \texttt{rhc.csv} & Retrieved 2026-12-07 & \href{https://hbiostat.org/data/repo/rhc}{Dataset page} & Connors et al. (1996) \cite{Connors1996} & \texttt{bili1}: day-1 bilirubin (mg/dL) & P1 \\
Stress echocardiography & \texttt{stressEcho.csv} & Retrieved 2026-12-07 & \href{https://hbiostat.org/data/repo/stressecho}{Dataset page} & UCLA stress-echocardiography data, contributed by Alan Garfinkel; no original article is specified in the repository & \texttt{baseEF}: baseline ejection fraction (\%) & P1 \\
VA lung cancer & \texttt{valung.csv} & Retrieved 2026-12-07 & \href{https://hbiostat.org/data/repo/valung.html}{Dataset page} & Veterans Administration Lung Cancer Trial; Kalbfleisch and Prentice (1980) \cite{Kalbfleisch1980} & \texttt{diagtime}: diagnosis-to-randomization time (months) & P1 \\
Prostate cancer & \texttt{prostate.rda} & Retrieved 2026-12-07 & \href{https://hbiostat.org/data/repo/prostate}{Dataset page} & Byar and Green (1980) \cite{ByarGreen1980} & \texttt{ap}: serum prostatic acid phosphatase & P1 \\
\end{longtable}

\noindent\textbf{P1 (common preprocessing rule).} The variable was
prespecified and extracted before fitting any reconstruction method. Missing
and nonfinite observations were removed; no winsorization, trimming,
transformation, or outlier deletion was applied. Sample size and R type-7 Q3,
R3, and F5 summaries were then calculated from the retained observations.
Original-study citations are reported as documented by the package or data
repository; absence of an identified original article is stated explicitly.
\endgroup

\end{landscape}

All analyses used R Type~7 sample quantiles. The proposed candidate set was
normal, log-normal, Weibull, gamma, shifted log-normal, shifted Weibull, and
shifted gamma. Selection used BIC, the nonnormal SD/IQR bound was 3 for the
quartile and five-element scenarios, and
\texttt{allow\_boundary=FALSE}. The detailed tables below give the observed
complete-data statistic and the reconstruction from every applicable method.
A dash in the detailed tables indicates structural inapplicability. No
numerical fitting failures occurred in this benchmark;
Table~\ref{tab:real-availability} reports the finite, structural-exclusion,
and numerical-failure counts for every method--scenario cell. Proposed-method bootstrap standard errors
were calculated with 1,000 selection-refitting bootstrap samples and are
available in the reproducibility files; the tables focus on the point
estimates used in the accuracy comparison.
For inference, additive Wald intervals were used for reconstructed means and
delta-method log-scale Wald intervals for reconstructed SDs. Bias-corrected
percentile intervals were also calculated for both estimands. Their
scenario-specific descriptive target-inclusion proportions are reported in
the main article; they should not be interpreted as repeated-sampling coverage
probabilities because the benchmark targets are realized sample statistics.

Tang-wQE and Tang-MDE were fitted over the normal, log-normal, gamma, and
Weibull families, with family selection based on the sum of squared errors,
as in the simulation comparisons. Their candidate set excluded beta because
none of the benchmark outcomes were continuous proportions on $(0,1)$.
Their bounded optimization, starting
values, and parameter limits followed the authors' standalone R code.

\subsection{Availability, common-set, and paired comparisons}

The primary main-text comparison uses the common dataset set within each
summary scenario: 14 datasets for Q3 and 13 for R3 and F5; see Table \ref{tab:real-availability}. Methods structurally
undefined for an entire scenario were not used to define that scenario's
intersection. To show that conclusions are not an artifact of this common-set
restriction, Table~\ref{tab:real-paired-masre} compares the proposed method
with each comparator on the datasets where both produced a finite estimate.
The pair-specific value of $D$ is reported in every row.

\begin{table}[H]
\centering
\caption{Availability and failure accounting for every method--scenario cell in the 14-dataset benchmark. Structural exclusions denote methods not defined for a scenario or requiring positive reported values. Numerical failures comprise all other nonfinite or unsuccessful fits.}
\label{tab:real-availability}
\small
\begin{tabular}{llrrrrr}
\toprule
Method & Summary & Total & Finite mean & Finite SD & Structural & Numerical failures\\
\midrule
Proposed BIC & Q3 & 14 & 14 & 14 & 0 & 0 \\
Proposed BIC & R3 & 14 & 14 & 14 & 0 & 0 \\
Proposed BIC & F5 & 14 & 14 & 14 & 0 & 0 \\
Hozo & Q3 & 14 & 0 & 0 & 14 & 0 \\
Hozo & R3 & 14 & 14 & 14 & 0 & 0 \\
Hozo & F5 & 14 & 0 & 0 & 14 & 0 \\
Wan & Q3 & 14 & 14 & 14 & 0 & 0 \\
Wan & R3 & 14 & 14 & 14 & 0 & 0 \\
Wan & F5 & 14 & 14 & 14 & 0 & 0 \\
Luo & Q3 & 14 & 14 & 14 & 0 & 0 \\
Luo & R3 & 14 & 14 & 14 & 0 & 0 \\
Luo & F5 & 14 & 14 & 14 & 0 & 0 \\
Shi normal & Q3 & 14 & 14 & 14 & 0 & 0 \\
Shi normal & R3 & 14 & 14 & 14 & 0 & 0 \\
Shi normal & F5 & 14 & 14 & 14 & 0 & 0 \\
Shi log-normal & Q3 & 14 & 14 & 14 & 0 & 0 \\
Shi log-normal & R3 & 14 & 13 & 13 & 1 & 0 \\
Shi log-normal & F5 & 14 & 13 & 13 & 1 & 0 \\
QE & Q3 & 14 & 14 & 14 & 0 & 0 \\
QE & R3 & 14 & 14 & 14 & 0 & 0 \\
QE & F5 & 14 & 14 & 14 & 0 & 0 \\
Box--Cox & Q3 & 14 & 14 & 14 & 0 & 0 \\
Box--Cox & R3 & 14 & 13 & 13 & 1 & 0 \\
Box--Cox & F5 & 14 & 13 & 13 & 1 & 0 \\
MLN & Q3 & 14 & 14 & 14 & 0 & 0 \\
MLN & R3 & 14 & 13 & 13 & 1 & 0 \\
MLN & F5 & 14 & 13 & 13 & 1 & 0 \\
Tang-wQE & Q3 & 14 & 14 & 14 & 0 & 0 \\
Tang-wQE & R3 & 14 & 14 & 14 & 0 & 0 \\
Tang-wQE & F5 & 14 & 14 & 14 & 0 & 0 \\
Tang-MDE & Q3 & 14 & 14 & 14 & 0 & 0 \\
Tang-MDE & R3 & 14 & 14 & 14 & 0 & 0 \\
Tang-MDE & F5 & 14 & 14 & 14 & 0 & 0 \\
\bottomrule
\end{tabular}
\end{table}

\begin{longtable}{lllrrr}
\caption{Paired proposed-versus-comparator MASRE. Each pair is evaluated only on datasets for which both methods produced a finite estimate; $D$ is the paired dataset count. Rounded minima within each pair are bold.}\label{tab:real-paired-masre}\\
\toprule
Summary & Estimand & Comparator & $D$ & Proposed & Comparator\\
\midrule
\endfirsthead
\multicolumn{6}{c}{\tablename~\thetable{} continued}\\
\toprule
Summary & Estimand & Comparator & $D$ & Proposed & Comparator\\
\midrule
\endhead
\bottomrule \endlastfoot
Q3 & Mean & Hozo & 0 & -- & -- \\
Q3 & SD & Hozo & 0 & -- & -- \\
Q3 & Mean & Wan & 14 & \textbf{0.096} & 0.185 \\
Q3 & SD & Wan & 14 & \textbf{0.296} & 0.447 \\
Q3 & Mean & Luo & 14 & \textbf{0.096} & 0.182 \\
Q3 & SD & Luo & 14 & \textbf{0.296} & 0.447 \\
Q3 & Mean & Shi normal & 14 & \textbf{0.096} & 0.182 \\
Q3 & SD & Shi normal & 14 & \textbf{0.296} & 0.447 \\
Q3 & Mean & Shi log-normal & 14 & \textbf{0.096} & 0.188 \\
Q3 & SD & Shi log-normal & 14 & \textbf{0.296} & 1.312 \\
Q3 & Mean & QE & 14 & \textbf{0.096} & 0.172 \\
Q3 & SD & QE & 14 & \textbf{0.296} & 1.154 \\
Q3 & Mean & Box--Cox & 14 & \textbf{0.096} & 0.147 \\
Q3 & SD & Box--Cox & 14 & \textbf{0.296} & 0.493 \\
Q3 & Mean & MLN & 14 & \textbf{0.096} & 0.178 \\
Q3 & SD & MLN & 14 & \textbf{0.296} & 0.883 \\
Q3 & Mean & Tang-wQE & 14 & \textbf{0.096} & 0.194 \\
Q3 & SD & Tang-wQE & 14 & \textbf{0.296} & 1.510 \\
Q3 & Mean & Tang-MDE & 14 & \textbf{0.096} & 0.120 \\
Q3 & SD & Tang-MDE & 14 & \textbf{0.296} & 0.366 \\
R3 & Mean & Hozo & 14 & \textbf{0.106} & 0.243 \\
R3 & SD & Hozo & 14 & 0.405 & \textbf{0.394} \\
R3 & Mean & Wan & 14 & \textbf{0.106} & 1.192 \\
R3 & SD & Wan & 14 & 0.405 & \textbf{0.387} \\
R3 & Mean & Luo & 14 & \textbf{0.106} & 0.146 \\
R3 & SD & Luo & 14 & 0.405 & \textbf{0.387} \\
R3 & Mean & Shi normal & 14 & \textbf{0.106} & 0.146 \\
R3 & SD & Shi normal & 14 & 0.405 & \textbf{0.387} \\
R3 & Mean & Shi log-normal & 13 & \textbf{0.109} & 0.192 \\
R3 & SD & Shi log-normal & 13 & \textbf{0.412} & 0.528 \\
R3 & Mean & QE & 14 & \textbf{0.106} & 0.206 \\
R3 & SD & QE & 14 & 0.405 & \textbf{0.383} \\
R3 & Mean & Box--Cox & 13 & \textbf{0.109} & 0.110 \\
R3 & SD & Box--Cox & 13 & 0.412 & \textbf{0.289} \\
R3 & Mean & MLN & 13 & \textbf{0.109} & 0.136 \\
R3 & SD & MLN & 13 & 0.412 & \textbf{0.337} \\
R3 & Mean & Tang-wQE & 14 & \textbf{0.106} & 0.147 \\
R3 & SD & Tang-wQE & 14 & 0.405 & \textbf{0.277} \\
R3 & Mean & Tang-MDE & 14 & \textbf{0.106} & 0.165 \\
R3 & SD & Tang-MDE & 14 & 0.405 & \textbf{0.327} \\
F5 & Mean & Hozo & 0 & -- & -- \\
F5 & SD & Hozo & 0 & -- & -- \\
F5 & Mean & Wan & 14 & \textbf{0.107} & 0.516 \\
F5 & SD & Wan & 14 & 0.372 & \textbf{0.156} \\
F5 & Mean & Luo & 14 & \textbf{0.107} & 0.111 \\
F5 & SD & Luo & 14 & 0.372 & \textbf{0.156} \\
F5 & Mean & Shi normal & 14 & \textbf{0.107} & 0.111 \\
F5 & SD & Shi normal & 14 & 0.372 & \textbf{0.242} \\
F5 & Mean & Shi log-normal & 13 & \textbf{0.105} & 0.108 \\
F5 & SD & Shi log-normal & 13 & 0.372 & \textbf{0.322} \\
F5 & Mean & QE & 14 & \textbf{0.107} & 0.109 \\
F5 & SD & QE & 14 & \textbf{0.372} & 0.626 \\
F5 & Mean & Box--Cox & 13 & 0.105 & \textbf{0.097} \\
F5 & SD & Box--Cox & 13 & 0.372 & \textbf{0.317} \\
F5 & Mean & MLN & 13 & \textbf{0.105} & 0.112 \\
F5 & SD & MLN & 13 & 0.372 & \textbf{0.348} \\
F5 & Mean & Tang-wQE & 14 & \textbf{0.107} & 0.220 \\
F5 & SD & Tang-wQE & 14 & \textbf{0.372} & 0.386 \\
F5 & Mean & Tang-MDE & 14 & \textbf{0.107} & 0.150 \\
F5 & SD & Tang-MDE & 14 & 0.372 & \textbf{0.279} \\
\end{longtable}

\subsection{Variable-level estimates}

\begin{landscape}
\footnotesize
\setlength{\tabcolsep}{1.2pt}
\begin{longtable}{@{}
p{1.8cm}p{2.4cm}rrrrrrrrrrrrr@{}
}
\caption{Reconstructed sample mean from the quartile summary $(Q_1,M,Q_3)$. Boldface identifies the reconstruction closest to the observed complete-data value.}\label{tab:real-detailed-quantiles-mean}\\
\toprule
Dataset & Variable & $n$ & Observed & Proposed & Hozo & Wan & Luo & Shi-N & Shi-LN & QE & Box--Cox & MLN & Tang-wQE & Tang-MDE \\
\midrule
\endfirsthead
\multicolumn{15}{c}{\tablename~\thetable{} continued}\\
\toprule
Dataset & Variable & $n$ & Observed & Proposed & Hozo & Wan & Luo & Shi-N & Shi-LN & QE & Box--Cox & MLN & Tang-wQE & Tang-MDE \\
\midrule
\endhead
\midrule \multicolumn{15}{r}{Continued on next page}\\ \endfoot
\bottomrule \endlastfoot
Body Fat Data & Abdominal circumference & 252 & 92.56 & 92.09 & -- & 91.62 & 91.65 & 91.65 & 92.10 & 92.08 & \textbf{92.12} & 92.04 & 92.05 & 92.11 \\
Byar--Greene prostate-cancer trial & Serum prostatic acid phosphatase & 502 & 12.18 & 2.602 & -- & 1.392 & 1.427 & 1.427 & 2.465 & \textbf{4.703} & 2.483 & 2.553 & 2.224 & 1.425 \\
Central Virginia diabetes screening & Stabilized glucose (mg/dL) & 403 & 106.7 & \textbf{102.1} & -- & 92.00 & 92.15 & 92.15 & 93.39 & 93.35 & 93.30 & 93.27 & 93.29 & 93.86 \\
German Breast Cancer Study Group 2 & Progesterone receptor (fmol) & 686 & 110.0 & 127.3 & -- & 57.08 & 58.33 & 58.33 & 322.8 & 287.5 & 195.3 & 292.1 & 334.0 & \textbf{104.7} \\
Licorice gargle randomized trial & Preoperative BMI (kg/m2) & 235 & 25.59 & 25.37 & -- & 25.62 & \textbf{25.60} & \textbf{25.60} & 25.85 & 25.37 & 25.14 & 25.84 & 25.38 & 25.36 \\
Mayo primary biliary cirrhosis study & Serum bilirubin (mg/dL) & 418 & 3.221 & 2.934 & -- & 1.867 & 1.891 & 1.891 & 2.786 & \textbf{3.073} & 2.809 & 2.789 & 2.835 & 2.533 \\
Obstetrics and Periodontal Therapy trial & Birth weight (g) & 809 & 3198.8 & 3283.2 & -- & \textbf{3268.3} & 3268.5 & 3268.5 & 3290.7 & 3282.5 & 3276.1 & 3290.9 & 3283.6 & 3283.3 \\
Prostate cancer blood-storage cohort & Preoperative PSA (ng/mL) & 313 & 8.185 & \textbf{7.895} & -- & 6.727 & 6.754 & 6.754 & 7.204 & 7.241 & 7.215 & 7.212 & 7.21 & 7.331 \\
Right-heart catheterization cohort & Day-1 bilirubin & 5735 & 2.267 & \textbf{1.249} & -- & 1.07 & 1.073 & 1.073 & 1.137 & 1.14 & 1.138 & 1.138 & 1.136 & 1.145 \\
Rosner FEV study & Forced expiratory volume (L) & 654 & 2.637 & 2.549 & -- & 2.549 & 2.549 & 2.549 & \textbf{2.65} & 2.549 & 2.553 & 2.613 & 2.549 & 2.549 \\
SmartPill intestinal-transit cohort & Whole-gut transit time (hours) & 94 & 58.13 & 39.92 & -- & 34.56 & 34.82 & 34.82 & 39.43 & 40.23 & 39.69 & 39.16 & 39.70 & \textbf{41.11} \\
UCLA stress echocardiography & Baseline ejection fraction (\%) & 558 & 55.60 & \textbf{57.00} & -- & 57.00 & 57.00 & 57.00 & 57.33 & 57.00 & 57.01 & 57.33 & 57.00 & 57.00 \\
VA lung-cancer trial & Months from diagnosis to randomization & 137 & 8.774 & 8.758 & -- & 6.333 & 6.406 & 6.406 & 8.731 & 9.34 & 8.862 & \textbf{8.762} & 8.85 & 9.246 \\
Video versus standard laryngoscope trial & Total intubation time (seconds) & 99 & 37.48 & 36.30 & -- & 33.58 & 33.72 & 33.72 & 36.21 & 36.40 & 36.33 & 36.01 & 36.22 & \textbf{36.74} \\
\end{longtable}
\end{landscape}

\begin{landscape}
\footnotesize
\setlength{\tabcolsep}{1.2pt}
\begin{longtable}{@{}
p{1.8cm}p{2.4cm}rrrrrrrrrrrrr@{}
}
\caption{Reconstructed sample SD from the quartile summary $(Q_1,M,Q_3)$. Boldface identifies the reconstruction closest to the observed complete-data value.}\label{tab:real-detailed-quantiles-sd}\\
\toprule
Dataset & Variable & $n$ & Observed & Proposed & Hozo & Wan & Luo & Shi-N & Shi-LN & QE & Box--Cox & MLN & Tang-wQE & Tang-MDE \\
\midrule
\endfirsthead
\multicolumn{15}{c}{\tablename~\thetable{} continued}\\
\toprule
Dataset & Variable & $n$ & Observed & Proposed & Hozo & Wan & Luo & Shi-N & Shi-LN & QE & Box--Cox & MLN & Tang-wQE & Tang-MDE \\
\midrule
\endhead
\midrule \multicolumn{15}{r}{Continued on next page}\\ \endfoot
\bottomrule \endlastfoot
Body Fat Data & Abdominal circumference & 252 & 10.78 & 11.02 & -- & 11.00 & 11.00 & 11.00 & 11.04 & 11.07 & 11.07 & \textbf{10.93} & 11.05 & 11.09 \\
Byar--Greene prostate-cancer trial & Serum prostatic acid phosphatase & 502 & 62.17 & 6.01 & -- & 1.84 & 1.84 & 1.84 & 5.181 & \textbf{25.67} & 5.151 & 5.455 & 2.916 & 2.789 \\
Central Virginia diabetes screening & Stabilized glucose (mg/dL) & 403 & 53.08 & \textbf{44.55} & -- & 18.60 & 18.60 & 18.60 & 18.83 & 19.32 & 18.85 & 18.75 & 19.40 & 20.11 \\
German Breast Cancer Study Group 2 & Progesterone receptor (fmol) & 686 & 202.3 & 264.3 & -- & 92.67 & 92.67 & 92.67 & 2981.1 & 2559.2 & 674.7 & 1784.1 & 3561.3 & \textbf{163.1} \\
Licorice gargle randomized trial & Preoperative BMI (kg/m2) & 235 & 4.272 & \textbf{4.3} & -- & 4.334 & 4.334 & 4.334 & 4.433 & 4.328 & 4.402 & 4.348 & 4.307 & 4.306 \\
Mayo primary biliary cirrhosis study & Serum bilirubin (mg/dL) & 418 & 4.408 & 3.745 & -- & 1.934 & 1.934 & 1.934 & 4.006 & 5.444 & 4.185 & 4.117 & \textbf{4.276} & 2.503 \\
Obstetrics and Periodontal Therapy trial & Birth weight (g) & 809 & 683.3 & 461.1 & -- & 460.4 & 460.4 & 460.4 & 466.6 & 461.9 & 462.0 & \textbf{467.9} & 462.6 & 462.5 \\
Prostate cancer blood-storage cohort & Preoperative PSA (ng/mL) & 313 & 6.005 & \textbf{4.512} & -- & 2.994 & 2.994 & 2.994 & 3.315 & 3.527 & 3.336 & 3.326 & 3.404 & 3.543 \\
Right-heart catheterization cohort & Day-1 bilirubin & 5735 & 4.802 & \textbf{0.799} & -- & 0.445 & 0.445 & 0.445 & 0.493 & 0.511 & 0.495 & 0.495 & 0.498 & 0.506 \\
Rosner FEV study & Forced expiratory volume (L) & 654 & 0.867 & 0.846 & -- & 0.845 & 0.845 & 0.845 & 0.917 & 0.843 & 0.833 & \textbf{0.859} & 0.843 & 0.843 \\
SmartPill intestinal-transit cohort & Whole-gut transit time (hours) & 94 & 100.2 & 27.93 & -- & 21.69 & 21.69 & 21.69 & 26.19 & \textbf{29.86} & 27.24 & 25.99 & 27.65 & 29.51 \\
UCLA stress echocardiography & Baseline ejection fraction (\%) & 558 & 10.32 & 7.444 & -- & 7.432 & 7.432 & 7.432 & \textbf{7.515} & 7.413 & 7.439 & 7.497 & 7.413 & 7.413 \\
VA lung-cancer trial & Months from diagnosis to randomization & 137 & 10.61 & 10.81 & -- & 5.994 & 5.994 & 5.994 & 10.32 & 13.33 & 11.14 & \textbf{10.80} & 11.18 & 11.93 \\
Video versus standard laryngoscope trial & Total intubation time (seconds) & 99 & 21.02 & 17.91 & -- & 15.80 & 15.80 & 15.80 & 17.53 & \textbf{18.64} & 18.07 & 17.14 & 17.95 & 18.54 \\
\end{longtable}
\end{landscape}

\begin{landscape}
\footnotesize
\setlength{\tabcolsep}{1.2pt}
\begin{longtable}{@{}
p{1.8cm}p{2.4cm}rrrrrrrrrrrrr@{}
}
\caption{Reconstructed sample mean from the range summary $(X_{(1)},M,X_{(n)})$. Boldface identifies the reconstruction closest to the observed complete-data value.}\label{tab:real-detailed-range-mean}\\
\toprule
Dataset & Variable & $n$ & Observed & Proposed & Hozo & Wan & Luo & Shi-N & Shi-LN & QE & Box--Cox & MLN & Tang-wQE & Tang-MDE \\
\midrule
\endfirsthead
\multicolumn{15}{c}{\tablename~\thetable{} continued}\\
\toprule
Dataset & Variable & $n$ & Observed & Proposed & Hozo & Wan & Luo & Shi-N & Shi-LN & QE & Box--Cox & MLN & Tang-wQE & Tang-MDE \\
\midrule
\endhead
\midrule \multicolumn{15}{r}{Continued on next page}\\ \endfoot
\bottomrule \endlastfoot
Body Fat Data & Abdominal circumference & 252 & 92.56 & 93.53 & 90.95 & 99.85 & 92.01 & 92.01 & 92.36 & 98.35 & 92.39 & 92.08 & 92.71 & \textbf{92.55} \\
Byar--Greene prostate-cancer trial & Serum prostatic acid phosphatase & 502 & 12.18 & 1.233 & 0.7 & 250.3 & 18.85 & 18.85 & 2.396 & 21.04 & 2.51 & 1.226 & 21.19 & \textbf{16.54} \\
Central Virginia diabetes screening & Stabilized glucose (mg/dL) & 403 & 106.7 & \textbf{101.8} & 89.00 & 152.8 & 94.43 & 94.43 & 96.29 & 112.5 & 96.35 & 93.70 & 99.46 & 98.98 \\
German Breast Cancer Study Group 2 & Progesterone receptor (fmol) & 686 & 110.0 & 95.64 & 32.50 & 611.2 & 66.04 & 66.04 & -- & 46.22 & -- & -- & \textbf{113.2} & 61.17 \\
Licorice gargle randomized trial & Preoperative BMI (kg/m2) & 235 & 25.59 & 25.91 & 25.91 & 25.94 & 25.91 & 25.91 & 26.06 & 25.95 & \textbf{25.89} & 26.03 & 25.91 & 25.91 \\
Mayo primary biliary cirrhosis study & Serum bilirubin (mg/dL) & 418 & 3.221 & 2.441 & 1.4 & 7.775 & 1.929 & 1.929 & 1.92 & \textbf{2.488} & 1.926 & 1.764 & 2.11 & 2.093 \\
Obstetrics and Periodontal Therapy trial & Birth weight (g) & 809 & 3198.8 & \textbf{3187.5} & 3265.0 & 2947.8 & 3248.7 & 3248.7 & 3796.7 & 2738.8 & 3226.6 & 3248.2 & 3247.3 & 3251.2 \\
Prostate cancer blood-storage cohort & Preoperative PSA (ng/mL) & 313 & 8.185 & 7.474 & 6.2 & 13.45 & 6.94 & 6.94 & 7.432 & \textbf{7.93} & 7.479 & 7.49 & 7.502 & 7.486 \\
Right-heart catheterization cohort & Day-1 bilirubin & 5735 & 2.267 & 1.898 & 1.01 & 15.08 & 1.18 & 1.18 & 1.463 & \textbf{1.925} & 1.471 & 1.308 & 1.512 & 1.51 \\
Rosner FEV study & Forced expiratory volume (L) & 654 & 2.637 & 2.633 & 2.547 & 2.92 & 2.57 & 2.57 & 2.666 & 2.619 & 2.624 & \textbf{2.633} & 2.628 & 2.629 \\
SmartPill intestinal-transit cohort & Whole-gut transit time (hours) & 94 & 58.13 & 89.53 & 30.06 & 220.5 & 74.62 & 74.62 & 53.20 & 84.40 & \textbf{54.11} & 49.06 & 70.38 & 70.42 \\
UCLA stress echocardiography & Baseline ejection fraction (\%) & 558 & 55.60 & 56.21 & 57.00 & 54.25 & 56.81 & 56.81 & 57.88 & 53.33 & 56.49 & 56.86 & 56.21 & \textbf{56.21} \\
VA lung-cancer trial & Months from diagnosis to randomization & 137 & 8.774 & 9.698 & 5 & 24.50 & \textbf{8.542} & \textbf{8.542} & 7.546 & 9.996 & 7.631 & 7.235 & 16.74 & 17.75 \\
Video versus standard laryngoscope trial & Total intubation time (seconds) & 99 & 37.48 & 34.79 & 31.00 & 42.74 & 33.65 & 33.65 & 34.57 & \textbf{34.95} & 34.65 & 34.84 & 34.69 & 34.73 \\
\end{longtable}
\end{landscape}

\begin{landscape}
\footnotesize
\setlength{\tabcolsep}{1.2pt}
\begin{longtable}{@{}
p{1.8cm}p{2.4cm}rrrrrrrrrrrrr@{}
}
\caption{Reconstructed sample SD from the range summary $(X_{(1)},M,X_{(n)})$. Boldface identifies the reconstruction closest to the observed complete-data value.}\label{tab:real-detailed-range-sd}\\
\toprule
Dataset & Variable & $n$ & Observed & Proposed & Hozo & Wan & Luo & Shi-N & Shi-LN & QE & Box--Cox & MLN & Tang-wQE & Tang-MDE \\
\midrule
\endfirsthead
\multicolumn{15}{c}{\tablename~\thetable{} continued}\\
\toprule
Dataset & Variable & $n$ & Observed & Proposed & Hozo & Wan & Luo & Shi-N & Shi-LN & QE & Box--Cox & MLN & Tang-wQE & Tang-MDE \\
\midrule
\endhead
\midrule \multicolumn{15}{r}{Continued on next page}\\ \endfoot
\bottomrule \endlastfoot
Body Fat Data & Abdominal circumference & 252 & 10.78 & 15.59 & 13.12 & 14.00 & 14.00 & 14.00 & 12.40 & 15.17 & 12.51 & \textbf{11.21} & 13.36 & 13.36 \\
Byar--Greene prostate-cancer trial & Serum prostatic acid phosphatase & 502 & 62.17 & 1.597 & 166.6 & 165.3 & 165.3 & 165.3 & 6.89 & 200.2 & 13.42 & 1.699 & \textbf{50.00} & \textbf{50.00} \\
Central Virginia diabetes screening & Stabilized glucose (mg/dL) & 403 & 53.08 & 47.31 & \textbf{56.17} & 56.97 & 56.97 & 56.97 & 34.63 & 56.87 & 35.10 & 26.75 & 39.22 & 39.07 \\
German Breast Cancer Study Group 2 & Progesterone receptor (fmol) & 686 & 202.3 & 265.6 & 396.7 & 381.7 & 381.7 & 381.7 & -- & \textbf{215.0} & -- & -- & 229.0 & 50.00 \\
Licorice gargle randomized trial & Preoperative BMI (kg/m2) & 235 & 4.272 & 3.785 & 3.455 & 3.719 & 3.719 & 3.719 & 3.938 & \textbf{3.939} & 3.717 & 3.792 & 3.719 & 3.719 \\
Mayo primary biliary cirrhosis study & Serum bilirubin (mg/dL) & 418 & 4.408 & 3.586 & \textbf{4.617} & 4.665 & 4.665 & 4.665 & 1.683 & 3.559 & 1.729 & 1.292 & 1.967 & 1.953 \\
Obstetrics and Periodontal Therapy trial & Birth weight (g) & 809 & 683.3 & 824.9 & 843.2 & 798.9 & 798.9 & 798.9 & 2577.2 & \textbf{673.5} & 695.0 & 713.2 & 50.00 & 50.00 \\
Prostate cancer blood-storage cohort & Preoperative PSA (ng/mL) & 313 & 6.005 & 4.901 & 6.467 & 6.739 & 6.739 & 6.739 & 4.782 & \textbf{6.066} & 4.873 & 4.903 & 4.928 & 4.919 \\
Right-heart catheterization cohort & Day-1 bilirubin & 5735 & 4.802 & 3.062 & 9.683 & 7.857 & 7.857 & 7.857 & 1.519 & \textbf{3.108} & 1.527 & 1.06 & 1.634 & 1.631 \\
Rosner FEV study & Forced expiratory volume (L) & 654 & 0.867 & 0.829 & 0.834 & 0.806 & 0.806 & 0.806 & \textbf{0.87} & 0.837 & 0.798 & 0.823 & 0.807 & 0.808 \\
SmartPill intestinal-transit cohort & Whole-gut transit time (hours) & 94 & 100.2 & 292.6 & 135.0 & 163.5 & 163.5 & 163.5 & 65.00 & 218.1 & 71.18 & 55.87 & 96.77 & \textbf{97.27} \\
UCLA stress echocardiography & Baseline ejection fraction (\%) & 558 & 10.32 & 10.95 & 10.50 & \textbf{10.31} & \textbf{10.31} & \textbf{10.31} & 13.54 & 10.82 & 9.717 & 9.724 & 10.75 & 10.75 \\
VA lung-cancer trial & Months from diagnosis to randomization & 137 & 10.61 & 17.04 & 14.33 & 16.49 & 16.49 & 16.49 & 7.588 & 16.92 & \textbf{7.957} & 6.825 & 13.79 & 14.70 \\
Video versus standard laryngoscope trial & Total intubation time (seconds) & 99 & 21.02 & 18.07 & 15.17 & 18.24 & 18.24 & 18.24 & 17.40 & \textbf{18.98} & 17.47 & 18.12 & 17.82 & 17.85 \\
\end{longtable}
\end{landscape}

\begin{landscape}
\footnotesize
\setlength{\tabcolsep}{1.2pt}
\begin{longtable}{@{}
p{1.8cm}p{2.4cm}rrrrrrrrrrrrr@{}
}
\caption{Reconstructed sample mean from the five-element summary. Boldface identifies the reconstruction closest to the observed complete-data value.}\label{tab:real-detailed-five-mean}\\
\toprule
Dataset & Variable & $n$ & Observed & Proposed & Hozo & Wan & Luo & Shi-N & Shi-LN & QE & Box--Cox & MLN & Tang-wQE & Tang-MDE \\
\midrule
\endfirsthead
\multicolumn{15}{c}{\tablename~\thetable{} continued}\\
\toprule
Dataset & Variable & $n$ & Observed & Proposed & Hozo & Wan & Luo & Shi-N & Shi-LN & QE & Box--Cox & MLN & Tang-wQE & Tang-MDE \\
\midrule
\endhead
\midrule \multicolumn{15}{r}{Continued on next page}\\ \endfoot
\bottomrule \endlastfoot
Body Fat Data & Abdominal circumference & 252 & 92.56 & 92.98 & -- & 95.90 & 92.21 & 92.21 & 92.46 & 95.88 & 92.43 & 92.26 & \textbf{92.51} & 92.62 \\
Byar--Greene prostate-cancer trial & Serum prostatic acid phosphatase & 502 & 12.18 & 2.462 & -- & 126.0 & \textbf{11.55} & \textbf{11.55} & 2.743 & 17.08 & 2.949 & 2.426 & 124.2 & 10.59 \\
Central Virginia diabetes screening & Stabilized glucose (mg/dL) & 403 & 106.7 & 95.30 & -- & 123.1 & 95.07 & 95.07 & 95.11 & \textbf{104.0} & 95.92 & 94.25 & 98.67 & 100.3 \\
German Breast Cancer Study Group 2 & Progesterone receptor (fmol) & 686 & 110.0 & 84.09 & -- & 340.3 & 76.27 & 76.27 & -- & \textbf{115.3} & -- & -- & 69.40 & 75.36 \\
Licorice gargle randomized trial & Preoperative BMI (kg/m2) & 235 & 25.59 & 25.63 & -- & 25.70 & 25.62 & 25.62 & 25.77 & 25.76 & \textbf{25.59} & 25.71 & 25.64 & 25.62 \\
Mayo primary biliary cirrhosis study & Serum bilirubin (mg/dL) & 418 & 3.221 & \textbf{3.025} & -- & 4.938 & 2.168 & 2.168 & 2.582 & 2.725 & 2.428 & 2.509 & 2.46 & 2.786 \\
Obstetrics and Periodontal Therapy trial & Birth weight (g) & 809 & 3198.8 & 3266.5 & -- & 3108.9 & 3259.3 & 3259.3 & 3280.8 & 3025.2 & \textbf{3249.5} & 3265.2 & 3313.8 & 3307.9 \\
Prostate cancer blood-storage cohort & Preoperative PSA (ng/mL) & 313 & 8.185 & 7.36 & -- & 10.22 & 7.145 & 7.145 & 7.379 & \textbf{7.818} & 7.48 & 7.344 & 7.561 & 7.658 \\
Right-heart catheterization cohort & Day-1 bilirubin & 5735 & 2.267 & 1.144 & -- & 8.089 & 1.166 & 1.166 & 1.156 & \textbf{1.641} & 1.28 & 1.142 & 1.122 & 1.147 \\
Rosner FEV study & Forced expiratory volume (L) & 654 & 2.637 & 2.611 & -- & 2.735 & 2.561 & 2.561 & \textbf{2.64} & 2.608 & 2.606 & 2.616 & 2.613 & 2.612 \\
SmartPill intestinal-transit cohort & Whole-gut transit time (hours) & 94 & 58.13 & 46.10 & -- & 128.7 & \textbf{60.26} & \textbf{60.26} & 46.98 & 75.76 & 47.65 & 45.28 & 64.42 & 157.0 \\
UCLA stress echocardiography & Baseline ejection fraction (\%) & 558 & 55.60 & 56.97 & -- & \textbf{55.62} & 56.90 & 56.90 & 57.17 & 54.80 & 56.70 & 57.07 & 56.33 & 56.31 \\
VA lung-cancer trial & Months from diagnosis to randomization & 137 & 8.774 & 9.735 & -- & 15.75 & 8.335 & 8.335 & 8.582 & 10.04 & 8.594 & 8.585 & \textbf{8.679} & 9.273 \\
Video versus standard laryngoscope trial & Total intubation time (seconds) & 99 & 37.48 & \textbf{36.25} & -- & 38.80 & 35.02 & 35.02 & 36.13 & 36.18 & 36.19 & 36.08 & 36.22 & 36.19 \\
\end{longtable}
\end{landscape}

\begin{landscape}
\footnotesize
\setlength{\tabcolsep}{1.2pt}
\begin{longtable}{@{}
p{1.8cm}p{2.4cm}rrrrrrrrrrrrr@{}
}
\caption{Reconstructed sample SD from the five-element summary. Boldface identifies the reconstruction closest to the observed complete-data value.}\label{tab:real-detailed-five-sd}\\
\toprule
Dataset & Variable & $n$ & Observed & Proposed & Hozo & Wan & Luo & Shi-N & Shi-LN & QE & Box--Cox & MLN & Tang-wQE & Tang-MDE \\
\midrule
\endfirsthead
\multicolumn{15}{c}{\tablename~\thetable{} continued}\\
\toprule
Dataset & Variable & $n$ & Observed & Proposed & Hozo & Wan & Luo & Shi-N & Shi-LN & QE & Box--Cox & MLN & Tang-wQE & Tang-MDE \\
\midrule
\endhead
\midrule \multicolumn{15}{r}{Continued on next page}\\ \endfoot
\bottomrule \endlastfoot
Body Fat Data & Abdominal circumference & 252 & 10.78 & 12.24 & -- & 12.50 & 12.50 & 12.02 & 11.55 & 15.23 & 11.82 & \textbf{11.16} & 12.29 & 12.12 \\
Byar--Greene prostate-cancer trial & Serum prostatic acid phosphatase & 502 & 62.17 & 4.955 & -- & 83.55 & 83.55 & \textbf{43.52} & 6.341 & 378.4 & 7.381 & 4.761 & 177.5 & 36.17 \\
Central Virginia diabetes screening & Stabilized glucose (mg/dL) & 403 & 53.08 & 23.25 & -- & 37.79 & 37.79 & 29.38 & 23.33 & \textbf{56.44} & 26.96 & 21.85 & 33.97 & 33.51 \\
German Breast Cancer Study Group 2 & Progesterone receptor (fmol) & 686 & 202.3 & 127.2 & -- & \textbf{237.2} & \textbf{237.2} & 156.6 & -- & 243.1 & -- & -- & 50.00 & 50.00 \\
Licorice gargle randomized trial & Preoperative BMI (kg/m2) & 235 & 4.272 & 4.108 & -- & 4.026 & 4.026 & 4.118 & \textbf{4.237} & 3.962 & 4.038 & 4.18 & 4.089 & 4.185 \\
Mayo primary biliary cirrhosis study & Serum bilirubin (mg/dL) & 418 & 4.408 & 5.605 & -- & 3.3 & 3.3 & 2.689 & 3.283 & \textbf{3.599} & 2.837 & 2.953 & 2.694 & 3.248 \\
Obstetrics and Periodontal Therapy trial & Birth weight (g) & 809 & 683.3 & 502.3 & -- & 629.7 & 629.7 & 529.7 & 794.1 & 584.5 & 580.8 & 497.1 & 730.4 & \textbf{639.1} \\
Prostate cancer blood-storage cohort & Preoperative PSA (ng/mL) & 313 & 6.005 & 3.773 & -- & 4.866 & 4.866 & 4.164 & 3.81 & \textbf{6.046} & 4.164 & 3.774 & 4.301 & 4.265 \\
Right-heart catheterization cohort & Day-1 bilirubin & 5735 & 4.802 & 0.512 & -- & \textbf{4.151} & \textbf{4.151} & 0.99 & 0.544 & 2.939 & 0.907 & 0.51 & 9.661 & 8.461 \\
Rosner FEV study & Forced expiratory volume (L) & 654 & 0.867 & 0.855 & -- & 0.825 & 0.825 & 0.836 & 0.902 & 0.839 & 0.828 & \textbf{0.858} & 0.847 & 0.853 \\
SmartPill intestinal-transit cohort & Whole-gut transit time (hours) & 94 & 100.2 & 42.70 & -- & \textbf{92.61} & \textbf{92.61} & 90.24 & 43.24 & 244.6 & 45.73 & 40.73 & 84.91 & 149.1 \\
UCLA stress echocardiography & Baseline ejection fraction (\%) & 558 & 10.32 & 7.955 & -- & 8.869 & 8.869 & 8.131 & 8.915 & \textbf{10.64} & 8.625 & 7.946 & 9.162 & 8.878 \\
VA lung-cancer trial & Months from diagnosis to randomization & 137 & 10.61 & 15.21 & -- & 11.24 & 11.24 & 10.48 & 9.668 & 16.90 & 9.703 & 9.468 & 9.684 & \textbf{10.58} \\
Video versus standard laryngoscope trial & Total intubation time (seconds) & 99 & 21.02 & 18.37 & -- & 17.02 & 17.02 & 16.96 & 17.94 & \textbf{18.85} & 18.25 & 17.89 & 18.32 & 17.08 \\
\end{longtable}
\end{landscape}

\section{Supplementary references}


\begin{thebibliography}{99}

\bibitem[Efron(1987)]{Efron1987}
Efron B. Better bootstrap confidence intervals.
\textit{Journal of the American Statistical Association}. 1987;82(397):171--185.
doi:10.1080/01621459.1987.10478410.

\bibitem[FDA(2018)]{FDA2018Meta}
U.S. Food and Drug Administration. \textit{Meta-Analyses of Randomized
Controlled Clinical Trials to Evaluate the Safety of Human Drugs or Biological
Products: Draft Guidance for Industry}. November 2018. Docket
FDA-2018-D-3710.
\href{https://www.fda.gov/regulatory-information/search-fda-guidance-documents/meta-analyses-randomized-controlled-clinical-trials-evaluate-safety-human-drugs-or-biological}{FDA guidance webpage}.

\bibitem[ICH(2021)]{ICH2021}
International Council for Harmonisation of Technical Requirements for
Pharmaceuticals for Human Use. \textit{E9(R1) Statistical Principles for
Clinical Trials: Addendum: Estimands and Sensitivity Analysis in Clinical
Trials}. Step~4, November 2019; adopted by the U.S. Food and Drug
Administration as Guidance for Industry, May 2021.
\href{https://www.fda.gov/regulatory-information/search-fda-guidance-documents/e9r1-statistical-principles-clinical-trials-addendum-estimands-and-sensitivity-analysis-clinical}{FDA guidance webpage}.

\bibitem[Fleming and Harrington(1991)]{Fleming1991}
Fleming TR, Harrington DP. \textit{Counting Processes and Survival Analysis}.
Wiley; 1991.

\bibitem[Higgins(2021)]{Higgins2021}
Higgins P. \textit{medicaldata: Data Package for Medical Datasets}.
R package version 0.2.0, 2021. doi:10.32614/CRAN.package.medicaldata.
\url{https://CRAN.R-project.org/package=medicaldata}.

\bibitem[Schumacher et~al.(1994)]{Schumacher1994}
Schumacher M, Bastert G, Bojar H, et al. Randomized $2\times2$ trial
evaluating hormonal treatment and the duration of chemotherapy in
node-positive breast cancer patients. \textit{Journal of Clinical Oncology}.
1994;12(10):2086--2093. doi:10.1200/JCO.1994.12.10.2086.

\bibitem[Box and Cox(1964)]{BoxCox1964}
Box GEP, Cox DR. An analysis of transformations.
\textit{Journal of the Royal Statistical Society: Series B}. 1964;26(2):211--243.
doi:10.1111/j.2517-6161.1964.tb00553.x.

\bibitem[Balakrishnan et~al.(2022)]{Balakrishnan2022}
Balakrishnan N, Rycht\'a\v{r} J, Taylor D, Walter SD. Unified approach to
optimal estimation of mean and standard deviation from sample summaries.
\textit{Statistical Methods in Medical Research}. 2022;31:2087--2103.
doi:10.1177/09622802221111546.

\bibitem[Bland(2015)]{Bland2015}
Bland M. Estimating mean and standard deviation from the sample size, three
quartiles, minimum, and maximum.
\textit{International Journal of Statistics in Medical Research}.
2015;4:57--64.
doi:10.6000/1929-6029.2015.04.01.6.

\bibitem[Cai et~al.(2021)]{Cai2021}
Cai S, Zhou J, Pan J. Estimating the sample mean and standard deviation from
order statistics and sample size in meta-analysis.
\textit{Statistical Methods in Medical Research}. 2021;30:2701--2719.
doi:10.1177/09622802211047348.

\bibitem[David and Nagaraja(2003)]{DavidNagaraja2003}
David HA, Nagaraja HN. \textit{Order Statistics}. 3rd ed. Wiley; 2003.

\bibitem[Hozo et~al.(2005)]{Hozo2005}
Hozo SP, Djulbegovic B, Hozo I. Estimating the mean and variance from the
median, range, and the size of a sample.
\textit{BMC Medical Research Methodology}. 2005;5:13.
doi:10.1186/1471-2288-5-13.

\bibitem[Hyndman and Fan(1996)]{HyndmanFan1996}
Hyndman RJ, Fan Y. Sample quantiles in statistical packages.
\textit{The American Statistician}. 1996;50(4):361--365.
doi:10.1080/00031305.1996.10473566.

\bibitem[Kwon and Reis(2015)]{Kwon2015}
Kwon D, Reis IM. Simulation-based estimation of mean and standard deviation
for meta-analysis via approximate Bayesian computation (ABC).
\textit{BMC Medical Research Methodology}. 2015;15:61.
doi:10.1186/s12874-015-0055-5.

\bibitem[Luo et~al.(2018)]{Luo2018}
Luo D, Wan X, Liu J, Tong T. Optimally estimating the sample mean from the
sample size, median, mid-range, and/or mid-quartile range.
\textit{Statistical Methods in Medical Research}. 2018;27:1785--1805.
doi:10.1177/0962280216669183.

\bibitem[McGrath et~al.(2020)]{McGrath2020}
McGrath S, Zhao X, Steele R, et al. Estimating the sample mean and standard
deviation from commonly reported quantiles in meta-analysis.
\textit{Statistical Methods in Medical Research}. 2020;29:2520--2537.
doi:10.1177/0962280219889080.

\bibitem[McGrath et~al.(2019)]{McGrath2019Median}
McGrath S, Zhao X, Qin ZZ, Steele R, Benedetti A. One-sample aggregate data
meta-analysis of medians. \textit{Statistics in Medicine}.
2019;38:969--984.
doi:10.1002/sim.8013.

\bibitem[McGrath et~al.(2020)]{McGrath2020Median}
McGrath S, Sohn H, Steele R, Benedetti A. Meta-analysis of the difference of
medians. \textit{Biometrical Journal}. 2020;62:69--98.
doi:10.1002/bimj.201900036.

\bibitem[McGrath et~al.(2023)]{McGrath2023SE}
McGrath S, Katzenschlager S, Zimmer AJ, Seitel A, Steele R, Benedetti A.
Standard error estimation in meta-analysis of studies reporting medians.
\textit{Statistical Methods in Medical Research}. 2023;32:373--388.
doi:10.1177/09622802221139233.

\bibitem[McGrath et~al.(2024)]{McGrath2024metamedian}
McGrath S, Zhao X, Ozturk O, Katzenschlager S, Steele R, Benedetti A.
\texttt{metamedian}: An R package for meta-analyzing studies reporting medians.
\textit{Research Synthesis Methods}. 2024;15:332--346.
doi:10.1002/jrsm.1686.

\bibitem[Shi et~al.(2020a)]{Shi2020SD}
Shi J, Luo D, Weng H, et al. Optimally estimating the sample standard deviation
from the five-number summary.
\textit{Research Synthesis Methods}. 2020;11:641--654.
doi:10.1002/jrsm.1429.

\bibitem[Shi et~al.(2020b)]{Shi2020LN}
Shi J, Tong T, Wang Y, Genton MG. Estimating the mean and variance from the
five-number summary of a log-normal distribution.
\textit{Statistics and Its Interface}. 2020;13:519--531.
doi:10.4310/SII.2020.v13.n4.a9.

\bibitem[Shi et~al.(2023)]{Shi2023}
Shi J, Luo D, Wan X, et al. Detecting the skewness of data from the five-number
summary and its application in meta-analysis.
\textit{Statistical Methods in Medical Research}. 2023;32:1338--1360.
doi:10.1177/09622802231172043.

\bibitem[Feng et~al.(2026)]{Feng2026}
Feng S, Lin H, Shi J, Chiu SN, Tong T. A new method for detecting the skewness
of data from the five-number summary.
\textit{Research Synthesis Methods}. Published online July 30, 2026;1--7.
doi:10.1017/rsm.2026.10111.

\bibitem[Tang et~al.(2026)]{Tang2026}
Tang X, Tong T, Zhang X, Chu H. Minimum distance estimation of mean and
standard deviation from reported quantiles.
\textit{Research Synthesis Methods}. 2026;17:958--975.
doi:10.1017/rsm.2026.10090.

\bibitem[Yang et~al.(2026)]{Yang2026Review}
Yang K, Shi J, Pan J, Liu J, Lyu A, Tong T. From five-number summary to
absolute heterogeneity: recent methodological advances in meta-analysis with
continuous outcomes. \textit{Journal of Evidence-Based Medicine}.
2026;19(2):e70158. doi:10.1111/jebm.70158.

\bibitem[Wan et~al.(2014)]{Wan2014}
Wan X, Wang W, Liu J, Tong T. Estimating the sample mean and standard deviation
from the sample size, median, range and/or interquartile range.
\textit{BMC Medical Research Methodology}. 2014;14:135.
doi:10.1186/1471-2288-14-135.

\bibitem[Weir et~al.(2018)]{Weir2018}
Weir CJ, Butcher I, Assi V, et al. Dealing with missing standard deviation and
mean values in meta-analysis of continuous outcomes: a systematic review.
\textit{BMC Medical Research Methodology}. 2018;18:25.
doi:10.1186/s12874-018-0483-0.

\end{thebibliography}

\begin{thebibliography}{99}
\bibitem[Efron(1987)]{Efron1987Supp} Efron B. Better bootstrap confidence intervals.
\textit{Journal of the American Statistical Association}.
1987;82(397):171--185. doi:10.1080/01621459.1987.10478410.

\bibitem[Cata et~al.(2011)]{Cata2011} Cata JP, Klein EA, Hoeltge GA, et al. Blood storage
duration and biochemical recurrence of cancer after radical prostatectomy.
\textit{Mayo Clinic Proceedings}. 2011;86:120--127.
doi:10.4065/mcp.2010.0313.

\bibitem[Abdallah et~al.(2011)]{Abdallah2011} Abdallah R, Galway U, You J, et al. A randomized
comparison between the Pentax AWS video laryngoscope and the Macintosh
laryngoscope in morbidly obese patients. \textit{Anesthesia \& Analgesia}.
2011;113:1082--1087. doi:10.1213/ANE.0b013e31822cf47d.

\bibitem[Ruetzler et~al.(2013)]{Ruetzler2013} Ruetzler K, Fleck M, Nabecker S, et al. A randomized,
double-blind comparison of licorice versus sugar-water gargle for prevention
of postoperative sore throat and postextubation coughing.
\textit{Anesthesia \& Analgesia}. 2013;117:614--621.
doi:10.1213/ANE.0b013e318299a650.

\bibitem[Rauch et~al.(2012)]{Rauch2012} Rauch S, Krueger K, Turan A, et al. Use of wireless
motility capsule to determine gastric emptying and small intestinal transit
times in critically ill trauma patients. \textit{Journal of Critical Care}.
2012;27:534.e7--534.e12. doi:10.1016/j.jcrc.2011.12.002.

\bibitem[Michalowicz et~al.(2006)]{Michalowicz2006} Michalowicz BS, Hodges JS, DiAngelis AJ, et al.
Treatment of periodontal disease and the risk of preterm birth.
\textit{New England Journal of Medicine}. 2006;355:1885--1894.
doi:10.1056/NEJMoa062249.

\bibitem[Fleming and Harrington(1991)]{Fleming1991Supp} Fleming TR, Harrington DP. \textit{Counting
Processes and Survival Analysis}. Wiley; 1991.

\bibitem[Schumacher et~al.(1994)]{Schumacher1994Supp} Schumacher M, Bastert G, Bojar H, et al.
Randomized $2\times2$ trial evaluating hormonal treatment and the duration of
chemotherapy in node-positive breast cancer patients.
\textit{Journal of Clinical Oncology}. 1994;12:2086--2093.
doi:10.1200/JCO.1994.12.10.2086.

\bibitem[Johnson(1996)]{Johnson1996} Johnson RW. Fitting percentage of body fat to simple
body measurements. \textit{Journal of Statistics Education}. 1996;4(1).
doi:10.1080/10691898.1996.11910505.

\bibitem[Willems et~al.(1997)]{Willems1997} Willems JP, Saunders JT, Hunt DE, Schorling JB.
Prevalence of coronary heart disease risk factors among rural blacks: a
community-based study. \textit{Southern Medical Journal}.
1997;90(8):814--820. doi:10.1097/00007611-199708000-00008.

\bibitem[Connors et~al.(1996)]{Connors1996} Connors AF Jr, Speroff T, Dawson NV, et al. The
effectiveness of right heart catheterization in the initial care of critically
ill patients. \textit{JAMA}. 1996;276(11):889--897.
doi:10.1001/jama.1996.03540110043030.

\bibitem[Kalbfleisch and Prentice(1980)]{Kalbfleisch1980} Kalbfleisch JD, Prentice RL. \textit{The Statistical
Analysis of Failure Time Data}. Wiley; 1980.

\bibitem[Byar and Green(1980)]{ByarGreen1980} Byar DP, Green SB. The choice of treatment for cancer
patients based on covariate information: application to prostate cancer.
\textit{Bulletin du Cancer}. 1980;67:477--490.
\end{thebibliography}
\end{document}